\documentclass[letterpaper, 10 pt, conference]{2026CDC_style/ieeeconf}  %

\IEEEoverridecommandlockouts                              %
\usepackage{graphics} %
\usepackage{epsfig} %
\usepackage{mathptmx} %
\usepackage{times} %
\usepackage{amsmath} %
\usepackage{amssymb}  %

\usepackage{booktabs}
\usepackage{tabularx}

\usepackage{amsthm}
\usepackage[mathcal]{euscript}
\usepackage[dvipsnames]{xcolor}
\makeatletter
\let\NAT@parse\undefined
\makeatother
\usepackage[final]{hyperref}
\hypersetup{
    colorlinks=true,
    linkcolor=blue!80!black,
    citecolor=blue!80!black,
    urlcolor=blue!80!black
}
\newcommand{\appref}[1]{\hyperref[#1]{Appendix~\ref*{#1}}}
\usepackage[nameinlink]{cleveref}
\usepackage{bm}
\usepackage{subfig}
\usepackage{graphicx}
\usepackage{tikz}
\usetikzlibrary{arrows.meta,calc}

\usetikzlibrary{arrows.meta,positioning,fit,calc,backgrounds}

\newcounter{sectiongroup}

\newcommand{\paperpart}[1]{%
  \par\bigskip
  \section*{#1}%
  \addcontentsline{toc}{part}{#1}%
}

\newtheorem{assumption}{Assumption}
\newtheorem{definition}{Definition}
\newtheorem{example}{Example}
\newtheorem{remark}{Remark}

\providecommand{\keywords}[1]{%
  \vspace{0.5em}
  \noindent\textbf{Keywords---}#1
}

\newcommand{\A}{\mathcal{A}}
\newcommand{\K}{\mathcal{K}}
\newcommand{\Q}{\mathcal{Q}}

\newcommand{\cP}{\mathcal{P}}

\newcommand{\T}{\mathbb{T}}
\newcommand{\X}{\mathbb{X}}
\newcommand{\U}{\mathbb{U}}
\newcommand{\W}{\mathbb{W}}
\newcommand{\I}{\mathbb{I}}

\newcommand{\bK}{\mathbb{K}}

\newcommand{\Z}{\mathbb{Z}}

\newtheorem{theorem}{Theorem}
\newtheorem{proposition}{Proposition}

\crefname{example}{example}{examples}  %
\Crefname{example}{Example}{Examples}  %

\Crefname{definition}{Definition}{Definitions}

\allowdisplaybreaks

\title{\LARGE \bf
Learning, Adapting, and Certifying Control Policies \\in System-Level Coordinates
}

\author{Luca Furieri$^{*1}$, SooJean Han$^{*2}$, Andrea Martin$^{*3}$, Jing Yu$^{*4}$, and John Doyle$^{5}$%
\thanks{$^*$L. Furieri, S. Han, A. Martin, and J. Yu contributed equally to this work. Author names are sorted alphabetically by surname.}%
\thanks{Code for the figures and related resources: \url{https://github.com/yjing33/cdc-2026-tutorial-system-level-coordinates}}%
\thanks{Jing Yu is supported in part by a gift from Amazon Robotics and a grant of access to OpenAI models through the ChatGPT for Academic Researchers program. Luca Furieri gratefully acknowledges funding from Amazon Robotics. Andrea Martin is supported by Digital Futures. SooJean Han is supported in part by the National Research Foundation of Korea (NRF) grant funded by the Korean government (MSIT) (RS-2026-25504174).}
\thanks{$^{1}$L. Furieri is with the Department of Engineering Science, University of Oxford, Oxford OX1 3PJ, UK
        {\tt\small luca.furieri@eng.ox.ac.uk}}%
\thanks{$^{2}$S. Han is with the School of Electrical Engineering, KAIST, Daejeon 34141, South Korea
        {\tt\small soojean@kaist.ac.kr}}%
\thanks{$^{3}$A. Martin is with the Department of Decision and Control Systems, and Digital Futures, KTH Royal Institute of Technology, SE-100 44 Stockholm, Sweden
        {\tt\small andrmar@kth.se}}%
\thanks{$^{4}$J. Yu is with the Department of Electrical and Computer Engineering, University of Washington, Seattle, WA 98195, USA
        {\tt\small jing5@uw.edu}}%
\thanks{$^{5}$J. Doyle is with the Computing and Mathematical Sciences Department, California Institute of Technology, Pasadena, CA 91125, USA
        {\tt\small doyle@caltech.edu}}%
}

\begin{document}

\maketitle
\thispagestyle{empty}
\pagestyle{empty}

\begin{abstract}
\textcolor{black}{Control requirements are naturally expressed in terms of desired closed-loop behaviors, yet controller design usually proceeds by adjusting policy parameters. Choosing different design variables can make stability and structural constraints explicit, changing how control policies are optimized, learned, and adapted. This underlying principle connects classical closed-loop parametrizations with recent learning-based constructions, but differences in terminology and assumptions complicate comparisons. In this tutorial, we identify the common principle underlying system-level parametrizations for linear and nonlinear systems and explain how to use that principle to optimize control policies with closed-loop guarantees enforced by design. By distinguishing design variables, controller realizations, and closed-loop behavior, we clarify how stability and structural guarantees follow from constraints on the design variables in system-level coordinates. Applications span adaptation in time-varying networks, control with unreliable predictions, nonlinear policy learning, and the design of convergent optimization algorithms. We also extend recent results on parametrizations of nonlinear stabilizing controllers to continuous-time systems.}
\end{abstract}

\begingroup
\section{Introduction}
\label{sec:introduction}

In control theory and reinforcement learning, requirements such as stability, performance, and safety are often stated in terms of trajectories resulting from the closed-loop interaction of a controller and a physical system or environment. Controller synthesis, however, usually optimizes the parameters of a function that maps measurements to control inputs. These requirements therefore become implicit constraints on the controller parameters. The Youla parametrization first addressed this difficulty for linear time-invariant (LTI) systems by expressing every internally
stabilizing controller in terms of a free stable transfer matrix $Q$.
In such coordinates, the closed-loop maps are affine in $Q$, and an implementable stabilizing
controller is recovered through a separate realization
map~\cite{youla1976modern}. This change of coordinates is the starting point
for the perspective developed in this tutorial.

The System Level Synthesis (SLS) framework and the Input-Output Parametrization (IOP) apply the same principle while selecting different closed-loop maps as design
variables. SLS uses the responses from disturbances to states and inputs~\cite{wang2019system,anderson2019sls}, whereas IOP uses the responses from disturbances to inputs and outputs~\cite{furieri2019iop}. Together with Youla, these methods provide complete parametrizations of the space of internally stabilizing
LTI controllers, with explicit transformations between their coordinates. Their differences concern which
closed-loop signals, constraints, and controller realizations are represented most directly, as well as their robustness to numerical errors \cite{zheng2022system}. 

Related disturbance-based coordinates also appear in finite-horizon robust
and online control. For instance, \cite{goulart2006optimization} showed that affine
state-feedback policies with memory can be represented equivalently as affine
functions of past disturbances, making the predicted state and input
trajectories affine in the policy parameters and enabling tractable robust
constraint enforcement. Disturbance-action
policies \cite{agarwal2019online} use a related parametrization around a stabilizing linear controller
and provide finite-dimensional policy classes suitable for online
optimization and regret analysis. These
constructions have different assumptions and objectives, but share the idea
of designing maps from exogenous signals to closed-loop
actions rather than optimizing a feedback gain directly.

The extension of Youla-type coordinates to nonlinear systems has a substantial
history. Early operator-theoretic results established complete parametrizations for nonlinear feedback
systems~\cite{desoer1982global}. For open-loop stable
nonlinear plants, the internal-model-control construction was extended using
an operator formalism in~\cite{economou1986internal}. Later state-space and
observer-based kernel representations provided more constructive
parametrizations for nonlinear systems under partial
observability~\cite{fujimoto2000characterization}. 

Recent work has adapted these ideas to learning-based controller design. Nonlinear
system level synthesis characterizes achievable closed-loop maps through nonlinear
achievability constraints~\cite{ho2020nlsls}, whose direct enforcement can be
difficult during learning. Neural-SLS~\cite{furieri2022neural} and its Input-Output operator extension \cite{galimberti2025parametrizations} combine a
strongly stabilizing base policy with a stable causal operator driven by
reconstructed disturbances. The architecture
introduced in~\cite{barbara2025react} instead uses the innovation between measured and
predicted outputs to construct stabilizing policies for partially
observed systems, extending the observer-based nonlinear Youla viewpoint to
incremental stability and differentiable neural parametrizations. For the simplified case of  open-loop stable systems,  learning-based constructions revisit
nonlinear internal-model control using trainable stable
operators~\cite{furieri2024learning}. Finally,
\cite{furieri2026characterizing} gives a complete state-space nonlinear Youla
characterization of locally exponentially stabilizing dynamic state-feedback controllers for input-affine systems.

The resulting literature uses several names—Youla parametrization,
disturbance feedback, disturbance-action policies, SLS, IOP, internal-model
control, Neural SLS, and nonlinear Youla, among others—for constructions with related
architectural principles but different scopes and guarantees. Existing SLS
tutorials and surveys primarily address LTI response parametrizations, convex synthesis,
and distributed implementations~\cite{doyle2017system,anderson2019sls}. We instead develop a common framework for control system design based on \emph{system-level coordinates}. In short, a design map uses system-level coordinates when the closed-loop trajectories can be evaluated by applying the design map to an input generated independently of that design map. %
\Cref{fig:slc-overview} summarizes this distinction.

\textcolor{black}{The paper is organized in two parts.}

\textcolor{black}{\textbf{Part I: The System-Level
Coordinate Principle} presents the common framework and introduces
general controller architectures and their design maps, without requiring
these maps to be system-level coordinates. It then defines system-level
coordinates and provides examples and counterexamples based on Youla, SLS, direct state
feedback, and disturbance feedback to distinguish the coordinate, its
controller realization, and the induced behavior. The section concludes by
showing how suitable coordinate choices expose closed-loop properties and
constraints.}

\textbf{Part II: Learning, Adaptation, and Certification}, comprising
Sections~\ref{sec:sls-mjls}--\ref{sec:slc-algorithm-design}, studies four
advanced uses of the same principle. \Cref{sec:sls-mjls} considers SLS
for Markov jump linear systems, where response coordinates are selected or
updated as information about the active model and network topology evolves.
\Cref{sec:predsls} introduces predictive response coordinates and
studies the interaction between forecast errors and communication locality.
\Cref{sec:nonlinear-slc} develops stable  coordinates for nonlinear
optimal control and reinforcement learning. This section further presents a continuous-time extension of the proposed construction. Since direct disturbance reconstruction would require differentiating measured states, the construction instead drives the free dynamics with a stable reconstruction error. Finally,
\Cref{sec:slc-algorithm-design} showcases how system-level coordinates can be used for learning new iterative algorithms for smooth non-convex optimization with convergence guarantees.

\subsection{Preliminaries and Notation}
\label{eq:preliminaries}

For each positive integer $q$, we define $\ell^q$ to be the space of
sequences in $\mathbb{R}^q$ over the index set $\mathbb N$. The superscript
$q$ records the dimension of each sequence element. Sequences will be denoted by
bold lower-case letters, e.g., $\mathbf x := (x_t)_{t=0}^{\infty}$. For a set $\mathbb X \subseteq \mathbb{R}^q$, we denote by $\ell(\mathbb X)$ the set of sequences taking values in $\mathbb X$. For a transfer matrix \(G=\sum_{t=-\infty}^{\infty}z^{-t}G_t\), we define the $\mathrm H_2$ norm as $\|G\|_{\mathrm H_2}
    :=
    \left(\sum_{t=-\infty}^{\infty}\|G_t\|_F^2\right)^{1/2}$ where $\|\cdot\|_F$ denotes the Frobenius norm of a matrix. We write $\mathcal{RH}_\infty$ to denote the space of proper,  real rational, and stable transfer matrices, while $\mathcal{RH}_\infty^i$ denotes the space of all improper and real rational stable transfer matrices.

For $1\le p<\infty$, the $\ell_p$ norm of
$\mathbf x\in \ell^q$ is $\|\mathbf x\|_p:=\left(\sum_{t=0}^{\infty}|x_t|^p\right)^{1/p}$, and $\|\mathbf x\|_{\infty}:=\sup_{t\ge 0}|x_t|$, where $|\cdot|$ denotes an arbitrary norm on $\mathbb{R}^q$.  The corresponding sequence space is
$\ell_p^q := \{\mathbf x\in\ell^q:\|\mathbf x\|_p<\infty\}$. We use $\ell_p$ as a shorthand for $\ell_p^q$ when the underlying dimension is clear from the context.

\begingroup
\color{black}
Similarly, for a signal $x:[0,\infty)\to\mathbb R^q$, we define
$\|x\|_{L_p}:=(\int_0^\infty |x(t)|^p\,dt)^{1/p}$ for
$1\le p<\infty$, and
$\|x\|_{L_\infty}:=\operatorname*{ess\,sup}_{t\ge0}|x(t)|$.
The corresponding signal spaces are denoted by $L_p^q$, with the dimension
omitted when clear.
\endgroup

Operators will be denoted by
calligraphic letters in this paper. In particular, an operator between sequence spaces $\mathcal Q:\ell(\mathbb X)\to \ell(\mathbb Y)$ 
is called causal if there exist component functions
$ Q_t:\mathbb X^{t+1} \to \mathbb Y$ such that, for every $\mathbf x\in \ell(\mathbb X)$,
\begin{equation*}
        \mathcal Q(\mathbf x)
    =
    \bigl(
     Q_0(x_0),
     Q_1(x_1,x_0),
    \ldots,
     Q_t(x_t,\ldots,x_0),
    \ldots
    \bigr).
\end{equation*}
\begingroup
\color{black}
A causal operator belongs to $\mathcal L_p$ if it maps every $\ell_p$
input to an $\ell_p$ output. The same notation is used for causal operators
that map every $L_p$ input to an $L_p$ output.
\endgroup
\textcolor{black}{
To keep notation simple, for any function $g:\mathbb{X} \to \mathbb{Y}$, we write $\mathcal Q = g$ to mean a causal operator $\mathcal Q: \ell(\mathbb X)\to \ell(\mathbb Y) $ with component functions $Q_t(x_{0:t}) = g(x_t)$ for all $t\geq 0$. 
For operators $\mathcal Q_1$ and $\mathcal Q_2$, the notation
$\mathcal Q_1[\mathcal Q_2]$ denotes an operator whose specification
depends on $\mathcal Q_2$.   
For instance, consider the operation $\mathcal{M}(\mathbf{x})=\mathcal{Q}_1\left(\mathbf{x}+\mathcal{Q}_2\left(\mathbf{x}\right)\right)$. One can write that $\mathcal{M}=\mathcal{Q}_1[\mathcal{Q}_2]$. Note that this is different from direct composition $\mathcal{M}=\mathcal{Q}_1\circ\mathcal{Q}_2$.} 

\textcolor{black}{
For an operator
$\mathcal T:\ell(\mathbb X)\times\ell(\mathbb D)\to\ell(\mathbb X)$,
suppose that $\mathbf x=\mathcal T(\mathbf x,\mathbf d)$ admits
a unique solution for every $\mathbf d\in\ell(\mathbb D)$.
We write $\mathrm{Soln}[\mathcal T]$ for the solution operator. That is,
\begin{equation*}
\mathbf x=\mathrm{Soln}[\mathcal T](\mathbf d)
\quad\Longleftrightarrow\quad 
\mathbf x=\mathcal T(\mathbf x,\mathbf d).
\end{equation*}
If $\mathcal T$ is strictly causal in its first argument and causal
in its second argument, the solution is uniquely determined
recursively in time, and $\mathrm{Soln}[\mathcal T]$ is causal.}

\textcolor{black}{For causal operators $\mathcal P$ and $\mathcal K$ with compatible
domains, we extend this notation by writing
\begin{equation*}
\mathbf z=\mathrm{Soln}[\mathcal P,\mathcal K](\mathbf d)
\quad\Longleftrightarrow\quad
\mathbf z=\mathcal P(\mathcal K(\mathbf z),\mathbf d),
\end{equation*}
whenever the interconnection is well posed.}
We denote by $\mathbb C(\ell(\mathbb X),\ell(\mathbb Y))$ the space of all causal operators from $\ell(\mathbb X)$ to $\ell(\mathbb Y)$.  An operator $\mathcal Q$ is called strictly causal if its $t$-th component function $Q_t$ does not depend on the current input~$x_t$.

\paperpart{\textbf{Part I -- The System-Level Coordinate Principle}}

\endgroup

\label{sec:slc}
We consider discrete-time dynamical systems of the form
\begin{equation}
    \begin{aligned}
    x_{t+1} &= f_t(x_t,u_t,w_t) \, ,\\
    y_t &= h_t(x_t,u_t,v_t) \, ,
    \end{aligned}
\label{eq:system}
\end{equation}
where $x_t\in\X \subseteq \mathbb{R}^n$, $u_t\in\U\subseteq \mathbb{R}^m$, $w_t\in\W\subseteq \mathbb{R}^n$, $v_t\in\mathbb V\subseteq \mathbb{R}^p$, and $y_t\in\mathbb Y\subseteq \mathbb{R}^p$. Accordingly, $f_t:\X\times\U\times\W\to\X$ and $h_t:\X\times\U\times\mathbb V\to\mathbb Y$. %
For each $t\ge 0$, let $I_t$ denote the set of all information available to the controller at time $t$, and $\I = (I_t)_{t\geq 0}$ the collection of all $I_t$.
In general, the information may be split as $\I=(\Z,\T)$, where:
\begin{enumerate}
    \item $\Z=(Z_t)_{t\geq 0}$ denotes the \emph{context information};
    \item $\T=(T_t)_{t\geq 0}$ denotes the \emph{real-time system trajectories}.
\end{enumerate}
In particular, for each time $t\geq0$, the context information $Z_t$ may contain the model functions $(f_{0:t},h_{0:t})$, as well as exogenous signals such as reference trajectories or obstacle locations, historical data as in \cite{coulson2019data}, previews of disturbances \cite{shen2022energyefficientpredictiveccc}, etc. More generally, while $Z_t$ may vary with $t$, the context sequence $\Z$ is specified in advance, i.e., its content does not depend on the real-time trajectories of the system \eqref{eq:system}. On the other hand, the real-time system trajectories may consist of $T_t\subseteq(y_{0:t},x_{0:t},u_{0:t})$, where the most recent values $(y_t,x_t,u_t)$, or a subset thereof, are measured or estimated in real time.

A causal controller is a sequence of maps $\mathcal{K} := (K_t)_{t\ge 0}$ with $K_t: I_t \to\mathbb{U}$. We use $\bK$ to denote the space of all such causal controllers whose interconnection with \eqref{eq:system} is well posed. In this paper, we posit that a controller $\mathcal{K}\in\bK$ is obtained through a \emph{controller architecture} $\mathcal{A}=(A_t)_{t\geq 0}$ that maps the context $\Z$ and a chosen set of design variables $\mathcal{Q}$ to a corresponding controller realization as an element in $\bK$: $$\mathcal K = \mathcal A[\Z,\mathcal{Q}]\,.$$ Control inputs are generated at each time $t\geq0$ with
\begin{equation*}
    u_t = K_t(I_t) = A_t[Z_{t},Q_{t}](T_{t})\,.
\end{equation*}
The architecture is the fixed ``scaffold'' of the controller: it is specified in advance, before the system is run, and does not adapt to the realized evolution of \eqref{eq:system}. The dependence of the inputs $u_t$ on the real-time trajectories $T_t$ enters \emph{only} through this predetermined architecture.

Once the architecture is fixed, the only freedom left to the designer lies in the \emph{design maps} $Q_{t}:\mathbb{R}^{n_q}\to\mathbb{R}^{m_q}$, which $A_t[Z_t,Q_t]$ takes as a building block alongside the context $Z_t$. The dimensions $n_q,m_q$  are dictated by the chosen architecture, so that $Q_t$ is compatible with the slot it occupies. We instantiate the terminology introduced so far through classical examples of control architectures. %

\bigskip

\begin{example}[Youla parametrization \cite{youla1976modern} for LTI systems]
\label{ex:youla-1}
Let $\mathbf d:=(\mathbf w,\mathbf v)$ collect the exogenous signals. Consider a finite-dimensional linear time-invariant (LTI) system $\cP$ corresponding to a state-space realization where $f_t$ and $h_t$ are both LTI in \eqref{eq:system} such~that
\begin{equation}
\label{eq:LTI}
\begin{bmatrix}
\mathbf x\\ \mathbf y
\end{bmatrix}
=
\begin{bmatrix}
\mathcal{P}_{11} & \cP_{12}\\
\cP_{21} & \cP_{22}
\end{bmatrix}
\begin{bmatrix}
\mathbf d\\ \mathbf u
\end{bmatrix},
\qquad \mathbf u=\mathcal{K}\mathbf y .
\end{equation}
Assume that $\cP_{22}$ admits a doubly-coprime factorization over $\mathcal{RH}_\infty$, namely
\begin{equation*}
\cP_{22}=\mathcal{V}_r\mathcal{U}_r^{-1}=\mathcal{U}_l^{-1}\mathcal{V}_l,
\end{equation*}
for some
$\mathcal{U}_r, \mathcal{V}_r, \mathcal{X}_r, \mathcal{Y}_r, \,\, \mathcal{U}_l, \mathcal{V}_l, \mathcal{X}_l, \mathcal{Y}_l\in\mathcal{RH}_\infty$
satisfying
\begin{equation}
\label{eq:youla-identity}
\begin{bmatrix}\mathcal{X}_l&-\mathcal{Y}_l\\-\mathcal{V}_l&\mathcal{U}_l\end{bmatrix} \begin{bmatrix}\mathcal{U}_r&\mathcal{Y}_r\\\mathcal{V}_r&\mathcal{X}_r\end{bmatrix}=I\,.
\end{equation}
The context is $\Z$ with
$$Z_t=\big(\cP,\,\mathcal{U}_r, \mathcal{V}_r, \mathcal{X}_r, \mathcal{Y}_r,\,\mathcal{U}_l, \mathcal{V}_l, \mathcal{X}_l, \mathcal{Y}_l\big)$$
satisfying \eqref{eq:youla-identity}. The design map is a stable transfer matrix $\mathcal{Q}\in\mathcal{RH}_\infty^{m \times p}$. The Youla architecture reconstructs the controller as
\begin{equation*}
\mathcal A[\Z,\mathcal{Q}]
=\mathcal{K}_{\mathcal{Q}}
=(\mathcal{Y}_r-\mathcal{U}_r\mathcal{Q})(\mathcal{X}_r-\mathcal{V}_r\mathcal{Q})^{-1} .
\end{equation*}
\end{example}

\begin{example}[Static gain for LTI systems]
\label{ex:static}
Consider the system \eqref{eq:LTI} with
a static gain as the controller where $u_t = {K}y_t$ with the linear map $K: \mathbb{R}^{p} \to \mathbb{R}^m$ identified as a $\mathbb{R}^{m\times p}$ matrix. The context is $\Z$ with $Z_t=(\cP)$. The corresponding controller architecture~is 
$$\mathcal A[\Z,K] = K\,.$$ This architecture does not make use of the context $\Z$ other than the system model, and the design map $Q_t = K$ is directly applied to the real-time system trajectories $T_t =y_t$.
\end{example}

\begin{example}[LMI Approach for LTI systems]
\label{ex:lmi}
Consider the system \eqref{eq:LTI} with a state-space realization 
\begin{equation}
    \label{eq:lti-ss}
    x_{t+1} = Ax_{t} + Bu_t + w_t, \quad y_t = x_t \,. 
\end{equation}
To synthesize a stabilizing controller, the standard LMI approach defines a tuple of design variables $\mathcal{Q} = (X, Y)$, where $X \succ 0$ is the inverse Lyapunov matrix $X = P^{-1}$ with
$P \succ 0$ satisfying $(A+BK)^\top P (A+BK) - P \prec 0$, and $Y$ is a matrix auxiliary control variable. The controller architecture assigns the design variable via the substitution map:
\begin{equation}
\label{eq:lmi-arch}
\mathcal{A}[\Z, \mathcal{Q}] = YX^{-1}\,.
\end{equation}
\end{example}

\subsection{System-level coordinates}

Let $\mathcal P$ denote the plant in \eqref{eq:system}. For a controller $\mathcal K\in\bK$, consider the solution operator of their well-posed interconnection $\mathrm{Soln}[\mathcal P,\mathcal K]$, mapping disturbances $(\mathbf w,\mathbf v)$ to the full closed-loop trajectory tuple $(\mathbf x,\mathbf y,\mathbf u)$. For $\mathcal K=\mathcal A[\Z,\mathcal Q]$, the point of a system-level coordinate is to express this closed-loop behavior explicitly as a function of $\mathcal Q$, without any fixed-point operator induced by $\mathcal Q$.

\begin{definition}[System-level coordinate]
\label{def:SLS}
Design maps $\mathcal{Q}$ are said to be \emph{system-level coordinates} if there exist operators $\mathcal{Y}[\Z]$ and $\mathcal{B}[\Z]$ specified independently of $\mathcal{Q}$, such that for every design map $\mathcal{Q}$, the trajectories of the system \eqref{eq:system} in the closed loop with the controller $\mathcal A[\Z,\mathcal{Q}]$ can be expressed as
\begin{subequations}
\label{eq:SLS}
\begin{align}
\tilde{\mathbf{y}} &= \mathcal{Y}[\Z](\mathbf{w},\mathbf{v})\,, \label{eq:SLS-y}\\
\tilde{\mathbf{u}} &= \mathcal{Q}(\tilde{\mathbf{y}})\,, \label{eq:SLS-u}\\
(\mathbf{x},\mathbf{y},\mathbf{u}) &= \mathcal{B}[\Z]\!\left(\mathbf{w},\mathbf{v},\tilde{\mathbf{u}}\right)\,. \label{eq:SLS-b}
\end{align}
\end{subequations}
\end{definition}

Since the operators $\mathcal{Y}[\Z]$ and $\mathcal{B}[\Z]$ do not depend on $\mathcal{Q}$, the signal $\tilde{\mathbf{y}}$ driving $\mathcal{Q}$ is computed without $\mathcal{Q}$. Hence \Cref{def:SLS} says that the closed-loop trajectories are evaluated by passing the disturbances once through $\mathcal{Q}$.

\begin{figure*}[t]
\centering
\includegraphics[width=\textwidth]{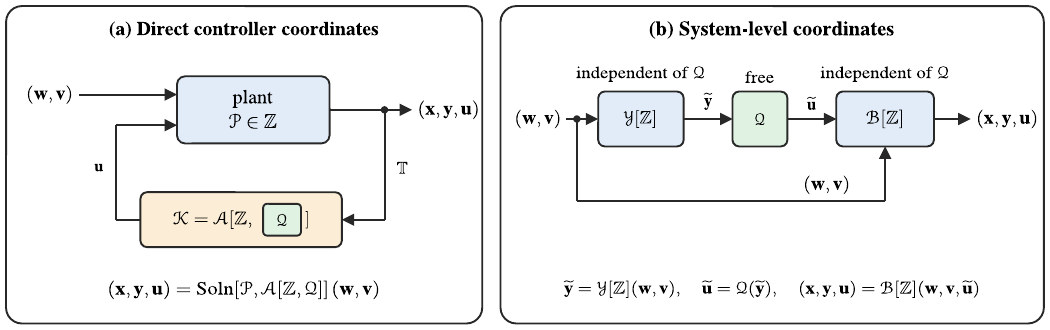}

\caption{Two representations of the closed-loop trajectories for the same design map $\Q$.
\textbf{(a)} The controller $\mathcal A[\Z,\Q]$ is connected to the plant $\mathcal P$ in feedback. The trajectories $(\mathbf{x},\mathbf{y},\mathbf{u})$ are obtained through the implicit solution operator $\mathrm{Soln}$.
\textbf{(b)} In system-level coordinates, the trajectories are obtained by evaluating $\mathcal{Y}[\Z]$, $\Q$, and $\mathcal{B}[\Z]$ in sequence. The disturbances $(\mathbf{w},\mathbf{v})$ enter both $\mathcal{Y}[\Z]$ and $\mathcal{B}[\Z]$. For a fixed context $\Z$ and architecture $\mathcal A$, the operators $\mathcal{Y}[\Z]$ and $\mathcal{B}[\Z]$ are independent of $\Q$. The trajectory identity in \eqref{eq:SLS-compat} must hold for every admissible $\Q$.}
\label{fig:slc-overview}
\end{figure*}

\begingroup

\Cref{fig:slc-overview} compares the feedback interconnection with the trajectory representation in \eqref{eq:SLS}. For a fixed context $\Z$ and controller architecture $\mathcal A$, the operators $\mathcal{Y}[\Z]$ and $\mathcal{B}[\Z]$ must satisfy
\begin{equation}
\label{eq:SLS-compat}
\mathrm{Soln}\!\left[\mathcal P,\mathcal A[\Z,\Q]\right](\mathbf{w},\mathbf{v})
=\mathcal{B}[\Z]\big(\mathbf{w},\mathbf{v},\Q(\mathcal{Y}[\Z](\mathbf{w},\mathbf{v}))\big)\,,
\end{equation}
for every admissible $\Q$ and disturbance pair $(\mathbf{w},\mathbf{v})$. The left-hand side of \eqref{eq:SLS-compat} gives the trajectories of the system in \eqref{eq:system} under the controller $\mathcal A[\Z,\Q]$. The right-hand side gives the same trajectories by evaluating $\mathcal{Y}[\Z]$, then $\Q$, and then $\mathcal{B}[\Z]$, with the disturbances also supplied to $\mathcal{B}[\Z]$. The same pair of operators $\mathcal{Y}[\Z]$ and $\mathcal{B}[\Z]$, independent of $\Q$, must satisfy \eqref{eq:SLS-compat} throughout the admissible design class.
\endgroup
We now proceed with simple examples to illustrate the concept.

\begin{example}[Static state feedback is not system-level]
\label{ex:statefeedback-nonSL}
Consider the scalar LTI system \eqref{eq:system} with
\begin{equation*}
x_{t+1}=x_t+u_t+w_t,\qquad y_t=x_t,
\end{equation*}
and the direct state-feedback architecture
\begin{equation*}
\mathcal A[\Z,\mathcal{Q}]=\mathcal{Q},\qquad u_t=\mathcal{Q}(x_t)=k\,x_t,
\end{equation*}
whose design map is $\mathcal{Q}=k\in\mathbb{R}$. We show that $\mathcal{Q}$
is not a system-level coordinate in the sense of \Cref{def:SLS}.

In transfer-function form the system reads
$\mathbf{x}=(z-1)^{-1}(\mathbf{u}+\mathbf{w})$, with $\mathbf{u}=k\,\mathbf{x}$.
Eliminating $\mathbf{u}$ gives the closed-loop behavior
\begin{equation*}
\mathbf{x}=(z-1-k)^{-1}\mathbf{w},\qquad
\mathbf{u}=k\,(z-1-k)^{-1}\mathbf{w},
\end{equation*}
in which the design map $k$ enters through the inverse $(z-1-k)^{-1}$.

To match the structure \eqref{eq:SLS}, the signal $\tilde{\mathbf{y}}$ feeding
$\mathcal{Q}$ in \eqref{eq:SLS-u} is the state, $\tilde{\mathbf{y}}=\mathbf{x}=(z-1-k)^{-1}\mathbf{w}$,
and $\tilde{\mathbf{u}}=\mathcal{Q}(\tilde{\mathbf{y}})=k\,\tilde{\mathbf{y}}=\mathbf{u}$.
The map $\mathcal{Y}[\Z]$ in \eqref{eq:SLS-y} would therefore have to satisfy
\begin{equation*}
\mathcal{Y}[\Z](\mathbf{w},\mathbf{v})=(z-1-k)^{-1}\mathbf{w}.
\end{equation*}
The right-hand side depends on $k=\mathcal{Q}$, so no $\mathcal{Q}$-independent
$\mathcal{Y}[\Z]$ exists, and \Cref{def:SLS} does not hold. The signal feeding
$\mathcal{Q}$ depends on $\mathcal{Q}$ itself through the inverse $(z-1-k)^{-1}$.
\end{example}

\begin{example}[Nonlinear direct feedback is not system-level]
\label{ex:direct-time}
Consider the scalar nonlinear system \eqref{eq:system} with
$x_{t+1}=f(x_t,u_t,w_t)$, $y_t=x_t$, and the direct state-feedback
architecture $\mathcal A[\Z,{k}]={k}$, $u_t=k(x_t)$, where $k:\mathbb{R} \to \mathbb{R}$ is a nonlinear function to be designed. Unrolling the closed loop from $x_0$,
\begin{align*}
u_0 &= k(x_0),\\
x_1 &= f\bigl(x_0,k(x_0),w_0\bigr),\\
u_1 &= k(x_1)=k\bigl(f(x_0,k(x_0),w_0)\bigr),\\
x_2 &= f\bigl(x_1,k(x_1),w_1\bigr).
\end{align*}
The signal $\tilde{\mathbf{y}}=\mathbf{x}$ supplied to $\mathcal{Q}$ in
\eqref{eq:SLS-u} therefore satisfies, already at $t=2$,
\begin{equation*}
\tilde y_2 = x_2
= f\Bigl(f(x_0,\mathcal{Q}(x_0),w_0),\,
\mathcal{Q}\bigl(f(x_0,\mathcal{Q}(x_0),w_0)\bigr),\,w_1\Bigr),
\end{equation*}
which depends on $\mathcal{Q}$ through the earlier evaluations
$\mathcal{Q}(x_0)$ and $\mathcal{Q}(x_1)$. More generally, $x_t$ is generated
by a recursion containing $\mathcal{Q}$, so the map $\mathcal{Y}[\Z]$
producing $\tilde{\mathbf{y}}$ in \eqref{eq:SLS-y} cannot be independent of
$\mathcal{Q}$, and \Cref{def:SLS} does not hold.

\smallskip

We can also see this at the trajectory level. Let $\mathcal{F}:=\mathrm{Soln}[f]$
be the plant solution operator, so that $\mathbf{x}=\mathcal{F}(\mathbf{u},\mathbf{w})$.
The closed-loop input satisfies
$\mathbf{u}=\mathcal{Q}(\mathbf{x})=\mathcal{Q}(\mathcal{F}(\mathbf{u},\mathbf{w}))$,
hence the realized state and input trajectories are
\begin{equation*}
\mathbf{x}^\star_{\mathcal{Q}}:=\mathcal{F}(\mathcal{Q}(\mathbf{x}_{\mathcal{Q}}^\star),\mathbf{w})=\mathrm{Soln}[\mathcal{F}\circ\mathcal{Q}](\mathbf{w}),\qquad
\mathbf{u}=\mathcal{Q}(\mathbf{x}^\star_{\mathcal{Q}}).
\end{equation*}
Here $\mathbf{x}^\star_{\mathcal{Q}}$ is the realized closed-loop state
$\mathbf{x}$, and the argument at which $\mathcal{Q}$ is evaluated to obtain $\mathbf{u}$ is itself a
function of $\mathcal{Q}$. To match the structure \eqref{eq:SLS}, the signal
feeding $\mathcal{Q}$ in \eqref{eq:SLS-u} would have to be
$\tilde{\mathbf{y}}=\mathbf{x}^\star_{\mathcal{Q}}$, so that
$\tilde{\mathbf{u}}=\mathcal{Q}(\tilde{\mathbf{y}})=\mathbf{u}$. But then
\eqref{eq:SLS-y} would require
$\mathcal{Y}[\Z](\mathbf{w},\mathbf{v})=\mathbf{x}^\star_{\mathcal{Q}}$, and no
$\mathcal{Q}$-independent $\mathcal{Y}[\Z]$ can satisfy this for all
$\mathcal{Q}$.
\end{example}

We now instead showcase how standard parametrizations expose system-level coordinates under this definition. %

\begin{example}[Youla from \Cref{ex:youla-1} continued]
   First, we refer to \Cref{ex:youla-1} for the notation. We show that $\mathcal{Q}$ is a system-level coordinate in the sense of
\Cref{def:SLS} by exhibiting the operators $\mathcal{Y}[\Z]$ and
$\mathcal{B}[\Z]$ of \eqref{eq:SLS}. Under the controller $\mathcal{K}_{\mathcal{Q}}$, the
closed-loop maps from $\mathbf d=(\mathbf w,\mathbf v)$ are affine in $\mathcal{Q}$,
\begin{equation*}
\mathbf y=(\mathcal{X}_r-\mathcal{V}_r\mathcal{Q})\mathcal{U}_l\cP_{21}\mathbf d,
\qquad
\mathbf u=(\mathcal{Y}_r-\mathcal{U}_r\mathcal{Q})\mathcal{U}_l\cP_{21}\mathbf d,
\end{equation*}
\begin{equation*}
\mathbf x=\bigl(\cP_{11}+\cP_{12}(\mathcal{Y}_r-\mathcal{U}_r\mathcal{Q})\mathcal{U}_l\cP_{21}\bigr)\mathbf d.
\end{equation*}

For \eqref{eq:SLS-y}, let the signal feeding $\mathcal{Q}$ be
\begin{equation*}
\tilde{\mathbf y}
:=\mathcal{Y}[\Z](\mathbf w,\mathbf v)
:=\mathcal{U}_l\cP_{21}\mathbf d,
\end{equation*}
which is independent of $\mathcal{Q}$. Then \eqref{eq:SLS-u} gives
$\tilde{\mathbf u}=\mathcal{Q}(\tilde{\mathbf y})=\mathcal{Q}\,\mathcal{U}_l\cP_{21}\mathbf d$. For
\eqref{eq:SLS-b}, define the $\mathcal{Q}$-independent affine operator
\begin{equation*}
\mathcal{B}[\Z] : (\mathbf{w}, \mathbf{v}, \mathbf{a}) \mapsto
\begin{bmatrix}
\cP_{11}\mathbf d+\cP_{12}\mathcal{Y}_r\mathcal{U}_l\cP_{21}\mathbf d-\cP_{12}\mathcal{U}_r\,\mathbf a \\
\mathcal{X}_r\mathcal{U}_l\cP_{21}\mathbf d-\mathcal{V}_r\,\mathbf a \\
\mathcal{Y}_r\mathcal{U}_l\cP_{21}\mathbf d-\mathcal{U}_r\,\mathbf a
\end{bmatrix}.
\end{equation*}
Substituting $\mathbf a=\tilde{\mathbf u}=\mathcal{Q}\,\mathcal{U}_l\cP_{21}\mathbf d$
recovers the closed-loop maps above, hence
\begin{equation*}
(\mathbf x,\mathbf y,\mathbf u)
=\mathcal{B}[\Z](\mathbf w,\mathbf v,\tilde{\mathbf u}),
\qquad \tilde{\mathbf u}=\mathcal{Q}(\mathcal{Y}[\Z](\mathbf w,\mathbf v)).
\end{equation*}
The operators $\mathcal{Y}[\Z]$ and $\mathcal{B}[\Z]$ are specified
independently of $\mathcal{Q}$, so the Youla architecture exposes $\mathcal{Q}$ as system-level
coordinates.%
\end{example}

\begin{example}[SLS output feedback \cite{wang2019system} is system-level]
\label{ex:sls-of}
For the strictly proper output-feedback plant \eqref{eq:system} with
\begin{equation*}
\mathbf x=(zI-A)^{-1}(B_2\mathbf u+\mathbf w),
\qquad
\mathbf y=C_2\mathbf x+\mathbf v,
\end{equation*}
let the context be $\Z$ with $Z_t=(A,B_2,C_2)$, where $A\in\mathbb{R}^{n\times n}$,
$B_2\in\mathbb{R}^{n\times m}$, and $C_2\in\mathbb{R}^{p\times n}$. The design map
is the stable, proper transfer matrix
\begin{equation*}
\mathcal Q=\begin{bmatrix}\mathcal R&\mathcal N\\\mathcal M&\mathcal L\end{bmatrix}
\in\mathcal{RH}_\infty,
\end{equation*}
where $\mathcal R\in\mathcal{RH}_\infty^{n\times n},~\mathcal N\in\mathcal{RH}_\infty^{n\times p},~
\mathcal M\in\mathcal{RH}_\infty^{m\times n},~
\mathcal L\in\mathcal{RH}_\infty^{m\times p}$, satisfy the achievability constraints:
\begin{equation}
\label{eq:sls-ach}
\begin{aligned}
\begin{bmatrix} zI-A & -B_2 \end{bmatrix}
\begin{bmatrix} \mathcal R & \mathcal N\\ \mathcal M & \mathcal L \end{bmatrix}
&= \begin{bmatrix} I & 0 \end{bmatrix},
\\
\begin{bmatrix} \mathcal R & \mathcal N\\ \mathcal M & \mathcal L \end{bmatrix}
\begin{bmatrix} zI-A\\ -C_2 \end{bmatrix}
&= \begin{bmatrix} I\\ 0 \end{bmatrix}.
\end{aligned}
\end{equation}
The architecture $\mathcal A[\Z,\mathcal Q]$ realizes the controller
\begin{equation*}
    \begin{aligned}
   z\boldsymbol\beta&=z(I-z\mathcal R)\boldsymbol\beta-z\mathcal N\mathbf y, \\
   \mathbf u&=z\mathcal M\boldsymbol\beta+\mathcal L\mathbf y.
\end{aligned}
\end{equation*}

We show that $\mathcal Q$ is a system-level coordinate in the sense of
\Cref{def:SLS} by exhibiting the operators $\mathcal{Y}[\Z]$ and
$\mathcal{B}[\Z]$ of \eqref{eq:SLS} that are independent of $\mathcal{Q}$. For \eqref{eq:SLS-y}, let the signal feeding $\mathcal Q$ be
\begin{equation*}
\tilde{\mathbf y}
:=\mathcal{Y}[\Z](\mathbf w,\mathbf v)
:=\begin{bmatrix}\mathbf w\\ \mathbf v\end{bmatrix}.
\end{equation*}
Then \eqref{eq:SLS-u} gives
\begin{equation*}
\tilde{\mathbf u}
=\mathcal Q(\tilde{\mathbf y})
=\begin{bmatrix}
\mathcal R\mathbf w+\mathcal N\mathbf v\\
\mathcal M\mathbf w+\mathcal L\mathbf v
\end{bmatrix}
=:\begin{bmatrix}\tilde{\mathbf x}\\ \tilde{\mathbf u}_c\end{bmatrix}.
\end{equation*}
For \eqref{eq:SLS-b}, define the map
\begin{equation*}
\mathcal{B}[\Z]:\left(\!\mathbf w,\mathbf v,
\begin{bmatrix}\mathbf a\\ \mathbf b\end{bmatrix}\right)
\mapsto \left(\mathbf a,\;C_2\mathbf a+\mathbf v,\;\mathbf b\right).
\end{equation*}
The achievability constraints \eqref{eq:sls-ach} impose
$\mathbf x=\mathcal R\mathbf w+\mathcal N\mathbf v=\tilde{\mathbf x}$ and
$\mathbf u=\mathcal M\mathbf w+\mathcal L\mathbf v=\tilde{\mathbf u}_c$, hence
\begin{equation*}
(\mathbf x,\mathbf y,\mathbf u)
=\mathcal{B}[\Z](\mathbf w,\mathbf v,\tilde{\mathbf u}),
\qquad \tilde{\mathbf u}=\mathcal Q(\mathcal{Y}[\Z](\mathbf w,\mathbf v)).
\end{equation*}
The operators $\mathcal{Y}[\Z]$ and $\mathcal{B}[\Z]$ are specified
independently of $\mathcal Q$. Therefore, the design maps $\mathcal{Q}$ are system-level coordinates.
\end{example}

\subsection{Constraint Inheritance through System-level Coordinates}\label{subsec:syslevel_coordinates}

By \Cref{def:SLS}, the closed-loop behavior depends on the design
variable $\mathcal Q$ through an explicit composition with the fixed
maps $\mathcal Y[\Z]$ and $\mathcal B[\Z]$. This allows us to trace
how constraints on $\mathcal Q$ affect the closed-loop responses.
Properties such as stability and locality are inherited when the
fixed maps preserve them under this composition. 
In contrast, standard direct controller synthesis as in \Cref{ex:direct-time,ex:statefeedback-nonSL,ex:static} forces a controller design variable to be embedded within a feedback loop. Therefore, the state $\mathbf x$ depends on the control input, which recursively depends on $\mathbf{x}$. Algebraically, this yields an implicit fixed-point equation $\mathbf x = \mathcal{F}(\mathbf x, \mathcal{Q}, \mathbf w)$ where $\mathcal{F}$ represents the composition of the open-loop plant dynamics \eqref{eq:system} with the feedback controller parameterized by $\mathcal{Q}$. To compute the actual closed-loop trajectory, one must resolve this cyclic dependency by applying a solution operator: $\mathbf x = \mathrm{Soln}[\mathcal{F}(\cdot, \mathcal{Q})](\mathbf w)$. Because $\mathcal{Q}$ is embedded \emph{inside} this implicit mapping, analyzing how variations in $\mathcal{Q}$ affect $\mathbf x$ is analytically challenging, and enforcing performance constraints typically results in a non-convex optimization problem. 

While system-level coordinates do not eliminate all computational complexity, \Cref{def:SLS} enables the optimization over the coordinates to structurally bypass the cyclic $\mathrm{Soln}[\cdot]$. The following example illustrates this principle for sparsity
constraints.

\begin{example}[Sparsity Subspace Constraints]
\label{ex:sparsity}
In this example, we continue with the system setup and notation in \Cref{ex:lmi} where the dynamics is \eqref{eq:lti-ss}. 
Suppose the objective is to synthesize a stabilizing state-feedback controller $\K$ subject to a sparsity subspace constraint, e.g., if the controller is static $\K = K$, then matrix $K$ must belong to a sparsity subspace $\mathcal{S}$. 

Recall that the LMI controller architecture defined in \eqref{eq:lmi-arch} outputs a static gain controller $K = \mathcal{A}[\Z, \mathcal{Q}] = YX^{-1}$ with $\Q = (X,Y)$. 
This coordinate choice enables the property of closed-loop stability to be mapped to an affine constraint on $\mathcal{Q}$ where the synthesis reduces to a convex Linear Matrix Inequality:
$$\begin{bmatrix} X & (AX+BY)^\top \\ AX+BY & X \end{bmatrix} \succ 0 \,.$$
However, despite this convexity for synthesizing stabilizing controllers, $(X, Y)$ does not constitute a system-level coordinate. To see why, we evaluate the state component of the closed-loop behavior, namely the state response $\mathbf x$ to disturbances $\mathbf w$:
$$\mathbf x = \big(zI - A - B(YX^{-1})\big)^{-1}\mathbf w \,.$$
Because $X$ and $Y$ are embedded strictly inside a rational matrix inverse, computing the closed-loop trajectory requires applying the $\mathrm{Soln}$ operator to resolve the cyclic dependency, similar to \Cref{ex:statefeedback-nonSL}. Indeed, if we require $YX^{-1} \in \mathcal{S}$, classical state-space approaches typically resort to restricting the Lyapunov matrix $P$ to a block-diagonal or separable structure \cite{langbort2004distributed, dandrea2003distributed}. However, this restricts the analysis to completely decoupled Lyapunov functions, introducing conservatism that often renders the problem infeasible for highly coupled systems~\cite{wang2019system}.

On the other hand, consider the system-level coordinate through SLS and the notation in \Cref{ex:sls-of}. In the state-feedback setting, the achievability constraints reduce to
\begin{equation}\label{eq:sls_achievability_sf}
    [zI - A \quad -B] \begin{bmatrix} \mathcal{R} \\ \mathcal{M} \end{bmatrix} = I\,.
\end{equation}
\textcolor{black}{Here, $R,M\in z^{-1}\mathcal{RH}_{\infty}$. The corresponding
state-feedback controller is $\mathcal K=MR^{-1}$ and admits
the SLS realization
\begin{equation*}
\widehat{\mathbf w}
    =\mathbf x+(I-zR)\widehat{\mathbf w},
\qquad
\mathbf u=zM\widehat{\mathbf w}.
\end{equation*}
Sparsity constraints on $R$ and $M$ directly specify the
off-diagonal sparsity of the transfer matrices $I-zR$ and $zM$ used
in this realization.}
This coordinate representation also connects to the convex optimal control problem formulation that has been widely used across prior SLS literature~\cite{wang2019system,wang2014llqr,li2022slsstruct}, and enables additional advantages such as separability and distributed implementation~\cite{tseng2020slsdeploy}:
\begin{equation}\label{eq:sls_optctrl_original}
\begin{aligned}
    &\min_{\{\Phi_x,\Phi_u\}}\quad g(\Phi_x,\Phi_u)\\
    \text{s.t.}\hskip.3cm &\begin{bmatrix} zI-A & -B \end{bmatrix}\begin{bmatrix} \Phi_x \\ \Phi_u \end{bmatrix}=I,\hskip.2cm (\Phi_x,\Phi_u)\in\mathcal S.
\end{aligned}
\end{equation}
\end{example}

System-level coordinates make the induced closed-loop trajectories explicit in the design map, while the controller architecture provides its feedback realization. Optimization within an admissible coordinate class can therefore retain the corresponding guarantees as the design map varies. The task in each section of Part II is to construct a suitable architecture, characterize its admissible coordinates, and establish the properties preserved by the resulting closed loop.

\textcolor{black}{In \eqref{eq:sls_optctrl_original}, $(\Phi_x,\Phi_u)=(R,M)$ and $\mathcal S$ denotes
a prescribed subspace of closed-loop response pairs.
These constraints specify response locality and the associated
interconnection structure of the SLS realization.
The recovered controller transfer matrix $\mathcal K=MR^{-1}$
may be dense. Enforcing a prescribed sparsity pattern on
$\mathcal K$ requires additional structural conditions such as those established through Sparsity Invariance (SI) \cite{furieri2020sparsity}.}

\paperpart{\textbf{Part II -- Learning, Adaptation, and Certification}}
\begingroup

In Part II, we apply the system-level coordinates introduced in Part I to four settings in learning, adaptation, and certification. For each setting, we specify the context, design map, and controller architecture, then state the resulting closed-loop guarantees and their assumptions. Table~\ref{tab:part2-overview} {summarizes} the constructions.
\endgroup

\begin{table*}[t]
\centering
\caption{Summary of the system-level coordinates used in Part II.}
\label{tab:part2-overview}

\footnotesize
\renewcommand{\arraystretch}{1.20}
\setlength{\tabcolsep}{3pt}

\begin{tabular}{
    >{\raggedright\arraybackslash}m{0.105\textwidth}
    >{\centering\arraybackslash}m{0.245\textwidth}
    >{\centering\arraybackslash}m{0.245\textwidth}
    >{\centering\arraybackslash}m{0.175\textwidth}
    >{\centering\arraybackslash}m{0.17\textwidth}
}
\toprule

\textbf{Setting}
&
\textbf{Context}
&
\textbf{Coordinate $\mathcal Q$}
&
\textbf{Architecture}
&
\textbf{By-design properties}
\\
\midrule

\textbf{Sec.~\ref{sec:sls-mjls}}\\
MJLS
&
\begin{tabular}{@{}c@{}}
\textit{Observed mode:}\\[2pt]
$Z_t=(\eqref{eq:basic_mjls_sls_context}$, \text{mode }$\xi_t$)
\\[5pt]
\textit{Unobserved mode:}\\[2pt]
$Z_t=
(\eqref{eq:basic_mjls_sls_context}, \eta_t \text{ as in}~\eqref{eq:mjls_information_state})$
\end{tabular}
&
\begin{tabular}{@{}c@{}}
\textit{Observed mode:}\\[2pt]
$\mathcal Q=
\{(\Phi_x^m,\Phi_u^m)\}_{m\in\mathcal X}$
\\[5pt]
\textit{Unobserved mode:}\\[2pt]
$\mathcal Q_t=
(\Phi_x^{(t)},\Phi_u^{(t)})$
\end{tabular}
&
Identification–synthesis architecture \(\eqref{eq:mode_scheduled}\)
&
Locality / FIR

modewise stability

robust stability
via \(\eqref{eq:mjls_achievability_robust}\)
\\

\addlinespace[3pt]
\cmidrule(lr){1-5}
\addlinespace[3pt]

\textbf{Sec.~\ref{sec:predsls}}\\
PredSLS
&
\(\begin{gathered}
Z_t=(\text{\textit{system model }}\eqref{eq:linear-dynamics}-\eqref{eq:kappa-neighborhood},\\
\kappa,T,Q,R,Q_T,\\
\text{\textit{disturbance predictions }}\widehat{\mathbf w})
\end{gathered}\)
&
\(\mathcal Q=
(\Phi^{\mathrm x},
 \widehat{\Phi}^{\mathrm x},
 \Phi^{\mathrm u},
 \widehat{\Phi}^{\mathrm u})\),

subject to
\(\eqref{eq:cl-constraints}\)
&
Controller
reconstruction
\(\eqref{eq:predsls-controller}\)
&
Internal stability

\(\kappa\)-locality
\\

\addlinespace[3pt]
\cmidrule(lr){1-5}
\addlinespace[3pt]

{\color{black}\textbf{Sec.~\ref{sec:nonlinear-slc}}\par
Nonlinear control / RL}
&
{\color{black}
\textit{Discrete time}\par
Fixed context in \eqref{eq:nl-context}
\(\begin{gathered}
Z_t=(f,f_b,h_b,\rho,
\xi_0,\widehat x_0,\eta_t)
\end{gathered}\)
\par\smallskip
\textit{Continuous time}\par
Fixed $f,f_b,h_b,\rho,\xi(0),\widehat x(0)$
in \eqref{eq:nl-ct-policy}}
&
{\color{black}
$\mathcal Q:\mathbf e\mapsto\mathbf r$
\par\smallskip
\textit{Discrete time}\par
$\ell_p$-input-state stable $(q,r)$-{realization}
in \eqref{eq:nl-policy} or \eqref{eq:nl-mad}
\par\smallskip
\textit{Continuous time}\par
$L_p$-input-state stable $(q,r)$-{realization}
in \eqref{eq:nl-ct-policy}}
&
{\color{black}
\textit{Discrete time}\par
Policy \eqref{eq:nl-policy}
\par\smallskip
MAD extension \eqref{eq:nl-mad} with fixed $D_t$
satisfying \eqref{eq:nl-mad-bound}
\par\smallskip
\textit{Continuous time}\par
Policy \eqref{eq:nl-ct-policy}}
&
{\color{black}
\textit{Discrete time}\par
Stability and completeness
(Thm.~\ref{th:nl-state-space}, Prop.~\ref{prop:nl-mad})
\par\smallskip
\textit{Continuous time}\par
Stability and completeness with $L_p$-IS stable auxiliary system
\eqref{eq:nl-ct-auxiliary} (Thm.~\ref{th:nl-continuous-time})}
\\

\addlinespace[3pt]
\cmidrule(lr){1-5}
\addlinespace[3pt]

\textbf{Sec.~\ref{sec:slc-algorithm-design}}\\
Algorithm design
&
$Z_t=(f,\beta,\eta)$
&
$\mathcal Q= \mathcal V[f]$, $\mathcal{V}[f](x_0)\in\ell_2^d$
&
Algorithm realization
\(\eqref{eq:l2o-architecture}\)
&
Convergence and
completeness
(Thm.~\ref{th:l2o-slc})
\\

\bottomrule
\end{tabular}
\end{table*}

\section{SLS for Markovian Jump Linear Systems}
\label{sec:sls-mjls}
One of the most natural extensions of LTI SLS is to go beyond systems with fixed parameters and fixed interconnection topology. 
In large-scale cyberphysical networks, for example, the physical topology may change abruptly due to link failures, switching operations, scheduling changes, or environmental effects.
Markovian jump systems (MJS), or more specifically, Markovian jump \emph{linear} systems (MJLS), provide a standard model for such phenomena, where the dynamics switch according to a finite-state Markov chain.

\begin{figure}[t]
    \centering
    \includegraphics[width=0.9\linewidth]{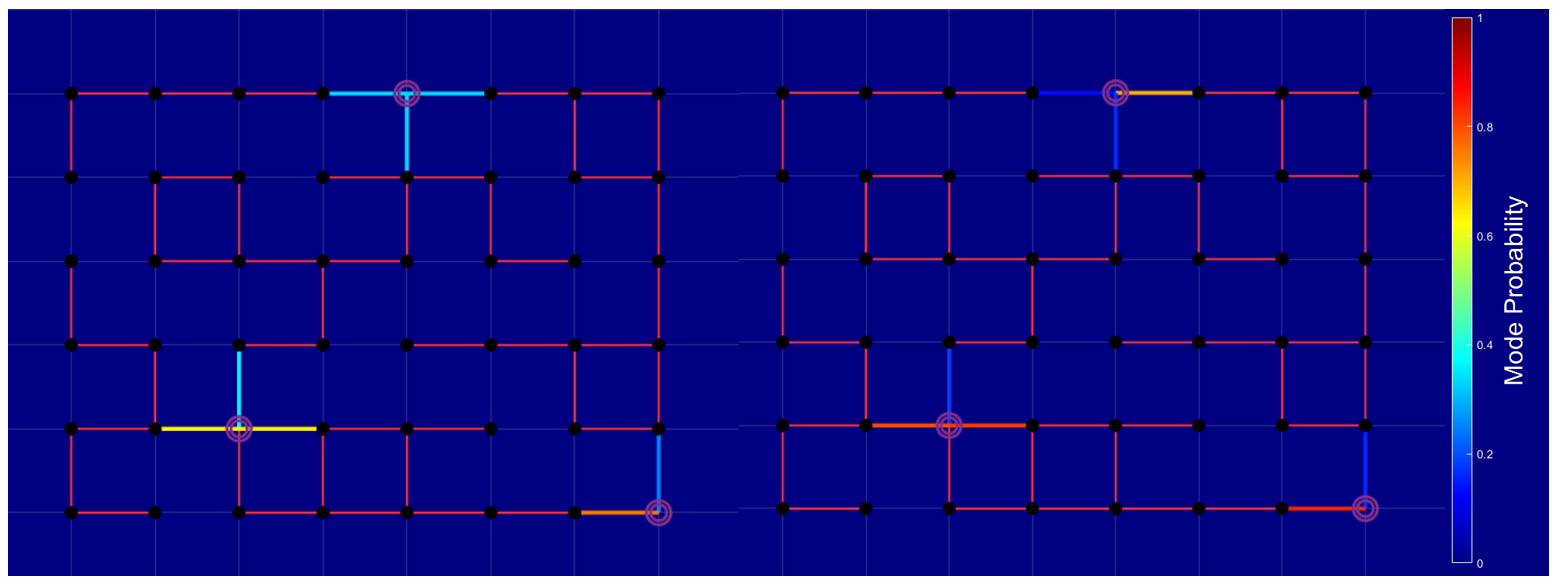}
    \caption{Sample MJLS for a $6\times 8$ rectangular grid; the different modes correspond to distinct topological changes.
    Mode likelihood probabilities are identified using the process described in \Cref{subsec:sls_mjls_robadapt} (and~\cite{han24cdc}).
    }
    \label{fig:han24cdc}
\end{figure}

In this setting, we consider the following MJLS form of the dynamics~\eqref{eq:system}:
\begin{equation}\label{eq:system_mjls}
    x_{t+1}=A_{\xi_t}x_t+B_{\xi_t}u_t+w_t,
\end{equation}
and, when measurements are involved,
\begin{equation}\label{eq:measurement_mjls}
    y_t=C_{\xi_t}x_t+v_t.
\end{equation}
Here $\xi_t\in\mathcal{X}:=\{1,\dots,M\}$ is the mode, generated by a Markov chain with transition probability matrix $\Pi$. 
Distinct modes $m\in\mathcal{X}$ may generally correspond to different system configurations, and hence to different system matrices $(A_m,B_m,C_m)$.
We here restrict our focus to the case where they correspond to different network topologies $\mathcal{G}(m)=(\mathcal{V},\mathcal{E}(m))$; an example is shown in \Cref{fig:han24cdc}.

SLS-based approaches to MJLS can be viewed as modewise extensions of the LTI system-level parametrization, where each mode is treated as a frozen LTI plant and online (possibly uncertain) information about the switching signal is used to robustly combine localized system responses~\cite{han20l4dc,han24cdc,sung25cdc}. 
This perspective is especially useful for large-scale networked systems with abruptly changing topology, since locality and FIR constraints can still be imposed directly on the closed-loop responses associated with each configuration. 
Concretely, recall the state-feedback SLS coordinate introduced in \Cref{subsec:syslevel_coordinates} and \eqref{eq:sls_achievability_sf}.
For an LTI plant $(A,B)$, the system-level coordinate $\Q=(\Phi_x,\Phi_u)$ directly parametrizes the closed-loop responses from the disturbance $\mathbf{w}$ to the state and input, $\mathbf{x}=\Phi_x\mathbf{w}$ and $\mathbf{u}=\Phi_u\mathbf{w}$, subject to the affine achievability constraint as used in~\eqref{eq:sls_optctrl_original}.
For a fixed MJLS mode $m$, the same coordinate is obtained simply by setting $(A,B)=(A_m,B_m)$.
Thus, the constructions below retain the classical LTI SLS response coordinate; the new issue is how these mode-conditioned coordinates are selected or synthesized as information about the active mode evolves.

In this section, we use the language of system-level coordinates to organize these modewise and adaptive constructions through the distinction between the fixed context $\Z$, the system-level design coordinate $\Q$, and real-time mode information generated during operation.
For robust-adaptive SLS of MJLS, the context $\Z$ contains the model family, Markov transition structure, locality/FIR constraints, and performance specifications, all of which are specified independently of the realized system trajectory.
Mode-consistency information, such as a consistent set~\cite{han20l4dc} or a likelihood distribution over modes~\cite{han24cdc}, is instead generated online from the real-time trajectories and is used to select or synthesize a localized closed-loop response.
For MJLS with unobserved modes, the system-level-coordinate interpretation is therefore best understood in a frozen-time sense: at each time $t$, conditioning on the currently available mode information yields an SLS response coordinate $\Q_t$ for the corresponding frozen uncertainty description.
A dual construction arises in distributed estimation~\cite{sung25cdc}, where the response variables are estimator responses based on $(A,C)$ rather than controller responses based on $(A,B)$, and are embedded inside mode-dependent local filters.

\subsection{Robust-Adaptive SLS MJLS}\label{subsec:sls_mjls_robadapt}
The simplest system-level approach to MJLS treats each mode as a separate LTI plant. 
In this setting, the SLS achievability constraint is standard per mode, with $\Phi_x^m,\Phi_u^m\in z^{-1}\mathcal{RH}_\infty$, together with any locality and FIR constraints.
The resulting modewise SLS problem transforms from~\eqref{eq:sls_optctrl_original} to
\begin{equation}\label{eq:modewise_sls_original}
\begin{aligned}
    &\min_{\{\Phi_x^m,\Phi_u^m\}}\quad g_m(\Phi_x^m,\Phi_u^m)\\
    \text{s.t.}\hskip.3cm &\begin{bmatrix} zI-A_m & -B_m \end{bmatrix}\begin{bmatrix} \Phi_x^m \\ \Phi_u^m \end{bmatrix}=I,\hskip.2cm (\Phi_x^m,\Phi_u^m)\in\mathcal S_m.
\end{aligned}
\end{equation}
If the current mode $\xi_t$ is known, the controller simply selects the response corresponding to $\xi_t$. 
The baseline context used for this approach is the constant sequence $\Z=(Z_t)_{t\geq0}$ with
\begin{equation}\label{eq:basic_mjls_sls_context}
    Z_t = \left(\{A_m,B_m,\mathcal{G}(m)\}_{m\in\mathcal{X}}, \mathcal{X}, \Pi, \{\mathcal{S}_m,g_m\}_{m\in\mathcal{X}}, d, T\right),
\end{equation}
while the design variable is the library of modewise responses $\Q = \left\{(\Phi_x^m,\Phi_u^m)\right\}_{m\in\mathcal{X}}$, and the architecture $\A[\Z,\Q]$ is the mode-scheduled disturbance-feedback realization
\begin{subequations}\label{eq:mode_scheduled}
    \begin{align}
        \hat{x}_{t+1} &= \sum_{\tau=1}^{T-1}\Phi_x^{\xi_t}[\tau+1]\hat{w}[t-\tau],
        \\
        u_t &= \sum_{\tau=1}^{T}\Phi_u^{\xi_t}[\tau]\hat{w}[t-\tau],
        \\
        \hat{w}[t] &= x_{t+1}-\hat{x}_{t+1}.
    \end{align}
\end{subequations}
Here, the context $\Z$ remains fixed as in \eqref{eq:basic_mjls_sls_context}.
We regard the observed mode $\xi_t$ as part of the controller's real-time information (equivalently, the measured output may be augmented by $\xi_t$).
Thus, no new response parametrization is required in the observed-mode case: $\Q=\{\Q_m\}_{m\in\mathcal{X}}$ is simply a library of the ordinary LTI system-level coordinates of~\eqref{eq:sls_achievability_sf}, indexed by mode.

If the mode $\xi_t$ is unknown at each time $t$, one natural extension is via \emph{robust-adaptive SLS MJLS}, which employs an identify-then-control process.
Instead of committing to a single identified mode, the method represents possible modifications to the system dynamics by maintaining a local consistency measure over modes.
At each time step, online state and input data $(x_t,u_t,x_{t+1})$ is used to de-emphasize candidate models that are inconsistent with the observed data under an assumed disturbance bound.
One choice of consistency measure is through a consistent set $\mathcal{C}_i[t] \subseteq \mathcal{X}$, which contains all modes compatible with the local information~\cite{han20l4dc}. 
Another option is a likelihood probability vector $p_i[t] = (p_{i,1}[t],\ldots,p_{i,M}[t])$, where $p_{i,m}[t]$ measures the local belief that the system is in mode $m$~\cite{han24cdc}; one may notice the consistent set variant is actually the case where the likelihood probability distribution is uniform over the set of plausible modes.
We emphasize these quantities are updated only from \emph{local} data, and can possibly be exchanged over a communication graph via consensus in order to sharpen each subsystem's estimate of the true mode.

In this case of the unknown mode, 
the context $\Z$ remains fixed as in \eqref{eq:basic_mjls_sls_context}.
We instead introduce an online \emph{mode-information state}
\begin{align}\label{eq:mjls_information_state}
    &\eta_t :=\\
    &\left\{
    \begin{array}{ll}
        \{\mathcal{C}_i[t]\}_{i\in\mathcal{V}},
        & \text{for set-membership mode identification},\\[1mm]
        \{p_i[t]\}_{i\in\mathcal{V}},
        & \text{for likelihood-based mode identification}.
    \end{array}
    \right.\notag
\end{align}
Unlike the context $\Z$, the information state $\eta_t$ is generated causally from the real-time system trajectories through a predetermined mode-identification rule.
We denote this abstractly by
\begin{equation}\label{eq:mjls_information_update}
    \eta_{t+1} = \mathcal{I}[\Z] \left(\eta_t,x_{t+1},x_t,u_t\right),
\end{equation}
where the mode-identification map $\mathcal{I}$ is fixed before the system is run.
Conditioned on $\eta_t$, rather than maintaining an entire library of independently synthesized responses $\{(\Phi_x^m,\Phi_u^m)\}_{m\in\mathcal{X}}$, the robust-adaptive construction synthesizes a single response that simultaneously accounts for all currently plausible modes.
Accordingly, at time $t$ the frozen-time system-level response is
\begin{equation*}
    \Q_t := \left(\Phi_x^{(t)},\Phi_u^{(t)}\right).
\end{equation*}
For each subsystem $i$, this response is obtained from a localized simultaneous-stabilization problem of the form~\eqref{eq:modewise_sls_original}:
\begin{equation*}
    \min_{\lambda_i[t],\Phi_i^{(t)}} g(\lambda_i[t],\Phi_i^{(t)})
\end{equation*}
subject to locality/FIR constraints and the following \emph{relaxed achievability constraints}
\begin{equation}\label{eq:mjls_achievability_robust}
    \sum_{\tau=1}^{T} \left\| \Delta_{i,\tau}(A_m,B_m,\Phi_x^{(t)},\Phi_u^{(t)}) \right\| \leq \lambda_{i,m}[t],\hskip.2cm \forall m\in\mathcal{X},
\end{equation}
where $\Phi_{i}^{(t)} := \{\Phi_{x,i}^{(t)}, \Phi_{u,i}^{(t)}\}$ are the system responses synthesized at time $t$ for subsystem $i\in\mathcal{V}$, and $\lambda_i[t]$ is a vector of mode-dependent robustness margins. 

In contrast to the previous known mode case, the relaxed achievability constraint~\eqref{eq:mjls_achievability_robust} enables \emph{robust adaptation} in the SLS MJLS framework: the SLS controller may be synthesized against this entire uncertainty set, rather than requiring the unknown mode to be identified perfectly before synthesizing the controller.
In summary, as long as the SLS response satisfies an approximate achievability constraint with sufficiently small robustness margin for every candidate model in the current uncertainty set, the resulting disturbance-feedback realization remains stabilizing.
Concrete implementations of the constraints differ depending on what consistency measure is chosen; one can check~\cite{han20l4dc} for the consistency set case, and~\cite{han24cdc} for the likelihood weighting case.

Importantly, the adaptive nature of this construction does not require the context $\Z$ or the controller architecture itself to depend on the realized trajectory.
Rather, the mode-identification rule, response-synthesis procedure, and disturbance-feedback realization together form a fixed adaptive architecture.
What evolves online are its internal mode-information state $\eta_t$ and the corresponding frozen-time response $\Q_t$.

More explicitly, the adaptive procedure can be viewed schematically as
\begin{equation*}%
    \eta_t \xrightarrow{\text{SLS synthesis}}
    \Q_t = \left(\Phi_x^{(t)},\Phi_u^{(t)}\right) \xrightarrow{\text{disturbance-feedback realization}}
    u_t,
\end{equation*}
where $\eta_t$ itself is updated from real-time data according to~\eqref{eq:mjls_information_update}.
Both the identification and synthesis rules are specified in advance; only their outputs evolve with the observed trajectory.

The system-level-coordinate interpretation is therefore a \emph{frozen-time} one.
For each fixed $t$, conditioning on $\eta_t$ yields a fixed uncertainty description, and the synthesized $\Q_t$ is an ordinary localized SLS response coordinate for that frozen problem.
The complete robust-adaptive scheme should thus be understood as a causal sequence of system-level response synthesis problems embedded within a fixed adaptive architecture, rather than as a single static system-level coordinate.

\subsection{A Markov-Coupled System-Level Synthesis Surrogate}
Motivated by classical MJLS optimal control where the Riccati equations are coupled across modes through the Markov transition matrix~\cite{chizeck1988mjlqr,costa1993mjlqr}, a more Markov-aware system-level formulation could instead incorporate the transition probabilities directly into the system-level constraints.
In such a formulation (see, e.g.,~\cite{sung26cdc}), the design variable $\Q$ becomes a stacked response-like coordinate whose components are coupled through the Markov chain.
As of recent work~\cite{sung26cdc}, this Markov-coupled affine relation should be interpreted as a necessary condition and a convex synthesis surrogate rather than as a complete achievability parametrization of all implementable MJLS closed-loop maps.
Developing a full system-level achievability theory for MJLS remains important for future work.

We first introduce mode-dependent FIR system response coefficients $\Phi_x^s[k] \in \mathbb{R}^{n_x \times n_x}$ and $\Phi_u^s[k] \in \mathbb{R}^{n_u \times n_x}$, for each mode $s \in \mathcal{X}$ and time step $k = 1, \ldots, T$, i.e., $\boldsymbol{\Phi}_x^s\triangleq \sum_{k=1}^T z^{-k}\Phi_x^s[k]$ and likewise for $\boldsymbol{\Phi}_u^s$. We define the stacked variables
\begin{align}
    \bar{\Phi}_x[k] &\triangleq \begin{bmatrix} \Phi_x^1[k] \\ \vdots \\ \Phi_x^M[k] \end{bmatrix} \in \mathbb{R}^{Mn_x \times n_x},\notag\\
    \bar{\Phi}_u[k] &\triangleq \begin{bmatrix} \Phi_u^1[k] \\ \vdots \\ \Phi_u^M[k] \end{bmatrix} \in \mathbb{R}^{Mn_u \times n_x},
    \label{eq:stacked}
\end{align}
along with the block-diagonal system matrices
\(
    \mathcal{A} = \mathrm{blkdiag}(A_1, \ldots, A_M), \quad
    \mathcal{B} = \mathrm{blkdiag}(B_1, \ldots, B_M),
\)
the mode-coupling matrices
\begin{align*}
    \mathcal{P}_x &\triangleq \Pi^\top \otimes I_{n_x} \in \mathbb{R}^{Mn_x \times Mn_x},\\
    \mathcal{P}_u &\triangleq \Pi^\top \otimes I_{n_u} \in \mathbb{R}^{Mn_u \times Mn_u}.
\end{align*}
and a replicated identity (to be used later for convenience)
\begin{equation*}
    E \triangleq \mathbf{1}_M \otimes I_{n_x} \in \mathbb{R}^{Mn_x \times n_x},
\end{equation*}
where $\mathbf{1}_M$ denotes the $M$-dimensional column vector of ones.
We formulate the \emph{localized Markov jump linear quadratic regulator (L-MJ-LQR)} optimal control problem as follows:
\begin{equation}
    \min_{\{\bar{\Phi}_x[k],\, \bar{\Phi}_u[k]\}_{k=1}^{T}}
    \sum_{k=1}^{T}\left(
        \bigl\|\mathbf{W}_{x,k}^{1/2}\bar{\Phi}_x[k]\bigr\|_F^2
        +
        \bigl\|\mathbf{W}_{u,k}^{1/2}\bar{\Phi}_u[k]\bigr\|_F^2
    \right).
    \label{eq:lmjlqr_cost}
\end{equation}
\begin{align}
    \text{subject to} \hskip.2cm
    & \begin{bmatrix} zI - \mathcal{A}\mathcal{P}_x & -\mathcal{B}\mathcal{P}_u \end{bmatrix}
      \begin{bmatrix} \bar{\Phi}_x(z) \\ \bar{\Phi}_u(z) \end{bmatrix} = E,
      \tag{C1} \label{eq:C1} \\
    & \boldsymbol{\Phi}_x^s,\, \boldsymbol{\Phi}_u^s \in \tfrac{1}{z}\mathcal{RH}_\infty \cap \mathcal{S}_{x,u}^{s},
      \quad \forall\, s \in \mathcal{X}\;\;\ 
      \tag{C2} \label{eq:C2}
\end{align}
where $\mathbf{W}_{x,k}$ and $\mathbf{W}_{u,k}$ are time-varying, probability-weighted block-diagonal matrices (defined later in \eqref{eq:mjlqr_weights}), 
and $\mathcal{S}_{x,u}^{s}$ in \eqref{eq:C2} encodes the mode-dependent locality constraints.
Since \eqref{eq:C1} is affine in $(\bar{\Phi}_x,\bar{\Phi}_u)$ and \eqref{eq:C2} imposes convex locality/FIR constraints, the problem \eqref{eq:lmjlqr_cost} is a convex quadratic program.

\begin{proposition}[Necessary Affine Constraint]
\label{prop:achievability}
    Consider the MJLS \eqref{eq:system_mjls} with initial conditions $\mathbf{x}[0]{\,=\,}0$, $\mathbf{u}[0]{\,=\,}0$, and let $(\bar{\Phi}_x,\bar{\Phi}_u)$ denote the stacked mode-dependent system responses defined in \eqref{eq:stacked}.
    Then $(\bar{\Phi}_x, \bar{\Phi}_u)$ satisfies
    \eqref{eq:C1}.
\end{proposition}
The proof of this result follows case-by-case on the value of $k$.
The full proof can be found in~\cite{sung26cdc}.
Note that the coupling structure of \eqref{eq:C1} is directly analogous to that of the CARE in the standard MJ-LQR problem~\cite{Costa2004_MJLS}, where each mode-dependent value function $P_s$ must be solved simultaneously across all modes due to inter-mode coupling. The L-MJ-LQR problem inherits this structure: the matrices $\mathcal{P}_x$ and $\mathcal{P}_u$ tie $\Phi_x^s[k+1]$ to the responses of all predecessor modes, so $\{\bar{\Phi}_x[k], \bar{\Phi}_u[k]\}$ must be optimized jointly. Crucially, however, this coupling enters only through \emph{affine} constraints, so the L-MJ-LQR problem remains a convex program despite the inter-mode dependence.

The Markov transition structure enters not only through the affine constraint~\eqref{eq:C1}, but also through the performance objective. 
Let $\mu\in\mathbb{R}^{1\times M}$ denote a given initial mode distribution and define
\begin{equation*}
    p_{k+1}=p_k\Pi,\qquad p_0=\mu,
\end{equation*}
so that $p_k=\mu\Pi^k$ and $p_k(s)=\mathbb{P}(\xi_k=s)$. 
We can then define the probability-weighted matrices
\begin{equation}\label{eq:mjlqr_weights}
\begin{aligned}
    \mathbf W_{x,k}
    &:=\operatorname{blkdiag}\!\left(
    p_k(1)W_x^1,\ldots,p_k(M)W_x^M\right),\\
    \mathbf W_{u,k}
    &:=\operatorname{blkdiag}\!\left(
    p_k(1)W_u^1,\ldots,p_k(M)W_u^M\right),
\end{aligned}
\end{equation}
where $W_x^s\succeq0$ and $W_u^s\succ0$ are the state and input weights associated with mode $s$.
Equivalently, the contribution of each mode-conditioned response at time $k$ is weighted by $p_k(s)$, the probability that the Markov chain occupies mode $s$ at that time. 
Hence, in contrast to the modewise formulation of \Cref{subsec:sls_mjls_robadapt}, the transition matrix $\Pi$ affects both the coupling constraint~\eqref{eq:C1} and the relative performance assigned to the different mode-conditioned responses. 
The resulting objective is the finite-horizon Markov-jump analog of the usual $\mathrm H_2$-type LLQR objective for LTI SLS~\cite{wang2014llqr}.
Additionally, the initial distribution $\mu$ and the mode-dependent quadratic weights $\{W_x^s,W_u^s\}_{s\in\mathcal X}$ are fixed design data and may therefore be regarded as additional elements of the context $\Z$.

The second structural ingredient is the locality/FIR constraint~\eqref{eq:C2}. 
For simplicity of exposition, consider a single switching region and identify $\mathcal X$ with its local mode set.
For each mode $s\in\mathcal X$, let $\mathcal L_d^{(s)}$ denote the $d$-hop locality pattern induced by the corresponding network topology $\mathcal G(s)$. Since the mode-conditioned responses are jointly coupled through~\eqref{eq:C1}, we impose a common support capable of accommodating the locality patterns of all modes. 
Define
\begin{equation*}
    \operatorname{supp}(\mathcal S_{x,u}) :=
    \bigcup_{s\in\mathcal X}
    \operatorname{supp}(\mathcal L_d^{(s)}),
\end{equation*}
and let $\mathcal F_T$ denote the FIR constraint of horizon $T$.
Then~\eqref{eq:C2} may be instantiated as
\begin{equation}\label{eq:mjlqr_locality}
    \boldsymbol{\Phi}_x^s,\boldsymbol{\Phi}_u^s \in
    \frac{1}{z}\mathcal{RH}_\infty
    \cap \mathcal S_{x,u}
    \cap \mathcal F_T,
    \quad \forall s\in\mathcal X.
\end{equation}
Thus, locality and FIR structure remain constraints imposed directly on the response variables, just as in standard LTI SLS.
The difference is that the responses for the different modes can no longer be localized independently: because \eqref{eq:C1} couples them through $\Pi$, they must be optimized over a compatible common support.

This construction is conceptually different from the robust-adaptive architecture of \Cref{subsec:sls_mjls_robadapt}. 
There, mode information is inferred online and used to select or synthesize a frozen-time LTI response. 
Here, the Markov transition matrix is incorporated directly into the offline response synthesis: \eqref{eq:C1} couples the mode-conditioned responses, the objective weights them according to the evolving mode distribution, and~\eqref{eq:mjlqr_locality} imposes their common spatio-temporal structure. 
The resulting problem remains convex in the response variables, although, as emphasized above, the Markov-coupled affine constraint is presently a synthesis surrogate rather than a complete system-level achievability characterization.

\subsection{Large-Scale State-Estimation with Information Exchange}\label{subsec:sls_mjls_dkice}
\Cref{subsec:sls_mjls_robadapt} considered robust-adaptive \emph{control}, and unsurprisingly, the same issue appears in the dual problem of distributed \emph{estimation}, where one must reconstruct the state of a large-scale MJLS while inferring the active topology from local measurements. 
In this dual setting, the system-level object is the map from process and measurement noise to estimation error.
For a fixed LTI model with no control input ($u_t\equiv0$), localized distributed Kalman filtering~\cite{wang2015ldkf} can be posed using the SLS achievability constraint
\begin{equation}\label{eq:estimator_achievability}
		\begin{bmatrix} \Phi_w & \Phi_v \end{bmatrix}\begin{bmatrix} zI-A \\ -C \end{bmatrix}=I,\quad \Phi_w,\Phi_v\in z^{-1}\mathcal{RH}_\infty,
\end{equation}
which is clearly dual to~\eqref{eq:sls_achievability_sf}.
The estimation error then satisfies $e = \Phi_w w + \Phi_v v$, and the estimator gain is recovered from $L = -\Phi_w^{-1}\Phi_v$.
The corresponding SLS filtering problem is posed analogously to~\eqref{eq:sls_optctrl_original} with $\Phi_w$ in place of $\Phi_x$, $\Phi_v$ in place of $\Phi_u$, and using achievability constraint~\eqref{eq:estimator_achievability} instead.

\begin{figure}
    \centering
    \includegraphics[width=0.85\linewidth]{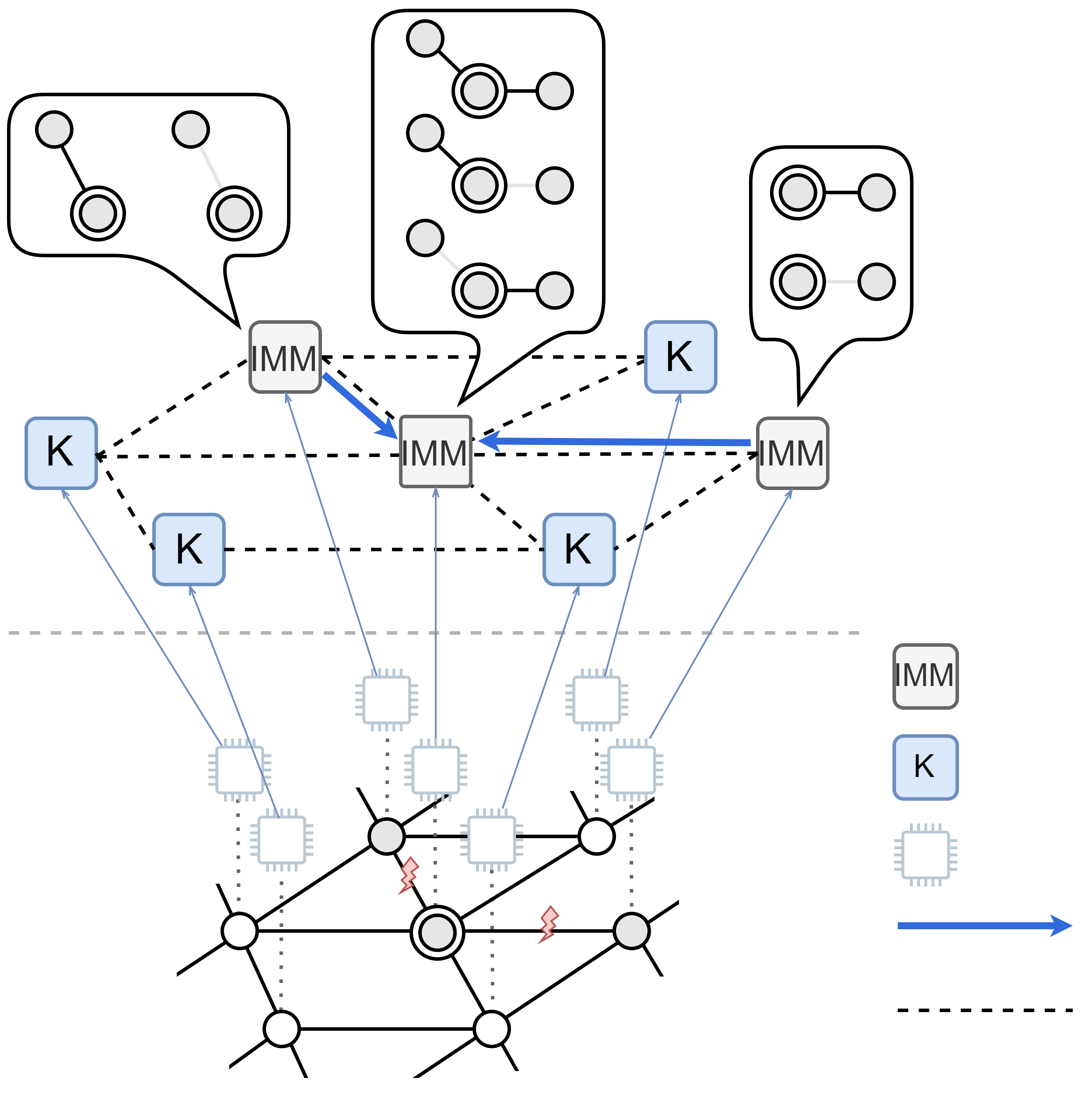}
    \caption{Schematic overview of the distributed state estimation for large-scale networks that switch according to an MJLS. 
    The horizontal dashed line distinguishes the communication layer (top) from the physical layer (bottom).
    The two networks may be subject to topological (mode) changes.}
    \label{fig:sung25cdc}
    \vspace{-.3cm}
\end{figure}

The DKIE/DKICE architectures proposed in~\cite{sung25cdc} further extend this exact estimator-response view by enabling local information exchange among subsystems via consensus methods. 
Due to the unreliability of the physical topology following the system dynamics posed in~\eqref{eq:system_mjls} and~\eqref{eq:measurement_mjls}, each subsystem is categorized based on whether its local network experiences topological changes (i.e., mode uncertainty) or not.
\emph{Static subsystems} use SLS-based localized Kalman filters, while \emph{reconfigurable subsystems} use mode-dependent local filters embedded in an interacting multiple model (IMM) estimator, robustified in a manner similar to the robust adaptive SLS controller described in \Cref{subsec:sls_mjls_robadapt}.
Accordingly, the context is $\Z$ with
\begin{equation*}
    Z_t=\left(\eqref{eq:basic_mjls_sls_context}, G_{\mathrm{comm}}, V^s,V^r, \tau_c\right)
\end{equation*}
where $V^s$ is the set of static subsystems, $V^r$ is the set of reconfigurable subsystems, and $\tau_c$ is the cooperative communication delay playing a role in the information exchange process.

Dual to the controller of \Cref{subsec:sls_mjls_robadapt}, one natural design variable is now given by
\begin{equation*}
    \Q = \left( \{\Phi_w^{(i)},\Phi_v^{(i)}\}_{i\in V^s}, \{K_m^{(i)},P_m^{(i)}\}_{i\in V^r} \right),
\end{equation*}
For the static subsystems, which are individually just LTI systems, this is an exact response coordinate. 
For the reconfigurable subsystems, the local gains and covariances are computed from mode-dependent local SLS subproblems and then used inside the IMM recursions. 
One may regard them as mode-dependent local filter coordinates, but not as a full exact response-coordinate parametrization of the entire IMM architecture.
For each static subsystem, the response coordinate admits the localized estimator realization
\begin{equation*}
    \hat{x}_i[t] = - \sum_{k=1}^{T} \Phi_v^{(i)}[k] y_{\mathcal{V}_i(d)}[t-k],
\end{equation*}
while the corresponding induced estimation-error behavior is
\begin{equation*}
    e_i = \Phi_w^{(i)}w + \Phi_v^{(i)}v,
\end{equation*}
where $y_{\mathcal{V}_i(d)}$ is the subvector of the measurement $y$ local to the $d$-hop neighbors of subsystem $i$, indicated by set $\mathcal{V}_i(d)$.
For further implementation details, we refer the reader to~\cite{sung25cdc}.

Note that all static subsystems $i\in V^s$ fit the system-level-coordinate framework exactly for LTI SLS: once $(\Z,\Q)$ are fixed, the map from disturbances to estimation error becomes explicit, as highlighted by \Cref{subsec:syslevel_coordinates}.
For a reconfigurable subsystem $i\in V^r$, the architecture follows nearly similarly to the robust adaptive SLS controller of \Cref{subsec:sls_mjls_robadapt}.
Each filter uses the mode-dependent gain $K_m^{(i)}$ and covariance $P_m^{(i)}$, weighted by the mode probabilities updated via Bayesian inference as in~\cite{han24cdc}.

Like the controller counterpart of \Cref{subsec:sls_mjls_robadapt}, system-level coordinates are useful to this state-estimation paradigm because they expose which part of the estimator is a genuine response parametrization.
Additional fixed structures, such as the communication graph, consensus protocol, and mode-identification rule, belong to the context and/or predetermined estimator architecture, whereas the evolving mode beliefs are internal real-time information generated by that architecture.
The overall estimator architecture can be viewed as an explicit ``hybrid'' recursion
\begin{equation*}
    \widehat{\mathcal E} = \A[\Z,\Q]: \mathbf{y} \mapsto (\hat{\mathbf{x}},\boldsymbol\mu),
\end{equation*}
where $\boldsymbol\mu$ denotes the collection of local mode-belief trajectories. 

\section{System-Level Coordinates for Communication-Performance Tradeoffs with Unreliable Predictions}
\label{sec:predsls}

Modern control increasingly takes advantage of domain-specific predictions
generated from machine learning, such as probabilistic forecasting for
electricity load \cite{hong2016probabilistic}, generative robot trajectory
forecasting \cite{salzmann2020trajectron++},
foundation models for robot fleets \cite{agaskar2025deepfleet}, and weather
forecasts \cite{bodnar2025weatherfoundationpowergrid}. 
While prediction-based control has a long history in which the predicted
quantity is internal to the controller, such as predictive models (e.g., model predictive control \cite{bemporad1999control,camacho2007mpc,mayne2000constrained}) 
and internal output predictors (e.g., internal model control and the Smith predictor \cite{garcia1982imc,smith1957closer}), 
recent advances have made \emph{direct} forecasts of the exogenous disturbances available. 
As a consequence, direct prediction-based control has gained significant interest \cite{yu2020power,li2022robustness,goel2022power}, especially in domains such as connected vehicles \cite{shen2022energyefficientpredictiveccc} and
power-grid control \cite{cui2025leveraging}.

Motivated by the growing availability of disturbance forecasts, recent work has developed regret and competitive-ratio guarantees for prediction-based control, with LQR serving as a  canonical setting because the clairvoyant offline optimal controller has an affine closed form in terms of the realized future disturbances \cite{goel2022power,martin2024guarantees,yu2020power,lin2021perturbation,goel2023regret,zhang2021regret,baby2022optimal,martin2024regret}. These guarantees, however, are primarily centralized. The controller is assumed to have access to the global state and the relevant disturbance predictions, so the only information limitation being analyzed is temporal: how far ahead the controller can predict and how accurate those predictions are. This does not address the spatial information constraint in large-scale networked systems, where each subsystem can only receive state and prediction information through local communication channels. Recent work on networked control with local information exchange has begun to address this spatial issue, but mostly in idealized regimes such as disturbance-free dynamics \cite{shin2023nearoptimal}, exact predictions \cite{xu2024distributed}, or open-loop-stable systems with spatially decaying structure \cite{zhang2023networklqr}, where increasing the communication range gives a monotone improvement. However, intuitively, once prediction errors are accounted for jointly with communication constraints, such monotonicity can fail: enlarging the communication neighborhood reduces suboptimality caused by localized control and information exchange, but also propagates prediction errors. Thus, scalable networked control with unreliable predictions requires treating prediction, real-time feedback, and communication in a unified approach.

\begin{figure}[t]
    \centering
\includegraphics[width=\linewidth]{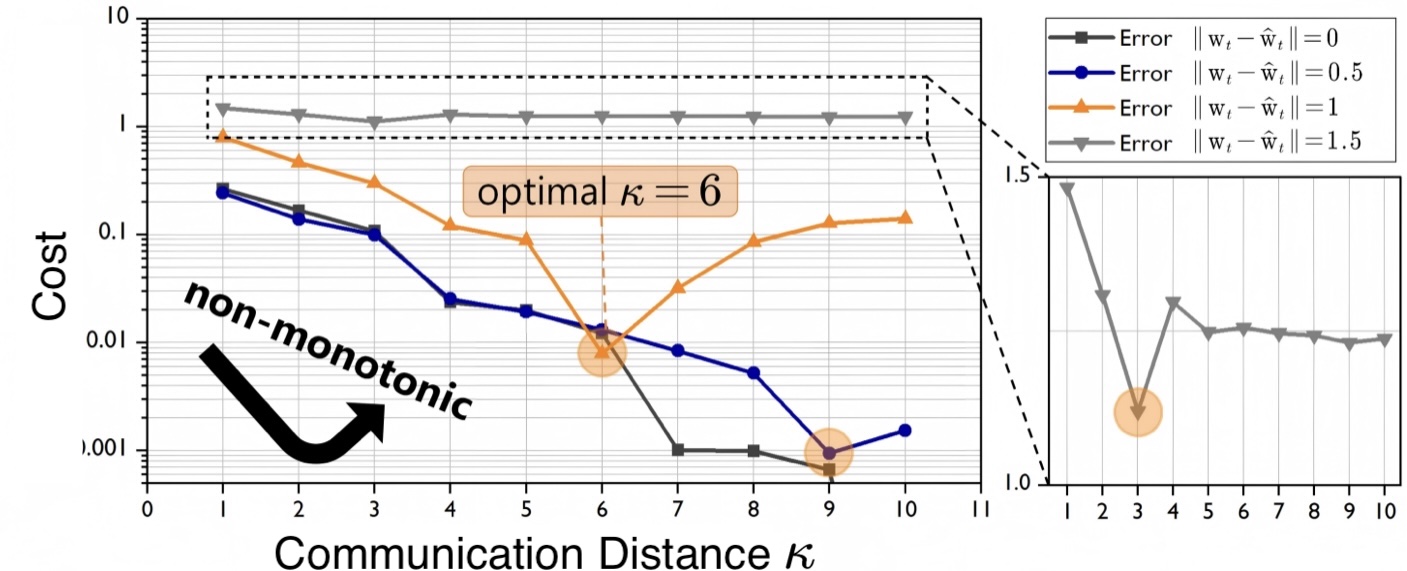}
    \caption{Impact of prediction errors on the {communication-performance tradeoff}. The cost (normalized) of controllers with different communication ranges $\kappa$ is plotted for different levels of prediction error in the disturbances, i.e., $\|\mathrm{w}_t-\widehat{\mathrm{w}}_t\|=0,0.5,1,1.5$. When there is no prediction error ($\|\mathrm{w}_t-\widehat{\mathrm{w}}_t\|=0$), the cost monotonically decreases when the communication range increases as the localized controller approaches centralized optimal controller. When prediction errors are present, however, the cost varies \textbf{non-monotonically} as errors propagate across neighboring closed-loop responses, creating a tradeoff in the choice of communication range. The initial state was set to $\|{x}_0\|=1$. More details can be found in \cite{wu2025systemlevel}.}
    \label{fig:enter-label}
    \vspace{-5pt}
\end{figure}

In the following, we show that the SLS \cite{wang2019system} can be extended to a framework named Predictive System-Level Synthesis (PredSLS) to accommodate an additional \emph{anticipative} response channel for disturbance forecasts \cite{wu2025predsls,wu2025systemlevel}. PredSLS provides a system-level coordinate for a broad class of linear prediction-based controllers, making explicit 
how communication locality and forecast quality affect the closed-loop
performance jointly. This enables the derivation of a regret bound exposing a non-monotonic trade-off in the choice of communication range based on worst-case prediction errors, as illustrated in \Cref{fig:enter-label}.

\subsection{Problem Setup}
We consider a finite-horizon state-feedback distributed control problem augmented with unreliable local predictions of horizon $T$. The networked system is an LTI instance of \eqref{eq:system} given by a networked linear system with \(N\) subsystems over an undirected graph \(G=(V,E)\). The set of vertices \(V:=[N]\) denotes the set of subsystems and \(E\subseteq [N]\times[N]\), where we use the shorthand notation $[M]:= \{i\in\mathbb{N}: 1 \leq i\leq M \}$ for a positive integer $M$. Let \(\operatorname{diam}(G)\) denote the diameter of \(G\). For each subsystem \(i\in[N]\), define \[ N_G(i):=\{i\}\cup\{j\in[N]:(i,j)\in E\}, \] and let \(d_G(i,j)\) denote the shortest-path distance from subsystem \(i\) to subsystem \(j\). We impose the following growth condition on the graph. 
\begin{assumption}[Sub-exponential expansion] \label{assumption:subexponential} 
Given the topology \(G=(V,E)\), there exists a sub-exponential function \(g(\cdot)\) such that 
\[ |\{j\in V:d_G(i,j)=d\}|\le g(d), \qquad \forall i\in V . \] 
\end{assumption}

For each subsystem \(i\in[N]\), the local dynamics is \begin{equation} 
    x^i_{t+1} = \sum_{j\in N_G(i)} \left(A^{ij}x^j_t+B^{ij}u^j_t\right) +w^i_t , 
    \label{eq:ddynamics} 
\end{equation} where \(x^i_t\in\mathbb R^{n_i}\), \(u^i_t\in\mathbb R^{m_i}\), and \(w^i_t\in\mathbb R^{n_i}\) are the local state, input, and disturbance of subsystem \(i\), respectively. Let \(n=\sum_{i\in[N]}n_i\) and \(m=\sum_{i\in[N]}m_i\). We define the global vectors \(x_t\in\mathbb R^n\), \(u_t\in\mathbb R^m\), and \(w_t\in\mathbb R^n\) by stacking the corresponding local variables, e.g., \[ x_t = \begin{bmatrix} (x^1_t)^\top & (x^2_t)^\top & \cdots & (x^N_t)^\top \end{bmatrix}^\top . \] Vectors \(u_t\) and \(w_t\) are defined similarly. Consider the stacking of local models: 
\[ A:=[A^{ij}]_{i,j\in[N]}\in\mathbb R^{n\times n}, \qquad B:=[B^{ij}]_{i,j\in[N]}\in\mathbb R^{n\times m}, \] 
with \(A^{ij}=0\) and \(B^{ij}=0\) whenever \(j\notin N_G(i)\). 
Then \eqref{eq:ddynamics} can be written compactly as 
\begin{equation} 
x_{t+1}=Ax_t+Bu_t+w_t . 
\label{eq:linear-dynamics} 
\end{equation} 
We assume \((A,B)\) is stabilizable and \(x_0=0\) without loss of generality since we can set \(w_{-1}:=x_0\). 
We also assume the disturbances are uniformly bounded: there exists \(W>0\) such that 
\begin{equation}
\label{eq:error2}
    \|w^i_t\|_\infty\le W, \quad \text{ for all } i\in[N],\ t\in[T].
\end{equation}

\vspace{5pt}
{}
\textbf{$\kappa$-localized control.} For a communication range \(\kappa\in [\operatorname*{diam}(G)]\), define the \(\kappa\)-hop neighborhood of subsystem \(i\) as 
\begin{equation}
    \label{eq:kappa-neighborhood}
N_G^\kappa(i):=\{j\in[N]:d_G(j,i)\le \kappa\}. 
\end{equation}
A controller is {\(\kappa\)-localized} if, for each subsystem \(i\), the computation of \(u^i_t\) uses only information, e.g., state trajectories and internal signals, available at subsystem~\(j\in N_G^\kappa(i)\).

\vspace{5pt}
{}
\textbf{Unreliable local disturbance predictions. } 
We now introduce the local disturbance prediction, which will be part of the context $\Z$ for the predictive controller architecture. We denote by \(\widehat w^i_{0:T-1}\) the local predicted disturbance trajectory available at subsystem \(i\). Each local prediction \(\widehat w^i_{0:T-1}\) need not be accurate, i.e., \(\widehat w^i_{0:T-1} \not = w^i_{0:T-1}\).
The predictions are specified a priori and therefore do not depend on the realized disturbances or closed-loop trajectory. In the $\kappa$-localized control setting, subsystem $i$ has access to the collection 
\begin{equation}
    \label{eq:local-pred}
    \{\widehat w^j_{0:T-1}:j\in N_G^\kappa(i)\}. 
\end{equation} 
Thus the same communication range \(\kappa\) determines which neighboring predictions enter each local controller. We denote the global collection of prediction sequences as \(\widehat w_{0:T-1}\).  
We also quantify the prediction error by the worst-case cumulative local error 
\begin{equation} 
\bar{\varepsilon}(w,\widehat w) := \max_{i\in[N]} \sum_{t=0}^{T-1} (e^i_t)^2, \qquad e^i_t:=\|w^i_t-\widehat w^i_t\|. 
\label{eq:error1} 
\end{equation}

\vspace{5pt}
{}
\textbf{Control objective and performance benchmark. } 
We consider the finite-horizon quadratic cost for \eqref{eq:linear-dynamics} under the true realized disturbance sequence \(w_{0:T-1}\) and a priori prediction \(\widehat w_{0:T-1}\): 
\begin{equation}
\label{eq:lqr}
\begin{aligned}
&J(u_{0:T-1};\widehat w_{0:T-1},w_{0:T-1}) \\
&\quad:=\sum_{t=0}^{T-1}\left(x_t^\top Qx_t+u_t^\top Ru_t\right)
+x_T^\top Q_Tx_T \,.
\end{aligned}
\end{equation}
Here the states are generated by \eqref{eq:linear-dynamics} from $x_0=0$ and the control action \(u_t\) depends on the prediction \(\widehat w_{0:T-1}\) at each time step \(t\). The cost matrices satisfy $Q\succ0$ and $R\succ0$, and $Q_T$ is the stabilizing solution of the discrete-time algebraic Riccati equation associated with $(A,B,Q,R)$. 
Our control objective is to design a $\kappa$-localized controller that minimizes \eqref{eq:lqr} where each local control is computed with \eqref{eq:local-pred}. 

To evaluate the performance of a controller, we define a benchmark for comparison: the centralized offline noncausal optimal controller with a priori access to the realized disturbance sequence, i.e.,  \(\bar{\varepsilon}(w, \widehat{w}) = 0\), defined as: 
\begin{equation}
    \label{eq:offline-opt}
J^\star(w_{0:T-1}) := \min_{u_{0:T-1}}J(u_{0:T-1}; w_{0:T-1}, w_{0:T-1} ) \,.
\end{equation}

For any prediction-based controller, we will use dynamic regret (DR) to measure the performance gap between the cost induced by the controller and the centralized offline optimal benchmark $J^\star(w_{0:T-1})$ for the same worst-case disturbance sequence~$w_{0:T-1}$ that is admissible according to \eqref{eq:error2}, as well as the worst-case prediction sequence $\widehat w_{0:T-1}$ that is admissible according to \eqref{eq:error1}:
\begin{equation} 
    \begin{aligned}
            \operatorname{DR}(u_{0:T-1}; \bar{\varepsilon},W) := \max_{w,\,\widehat w} \,\,\,\,& J(u_{0:T-1};\widehat w_{0:T-1},w_{0:T-1}) \\ &- J^\star(w_{0:T-1}) \, .
    \end{aligned}
    \label{eq:dynamic_regret} 
\end{equation} 
We will equivalently write $\operatorname{DR}(\mathcal{K}; \bar{\varepsilon},W)$ to mean the dynamic regret of the closed-loop system under a controller \(\mathcal{K}\) that generates the control trajectory \(u_{0:T-1}\).

\vspace{5pt}
\subsection{System-Level Coordinates for Prediction-Based Control}
\label{subsec:predsls_as_sl_coordinate}

The optimizing control actions of the centralized offline optimal cost \eqref{eq:offline-opt} can be computed with a closed-form noncausal affine controller~\cite{goel2022power}: 
\begin{equation}
    \begin{aligned}
        \label{eq:noncausal_form}
        u_t
        =
        \sum_{\tau\le t} K_{t,\tau}x_{t-\tau}
        +
        \sum_{\tau=0}^{\T-1-t} \widehat L_{t,\tau}\widehat w_{t+\tau},
    \end{aligned}
\end{equation}
where \(K_{t,\tau}\in\mathbb R^{m\times n}\) and \(\widehat L_{t,\tau}\in\mathbb R^{m\times n}\). When the predictions are perfect, i.e., $\widehat{\mathbf w} = {\mathbf w}$, the controller \eqref{eq:noncausal_form} achieves optimality \cite{yu2020power}. 
In signal form, the controller can be written as
\[
    \mathbf u = K\mathbf x+ \widehat L\widehat{\mathbf w},
\]
where \(K\) is a proper transfer matrix and $ \widehat L$ may be improper with respect to the prediction signal.

However, \eqref{eq:noncausal_form} uses direct parameterization, which is not a system-level coordinate. Therefore locality patterns, as illustrated in \Cref{ex:sparsity}, can not be directly enforced on the closed loop. Instead, we consider the closed-loop responses from the realized disturbance and predicted disturbance to the state and control input:
\begin{equation}
    \begin{aligned}
    \begin{bmatrix}
        \mathbf x\\
        \mathbf u
    \end{bmatrix}
    =
    \begin{bmatrix}
        \Phi^{\mathrm{x}} & \widehat{\Phi}^{\mathrm{x}}\\
        \Phi^{\mathrm{u}} & \widehat{\Phi}^{\mathrm{u}}
    \end{bmatrix}
    \begin{bmatrix}
        \mathbf w\\
        \widehat{\mathbf w}
    \end{bmatrix}.
    \end{aligned}
    \label{eq:closedloop-responses}
\end{equation}
We will use these predictive closed-loop responses as the design variable \(\Q\) and collectively denote $\Phi = (
\Phi^{\mathrm{x}},\widehat{\Phi}^{\mathrm{x}},
        \Phi^{\mathrm{u}} ,\widehat{\Phi}^{\mathrm{u}})$.
Note that we intentionally use the superscripts $x$ and $u$ here to differentiate the PredSLS coordinates from the SLS coordinates described in \Cref{sec:sls-mjls}. The achievable predictive closed-loop responses are characterized by the following affine constraint.
\begin{theorem}[Predictive system-level parameterization \cite{wu2025predsls}]
\label{thrm:predsls}
The affine subspace defined by
\begin{equation}
    \begin{aligned}
    \begin{bmatrix}
        zI-A & -B
    \end{bmatrix}
    \begin{bmatrix}
        \Phi^{\mathrm{x}} & \widehat{\Phi}^{\mathrm{x}}\\
        \Phi^{\mathrm{u}} & \widehat{\Phi}^{\mathrm{u}}
    \end{bmatrix}
    =
    \begin{bmatrix}
        I & 0
    \end{bmatrix}
    \end{aligned}
    \label{eq:cl-constraints}
\end{equation}
characterizes all achievable closed-loop responses \eqref{eq:closedloop-responses} for \eqref{eq:linear-dynamics} under a prediction-based controller of the form \eqref{eq:noncausal_form}. Moreover, given any \(\Phi\) satisfying \eqref{eq:cl-constraints}, the predictive controller \eqref{eq:noncausal_form} instantiated with
\begin{equation}
    \begin{aligned}
        K
        =
        \Phi^{\mathrm{u}}(\Phi^{\mathrm{x}})^{-1},
        \qquad
        \widehat L
        =
        \widehat{\Phi}^{\mathrm{u}}
        -
        \Phi^{\mathrm{u}}(\Phi^{\mathrm{x}})^{-1}\widehat{\Phi}^{\mathrm{x}}
    \end{aligned}
    \label{eq:predsls-controller}
\end{equation}
achieves the closed-loop response prescribed by \(\Phi\).
\end{theorem}
\Cref{thrm:predsls} certifies that the predictive closed-loop responses \(\Phi\) are a system-level coordinate for the predictive controller \eqref{eq:noncausal_form}. 

\begin{figure}[h]
    \centering
    \includegraphics[width=\linewidth]{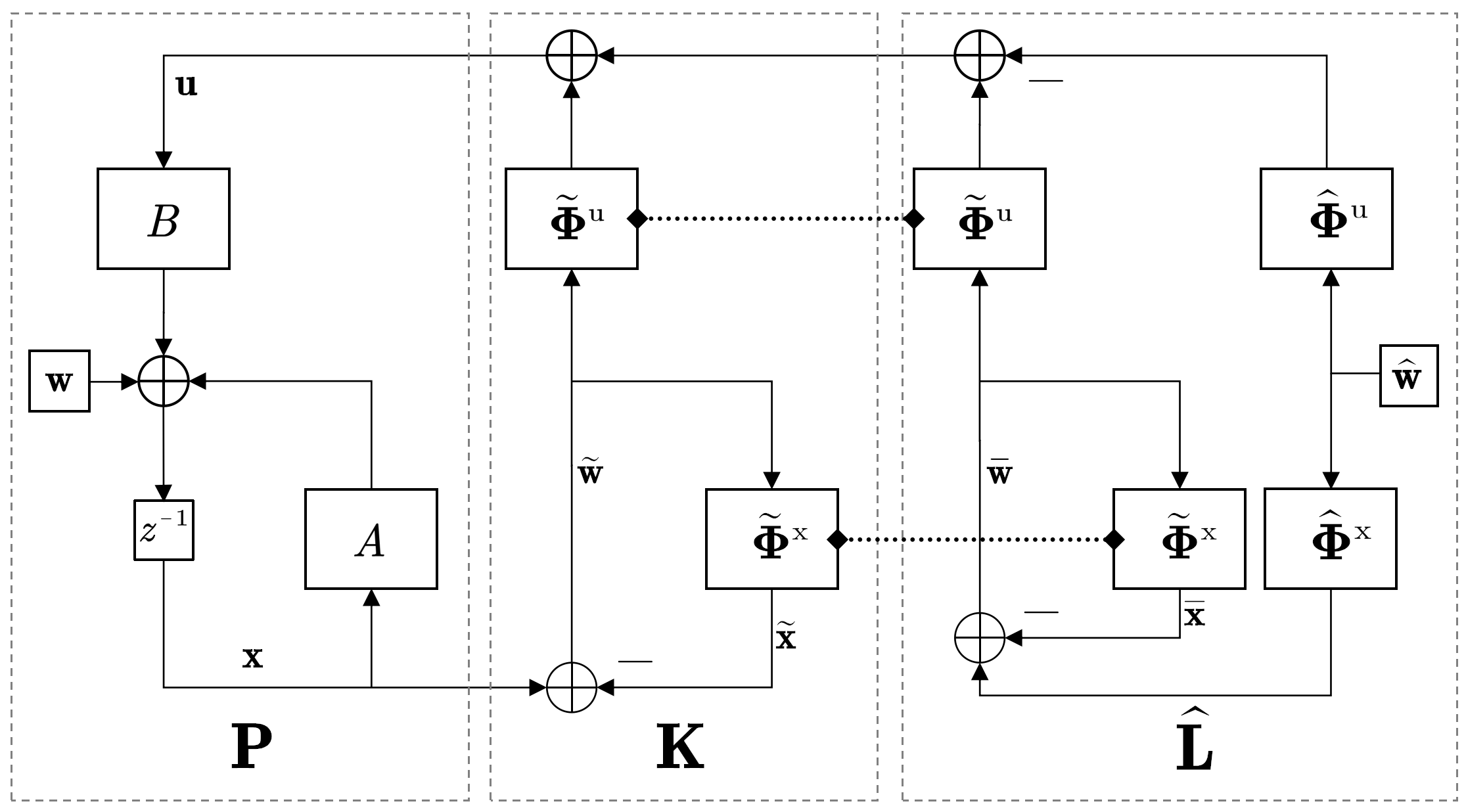}
    \caption{Controller implementation of PredSLS in centralized form. Here $\mathbf{P}$ denotes the plant, while $\mathbf{K}$ and $\mathbf{\widehat L}$ represent the implementation of \eqref{eq:noncausal_form} in system-level coordinate. The transfer matrix $\widetilde{\Phi}^{\mathrm{x}} := I - z\Phi^{\mathrm{x}}$, and $
\widetilde{\Phi}^{\mathrm{u}} := z\Phi^{\mathrm{u}}$. Details on the distributed implementation can be found in~\cite[Appendix B and C]{wu2025systemlevel}.}
    \label{fig:predsls_controller}
\end{figure}

\vspace{5pt}
{}
\textbf{PredSLS Controller Architecture. } We now instantiate the controller architecture \( \A[\Z,\Q] \) for PredSLS. First, we describe the context information available for the architecture with subsystem-level notation. 
The context is the time-independent sequence \(\Z=(Z_t)_{t\ge 0}\) with
\[
    Z_t
    =
    \left(
    \{A^{ij},B^{ij}\}_{i,j\in[N]},
    Q,R,Q_T,
    G,\kappa,T,
    \{\widehat w^i_{0:T-1}\}_{i\in[N]}
    \right).
\]
Instead of direct controller construction as described in \Cref{thrm:predsls}, the PredSLS architecture \(\mathcal A[\Z,\Phi]\) follows \Cref{fig:predsls_controller} and implements the closed-loop responses \(\Phi\) in system-level coordinates, which can become a fully distributed realization of \eqref{eq:noncausal_form} that is compatible with the $\kappa$-localized communication pattern, avoiding the inversion necessary in direct parameterization of $K$ and $\widehat L$. In particular, for each temporal block of the four transfer matrices of $\Phi$, we require
its subsystem block $(i,j)$ to vanish whenever
$j\notin N_G^\kappa(i)$. We will use $\mathcal S_\kappa$ to denote the corresponding sparsity subspace:
\begin{equation}
    \label{eq:predsls_subspace}
\Phi \in \mathcal S_\kappa
\end{equation}

Then sparsity constraints on $\Phi$ can be enforced directly in the PredSLS architecture, while the corresponding controller matrices $K$ and $\widehat L$ may be dense. 

Moreover, if $\Phi$ satisfies
$\Phi^{\mathrm{x}},\Phi^{\mathrm{u}}\in z^{-1}\mathcal{RH}_\infty$ and $\widehat{\Phi}^{\mathrm{x}},\widehat{\Phi}^{\mathrm{u}}\in \mathcal{RH}_\infty^i$, 
where the corresponding controller \eqref{eq:predsls-controller} is internally stabilizing. Thus, it can be verified that \(\Phi\) is a system-level coordinate in the sense of \Cref{def:SLS} using arguments similar to those in \Cref{ex:sls-of}.

We can now cast the $\kappa$-localized controller design problem \eqref{eq:lqr} in terms of the PredSLS system-level coordinate:
\begin{equation}
    \begin{aligned}
    &\min_{\Phi}
    \left\|
    \begin{bmatrix}
        Q^{1/2} & 0\\
        0 & R^{1/2}
    \end{bmatrix}
    \begin{bmatrix}
        \Phi^{\mathrm{x}}+\widehat{\Phi}^{\mathrm{x}}\\
        \Phi^{\mathrm{u}}+\widehat{\Phi}^{\mathrm{u}}
    \end{bmatrix}
    \right\|_{\mathrm H_2}^2
    \quad
    \mathrm{s.t.}\,\,
    \eqref{eq:cl-constraints},\,\eqref{eq:predsls_subspace}\,.
    \end{aligned}
    \label{eq:predsls-prob}
\end{equation}
We denote the optimal solution to \eqref{eq:predsls-prob} by $\Phi^\kappa$. It can be shown that the PredSLS controller $\A[\Z,\Phi^\kappa]$ is then the optimal $\kappa$-localized controller that minimizes the cost \eqref{eq:lqr} when the prediction sequence matches the realized disturbance sequence \cite{wu2025predsls}.

\subsection{Communication-Performance Tradeoff}

Based on the analysis of \eqref{eq:predsls-prob}, we have the following result on the dynamic regret \eqref{eq:dynamic_regret} of $\A[\Z,\Phi^\kappa]$.

\begin{theorem}[Communication and performance tradeoff, informal \cite{wu2025systemlevel}]
\label{theorem:regret}
Suppose $x_{0}=0$. Under Assumption~\ref{assumption:subexponential} and model regularity conditions\footnote{The cited regularity conditions include local stabilizability and
boundary-actuation requirements to ensure the synthesis problem is well-posed.} of \eqref{eq:linear-dynamics} \cite[Assumption~2]{wu2025systemlevel}, the dynamic regret of the $\kappa$-localized PredSLS controller satisfies
\begin{equation*}
    \begin{aligned}
    \nonumber\textcolor{black}{\operatorname{DR}}(\A[\Z,\Phi^\kappa]; \bar{\varepsilon},W)&\leq \underbrace{C_1p(\kappa)^2\bar\varepsilon}_{\text{error propagation}}
    +\underbrace{C_2p(\kappa)^2W^2\rho_0^\kappa}_{\text{suboptimality}}\\
    &\quad+\underbrace{C_3\left(p(\operatorname{diam}(G)) - p(\kappa)\right)^2W^2}_{\text{localized communication}}\nonumber
    \end{aligned}
\end{equation*}
where $\rho_0\in(0,1)$ and $C_1,C_2,C_3>0$ are system-dependent constants, the parameter $\bar{\varepsilon}$ is the total local prediction error defined in \eqref{eq:error1}, $W$ is the uniform disturbance bound defined in \eqref{eq:error2}, and $p(\kappa)$ is an upper bound on the number of accessible nodes for each subsystem within graph distance $\kappa$, given by 
\[
p(\kappa)=(\kappa+1)\max_{1\le d\le\kappa}g(d).
\]
\end{theorem}
\Cref{theorem:regret} bounds the regret by three competing~contributions:
\begin{itemize}
    \item \textbf{Error propagation} measures how prediction
errors propagate throughout the communication neighborhood. A wider
communication range (i.e., large $p^2(\kappa)$) transmits wrong predictions further, increasing~regret.
    \item \textbf{Suboptimality} represents the performance discrepancy between the centralized optimal solution to \eqref{eq:predsls-prob} without locality constraints and its localized counterpart with $\kappa$-locality constraints.
    \item 
    \textbf{Localized communication} reflects the {performance degradation} from decision making with localized information compared to centralized communication with global information, if the predictions were perfect.
\end{itemize}
\Cref{theorem:regret} characterizes how prediction errors propagate through local information exchange among subsystems, revealing a nonmonotonic tradeoff in the choice of communication range design where moderately sized communication neighborhoods can outperform larger ones. 
The analysis of \Cref{theorem:regret} is enabled by the PredSLS framework, where effects of localization on the controller in the system-level coordinates can be explicitly quantified for the closed loop. 

\begin{figure}[t]
    \centering
\includegraphics[width=\linewidth]{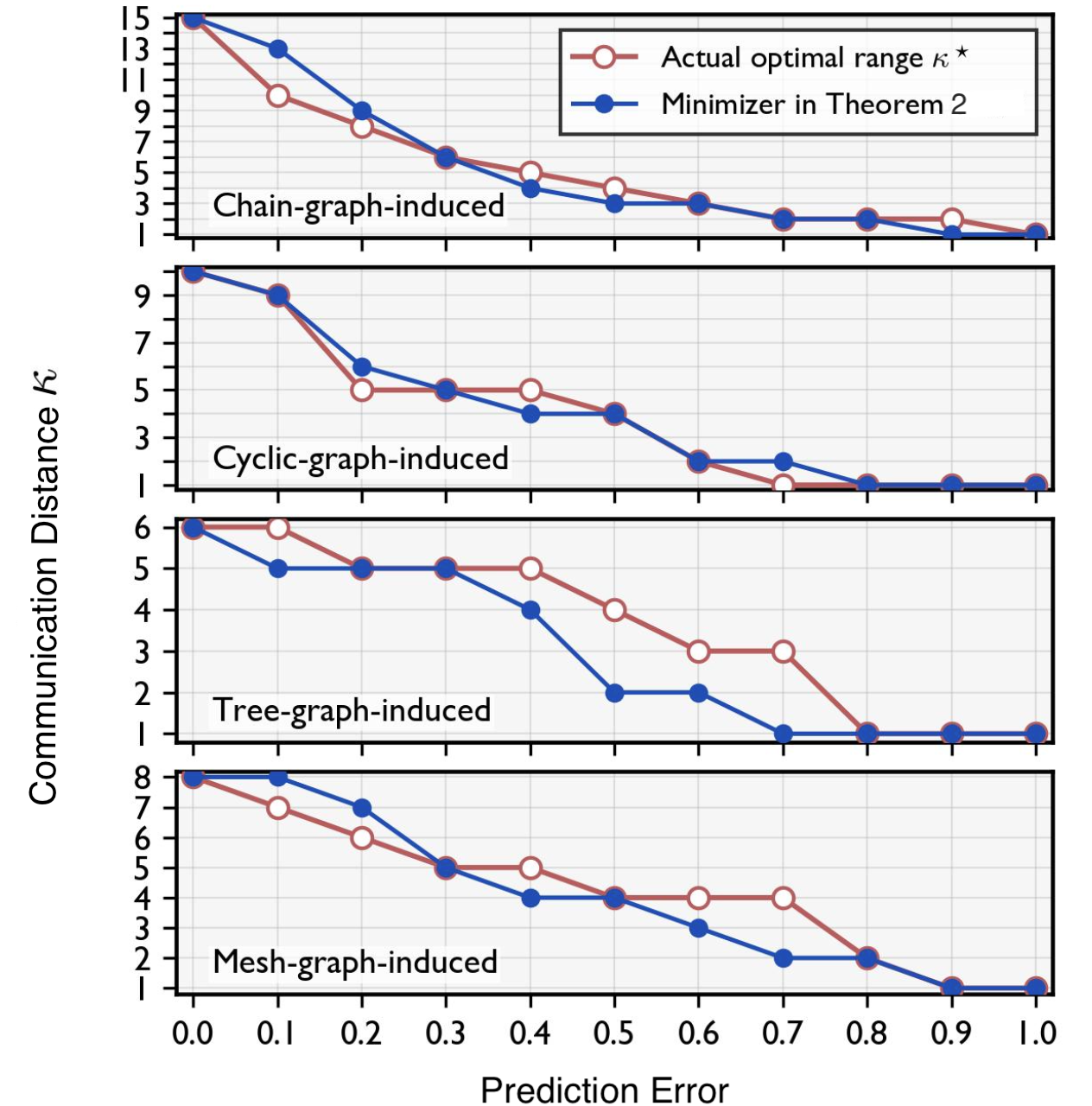}
    \caption{Communication range selection for 15-node networks with chain, cyclic, tree, and mesh topologies (top to bottom). The minimizer of the regret bound in \Cref{theorem:regret} (blue) closely tracks the empirically optimal range $\kappa^\star$ (red). More details can be found in \cite{wu2025systemlevel}.}
    \label{fig:codesign}
    \vspace{-5pt}
\end{figure}

Moreover, \Cref{theorem:regret} provides a heuristic for selecting the communication range $\kappa$ based on the prediction error $\bar{\varepsilon}$ and disturbance bound $W$. \Cref{fig:codesign} illustrates the practical utility of this heuristic by comparing bound-minimizing and empirically optimal communication ranges. We consider a 16-node network instantiated with four different communication graph topologies and use each topology for the dynamic coupling as well for simplicity. 
For each topology and varying prediction-error level $\bar{\varepsilon}\in [0,1]$, we numerically identify the communication range that minimizes the regret bound of \Cref{theorem:regret}. We obtain the corresponding empirically optimal range by solving \eqref{eq:predsls-prob} over candidate values of $\kappa$ and selecting the best performing one.

\begingroup
\color{black}

\begingroup
\color{black}

\section{System-Level Coordinates for Nonlinear Control and Reinforcement Learning}
\label{sec:nonlinear-slc}
System-level coordinates support performance {optimization} over {stabilizing} policies for nonlinear plants. Under suitable assumptions on the plant model and base policy, a learned subsystem defines the controller correction, and stability of the learned subsystem ensures stability of the closed loop. The resulting performance {optimization} problem is generally nonconvex.

We augment a base policy with a learned additive correction. An exact plant model gives a reconstruction error whose dynamics are independent of the learned subsystem. For a chosen $p\in[1,\infty]$, $\ell_p$-input-state stability of the error dynamics and learned subsystem ensures that the correction belongs to $\ell_p$. The base policy must ensure that the plant state, base-policy state, and base-policy output belong to $\ell_p$ for every disturbance and additive correction in $\ell_p$. Under the conditions we will establish, closed-loop stability holds for each fixed choice of the learned subsystem, which is the design map $\mathcal{Q}$ in system-level coordinates.

We first present the discrete-time stability and completeness results, followed by a continuous-time extension with more restrictive completeness assumptions. We then introduce the magnitude-and-direction (MAD) architecture and illustrate policies based on graph neural networks (GNNs), reporting observed learning and transfer performance.
\endgroup

\begingroup
\color{black}

\subsection{System-level coordinates for global \texorpdfstring{$\ell_p$}{ell-p} stability}
\label{sec:nonlinear-global-lp}

{Fix $p\in[1,\infty]$ and consider the discrete-time nonlinear system with measured state $x_t\in\mathbb R^n$ and control input $u_t\in\mathbb R^m$,
}
\begin{equation}
\label{eq:nl-system}
x_0=w_0,\qquad
x_{t+1}=f(x_t,u_t)+w_{t+1},
\end{equation}
{where $f:\mathbb R^n\times\mathbb R^m\to\mathbb R^n$ and $\mathbf w\in\ell_p^n$. The first entry $w_0$ specifies the initial state, and $w_{t+1}$ is the additive disturbance at step $t+1$.}

{Fix the base-policy maps $f_b:\mathbb R^{n_b}\times\mathbb R^n\to\mathbb R^{n_b}$ and $h_b:\mathbb R^{n_b}\times\mathbb R^n\to\mathbb R^m$. The dynamic base policy has internal state $\xi_t\in\mathbb R^{n_b}$ and output $u_t^b\in\mathbb R^m$, with dynamics}
\begin{equation}
\label{eq:nl-base}
\begin{aligned}
\xi_{t+1}&=f_b(\xi_t,x_t), & \xi_0&\in\mathbb R^{n_b},\\
u_t^b&=h_b(\xi_t,x_t){.}
\end{aligned}
\end{equation}

\begin{definition}[$\ell_p$ stability]
\label{def:nl-lp-is}
{Consider a discrete-time system with state $z_t\in\mathbb R^{n_z}$, input $d_t\in\mathbb R^{n_d}$, and output $y_t\in\mathbb R^{n_y}$,
}
\begin{equation*}
z_{t+1}=a(z_t,d_t),\qquad y_t=b(z_t,d_t)\,,
\end{equation*}
{where $a:\mathbb R^{n_z}\times\mathbb R^{n_d}\to\mathbb R^{n_z}$ and $b:\mathbb R^{n_z}\times\mathbb R^{n_d}\to\mathbb R^{n_y}$. The system is $\ell_p$-input-state ($\ell_p$-IS) stable if, for every $z_0\in\mathbb R^{n_z}$ and every $\mathbf d\in\ell_p^{n_d}$, the trajectories satisfy $(\mathbf z,\mathbf y)\in\ell_p^{n_z}\times\ell_p^{n_y}$.}

{A dynamic policy of the form \eqref{eq:nl-base} \emph{internally} $\ell_p$-{stabilizes} the system in \eqref{eq:nl-system} if, for every $\xi_0\in\mathbb R^{n_b}$ and every $\mathbf w\in\ell_p^n$, the interconnection through}
\begin{equation*}
u_t=u_t^b=h_b(\xi_t,x_t)\,,
\end{equation*}
satisfies
$(\mathbf x,\boldsymbol\xi,\mathbf u^b)\in
\ell_p^n\times\ell_p^{n_b}\times\ell_p^m$.

{A dynamic policy of the form \eqref{eq:nl-base} is $\ell_p$-\emph{IS} {stabilizing} for the system in \eqref{eq:nl-system} if, for every $\xi_0\in\mathbb R^{n_b}$ and every $(\mathbf w,\mathbf v)\in\ell_p^n\times\ell_p^m$, the interconnection through}
\begin{equation*}
u_t=h_b(\xi_t,x_t)+v_t\,,
\end{equation*}
satisfies
$(\mathbf x,\boldsymbol\xi,\mathbf u^b)\in
\ell_p^n\times\ell_p^{n_b}\times\ell_p^m$.
{The base policy is strongly $\ell_p$-IS {stabilizing} if, in addition, every $\xi_0\in\mathbb R^{n_b}$ and every $\mathbf x\in\ell_p^n$ generate $(\boldsymbol\xi,\mathbf u^b)\in\ell_p^{n_b}\times\ell_p^m$ through \eqref{eq:nl-base}.}
\end{definition}

{Internal $\ell_p$ stability concerns the plant and base policy connected through $u_t=u_t^b$. The $\ell_p$-IS {stabilizing} condition also admits an additive correction $\mathbf v\in\ell_p^m$. Under the strong condition, for every $\xi_0$, the base policy in \eqref{eq:nl-base}, viewed separately as a system driven by $\mathbf x$, produces $(\boldsymbol\xi,\mathbf u^b)\in\ell_p^{n_b}\times\ell_p^m$ whenever $\mathbf x\in\ell_p^n$. }

{To improve the performance of the base policy in \eqref{eq:nl-base}, we aim to learn an additive correction $r_t\in\mathbb R^m$ to the base control input.} {Fix a globally Lipschitz map $\rho:\mathbb R^n\to\mathbb R^n$ satisfying $\rho(0)=0$. For any $n_q\in\mathbb N$, choose maps $f_q:\mathbb R^{n_q}\times\mathbb R^n\to\mathbb R^{n_q}$ and $h_q:\mathbb R^{n_q}\times\mathbb R^n\to\mathbb R^m$ for the learned correction. The resulting dynamic policy is}
\begin{equation}
\label{eq:nl-policy}
\begin{aligned}
u_t&=h_b(\xi_t,x_t)+r_t,\\
r_t&=h_q(q_t,e_t),\\
e_t&=x_t-\widehat x_t,\\
q_{t+1}&=f_q(q_t,e_t),
& q_0&\in\mathbb R^{n_q},\\
\widehat x_{t+1}&=f(x_t,u_t)-\rho(e_t),
& \widehat x_0&\in\mathbb R^n,\\
\xi_{t+1}&=f_b(\xi_t,x_t),
& \xi_0&\in\mathbb R^{n_b}.
\end{aligned}
\end{equation}

\Cref{fig:nonlinear-feedback-architectures} shows the architecture
of~\eqref{eq:nl-policy} alongside its continuous-time counterpart.

Subtracting the reconstruction update in \eqref{eq:nl-policy} from the plant dynamics in \eqref{eq:nl-system}, and using $x_0=w_0$, gives
\begin{equation}
\label{eq:nl-error-system}
e_0=w_0-\widehat x_0,\qquad e_{t+1}=\rho(e_t)+w_{t+1}\,.
\end{equation}
We have the following result on the sufficiency and necessity of the architecture in \eqref{eq:nl-policy} to parametrize all and only stabilizing policies by freely designing the dynamics $f_q(\cdot)$ and $h_q(\cdot)$.

\begin{theorem}
\label{th:nl-state-space}
{Consider the system in \eqref{eq:nl-system} and the base policy in \eqref{eq:nl-base}. Assume that $\rho(\cdot)$ is such that the error dynamics in \eqref{eq:nl-error-system} are $\ell_p$-IS stable. If the base policy in \eqref{eq:nl-base} is $\ell_p$-IS {stabilizing}, then the policy in \eqref{eq:nl-policy} internally $\ell_p$-{stabilizes} the system in \eqref{eq:nl-system} for each choice of $\ell_p$-IS stable dynamics}
\begin{equation}
\label{eq:q_dynamics}
    q_{t+1} = f_q(q_t,e_t), \quad r_t = h_q(q_t,e_t)\,.
\end{equation}

{Conversely, suppose that the base policy in \eqref{eq:nl-base} is \emph{strongly} $\ell_p$-IS {stabilizing} and that $\rho(\cdot)$ is globally Lipschitz. Consider any dynamic policy with state $z_t^c\in\mathbb R^{n_c}$ and maps $f_c:\mathbb R^{n_c}\times\mathbb R^n\to\mathbb R^{n_c}$ and $h_c:\mathbb R^{n_c}\times\mathbb R^n\to\mathbb R^m$, defined by}
\begin{equation}
\label{eq:nl-target-controller}
\begin{aligned}
z^c_{t+1}&=f_c(z^c_t,x_t), & z^c_0&\in\mathbb R^{n_c},\\
u_t&=h_c(z^c_t,x_t){.}
\end{aligned}
\end{equation}
{Assume that the target policy in \eqref{eq:nl-target-controller} internally $\ell_p$-{stabilizes} the system \eqref{eq:nl-system}. The target policy \eqref{eq:nl-target-controller} admits a representation in the form \eqref{eq:nl-policy}, using the same base policy \eqref{eq:nl-base} and some maps $f_q,h_q$ whose $(q,r)$-dynamics \eqref{eq:q_dynamics} are $\ell_p$-IS stable. %
}
\end{theorem}

{The proof is given in
\appref{app:nl-proof-discrete}.}
\Cref{th:nl-state-space} identifies the fixed and free parts of the
policy. The base policy and the $\widehat x$-dynamics are fixed, while
$(f_q,h_q)$ can be any $\ell_p$-IS stable system. Conversely, we identify a set of additional conditions on the base policy and state observer that enable recovering  every internally $\ell_p$-stabilizing policy as a special choice of $\ell_p$-IS stable dynamics
 $(f_q,h_q)$ within the proposed architecture \eqref{eq:nl-policy}.

We next express the free $(q,r)$-dynamics \eqref{eq:q_dynamics} in
\Cref{th:nl-state-space} as a design map. For fixed
$f_q,h_q$, and $q_0$, let
$\mathcal Q:\ell^n\to\ell^m$ be the causal operator induced by
\begin{equation*}
q_{t+1}=f_q(q_t,e_t),\qquad
r_t=h_q(q_t,e_t),
\end{equation*}
so that $\mathcal Q(\mathbf e)=\mathbf r$. The initial state $q_0$ is part
of the realization of $\mathcal Q$. If the $(q,r)$-dynamics are
$\ell_p$-IS stable, then $\mathcal Q\in\mathcal L_p$. {The fixed context is the sequence $\Z=(Z_t)_{t\geq0}$ whose elements collect the
system model, the base policy, the state observer, their initial conditions, and
the exogenous information $\bm{\eta}=(\eta_t)_{t\geq0}$:}
\begin{equation}
\label{eq:nl-context}
{Z_t=(f,f_b,h_b,\rho,\xi_0,\widehat x_0,\eta_t)}.
\end{equation}
Here, $\bm{\eta}$ can collect information supplied externally and specified
independently of the closed-loop evolution, such as reference signals,
environment descriptions, or camera feeds, using notation similar to that of~\cite{barbara2025react}. The architecture
$\mathcal A[\Z,\mathcal Q]$ is the overall policy defined in
\eqref{eq:nl-policy}. We now verify that $\mathcal Q$ is a system-level
coordinate in the sense of \Cref{def:SLS}.

The signal supplied to $\mathcal Q$ is generated independently of
$\mathcal Q$ by the fixed causal map
\begin{equation}
\label{eq:nl-y-map}
\begin{aligned}
\tilde{\mathbf y}
&=\mathcal Y[\Z](\mathbf w):=\mathbf e,
\end{aligned}
\end{equation}
where $\mathcal{Y}[\Z]$ is the map $\mathbf{w} \mapsto \mathbf{e}$ defined by \eqref{eq:nl-error-system}. The design map then produces $\tilde{\mathbf u}
=\mathcal Q(\tilde{\mathbf y})
=\mathbf r$, where $\mathcal{Q}$ is the map $\mathbf{e} \mapsto \mathbf{r}$ in \eqref{eq:q_dynamics}. For any $(\mathbf w,\tilde{\mathbf u})$, define the iterations
\begin{equation}
\label{eq:nl-responses}
\begin{aligned}
x_0&=w_0,\\
u_t&=h_b(\xi_t,x_t)+\tilde u_t,\\
x_{t+1}&=f(x_t,u_t)+w_{t+1},\\
\xi_{t+1}&=f_b(\xi_t,x_t).
\end{aligned}
\end{equation}
which define the nonlinear system-level maps
\begin{equation*}
\Phi^x_{\Z}(\mathbf w,\tilde{\mathbf u}):=\mathbf x,\qquad
\Phi^u_{\Z}(\mathbf w,\tilde{\mathbf u}):=\mathbf u.
\end{equation*}
These maps describe the state and input responses to the disturbance
$\mathbf w$ and the free residual input $\tilde{\mathbf u}$, as in nonlinear
SLS~\cite{ho2020nlsls}. The fixed behavior map is therefore
\begin{equation*}
\mathcal B[\Z](\mathbf w,\tilde{\mathbf u})
:=
\bigl(
\Phi^x_{\Z}(\mathbf w,\tilde{\mathbf u}),
\Phi^x_{\Z}(\mathbf w,\tilde{\mathbf u}),
\Phi^u_{\Z}(\mathbf w,\tilde{\mathbf u})
\bigr),
\end{equation*}
where the second component is the measured state
$\mathbf y=\mathbf x$.

The closed-loop trajectories satisfy
\begin{equation*}
\begin{aligned}
\tilde{\mathbf y}&=\mathcal Y[\Z](\mathbf w),\\
\tilde{\mathbf u}&=\mathcal Q(\tilde{\mathbf y}),\\
(\mathbf x,\mathbf y,\mathbf u)
&=\mathcal B[\Z](\mathbf w,\tilde{\mathbf u}),
\end{aligned}
\end{equation*}
which has the form of
\eqref{eq:SLS-y}--\eqref{eq:SLS-b}. Neither
$\mathcal Y[\Z]$ nor $\mathcal B[\Z]$ depends on $\mathcal Q$, and both
are evaluated forward in time without a solution operator. The assumptions
of \Cref{th:nl-state-space} imply
$\mathcal Y[\Z],\mathcal B[\Z]\in\mathcal L_p$.  Hence,
$\mathcal Q$ is a system-level coordinate  associated with the architecture
$\mathcal A[\Z,\mathcal Q]$.

{\begin{remark}[Operator representation]
\label{rem:nl-operator}
Fix the initial states $\xi_0,\widehat x_0,q_0$ in
\eqref{eq:nl-policy}. The base policy in \eqref{eq:nl-base} induces
$\Pi^b:\ell^n\to\ell^m$, and the reconstruction update induces
$\mathcal O:\ell^n\times\ell^m\to\ell^n$, with
$\mathcal O(\mathbf x,\mathbf u)=\widehat{\mathbf x}$.
The policy in \eqref{eq:nl-policy} therefore has the input-output representation
\begin{equation*}
\mathbf u=\Pi^b(\mathbf x)+
\mathcal Q\bigl(\mathbf x-\mathcal O(\mathbf x,\mathbf u)\bigr).
\end{equation*}
The operator $\mathcal O$ is strictly causal, so the dependence on
$\mathbf u$ introduces no algebraic loop.

For $\rho=0$ and $\widehat x_0=0$, the reconstruction operator equals
$\mathcal F:\ell^n\times\ell^m\to\ell^n$, defined by
\begin{equation*}
\mathcal F(\mathbf x,\mathbf u)
=(0,f(x_0,u_0),f(x_1,u_1),\ldots).
\end{equation*}
Along trajectories of the plant in \eqref{eq:nl-system}, including
$x_0=w_0$, the residual satisfies
$\mathbf x-\mathcal F(\mathbf x,\mathbf u)=\mathbf w$.
Hence the policy has the neural SLS representation~\cite{furieri2022neural}
\begin{equation*}
\begin{aligned}
\mathbf u&=\Pi^b(\mathbf x)+
\mathcal Q\bigl(\mathbf x-\mathcal F(\mathbf x,\mathbf u)\bigr)\\
&=\Pi^b(\mathbf x)+\mathcal Q(\mathbf w).
\end{aligned}
\end{equation*}
The residual identity follows from the plant equations without assuming
$\mathbf x\in\ell_p^n$.

The connection to nonlinear SLS is the achievability condition for causal
closed-loop response maps $\Psi^x:\ell^n\to\ell^n$ and
$\Psi^u:\ell^n\to\ell^m$, which map $\mathbf w$ to $\mathbf x$ and
$\mathbf u$, respectively~\cite[Theorem~III.3]{ho2020nlsls},
\begin{equation*}
\Psi^x=\mathcal F(\Psi^x,\Psi^u)+I,
\end{equation*}
where $I$ is the identity on $\ell^n$.
For any $\ell_p$-stable causal response pair satisfying the achievability
condition, the choice
\begin{equation*}
\mathcal Q=\Psi^u-\Pi^b\circ\Psi^x
\end{equation*}
reproduces the prescribed responses through the neural SLS representation.
If the base policy is strongly $\ell_p$-IS stabilizing, then
$\Pi^b\in\mathcal L_p$, so composition and subtraction give
$\mathcal Q\in\mathcal L_p$~\cite[Theorem~2]{furieri2022neural}.
\end{remark}}

{\begin{remark}
\label{rem:pb-special-case}
The performance boosting (PB) architecture~\cite{furieri2024learning}
is a direct restriction of the neural SLS architecture~\cite{furieri2022neural} to a
zero base policy, which limits applicability to stable open-loop systems that satisfy $\mathbf x\in\ell_p^n$ for every
$(\mathbf w,\mathbf v)\in\ell_p^n\times\ell_p^m$. Further, it is assumed that $\rho=0$ and $\widehat x_0=0$, and the reconstruction error thus equals
the disturbance along plant trajectories as per
\begin{equation*}
\begin{aligned}
e_0&=x_0=w_0,\\
e_{t+1}&=x_{t+1}-f(x_t,u_t)=w_{t+1}.
\end{aligned}
\end{equation*}
The control action of a PB architecture is therefore defined as $u_t=\mathcal Q_t(Z_{0:t},\mathbf w_{0:t})$,
implemented using the exactly reconstructed disturbances. An $\ell_p$-IS
stable realization of $\mathcal Q$ preserves internal $\ell_p$
stability by \Cref{th:nl-state-space}, allowing the correction
to be optimized for performance. Under the assumptions of
\Cref{th:nl-state-space}, the design map $\mathcal{Q}$ can instead receive
a reconstruction error $\mathbf e\in\ell_p^n$ without requiring
$\mathbf e=\mathbf w$. The continuous-time extension in
\Cref{sec:nonlinear-continuous-time} hinges on admitting a reconstruction error
to avoid reconstructing $w=\dot x-f(x,u)$ from state derivatives.
\end{remark}}

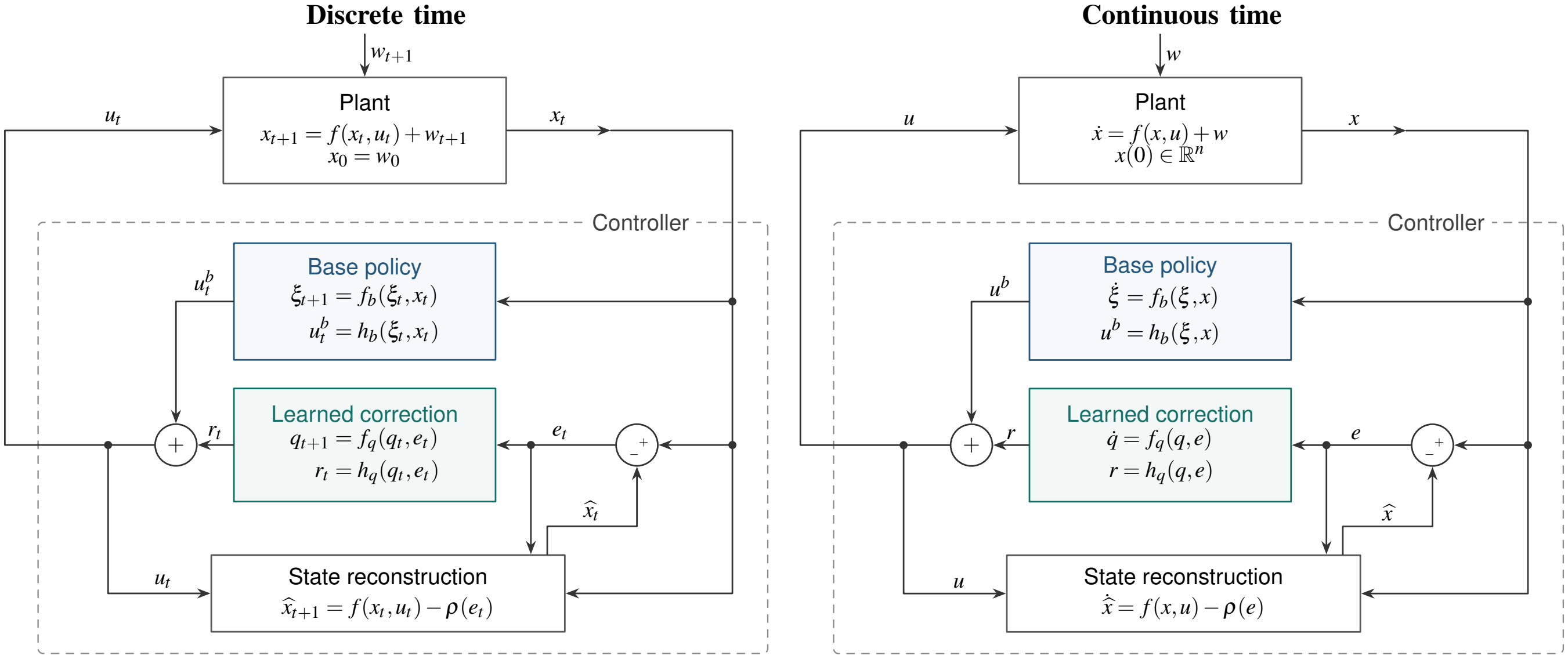
\begin{figure*}[t]
\centering
\begingroup
\definecolor{ctrlblue}{RGB}{35,87,125}
\definecolor{ctrlteal}{RGB}{18,112,105}

\newcommand{\feedbackpanel}{%
\begin{tikzpicture}[
    x=1cm, y=1cm, font=\small,
    line cap=round, line join=round,
    wire/.style={
        draw=black!80, line width=.65pt,
        -{Stealth[length=1.9mm]}
    },
    bus/.style={draw=black!80, line width=.65pt},
    block/.style={
        draw=black!65, line width=.65pt, fill=white,
        minimum width=3.7cm, inner xsep=6pt, inner ysep=5pt,
        align=center
    },
    sum/.style={
        circle, draw=black!80, line width=.65pt, fill=white,
        minimum size=5.9mm, inner sep=0pt
    },
    dot/.style={circle, fill=black!80, inner sep=1.15pt},
    lab/.style={font=\small, inner sep=2pt}
]

\draw[black!45, dashed, line width=.55pt, rounded corners=2pt]
    (.42,3.15) rectangle (-9.90,-2.95);
\node[anchor=east, fill=white, inner xsep=3pt,
      font=\small\sffamily, text=black!75]
    at (-.58,3.15) {Controller};

\node[block, minimum width=4cm, minimum height=1.5cm]
    (plant) at (-5.28,4.45)
    {\textsf{Plant}\\[2pt]
     $\timeform{x_{t+1}=f(x_t,u_t)+w_{t+1}}
               {\dot x=f(x,u)+w}$\\[-1pt]
     $\timeform{x_0=w_0}{x(0)\in\mathbb R^n}$};

\node[block, minimum height=1.65cm, draw=ctrlblue, fill=ctrlblue!4]
    (base) at (-5.28,2.03)
    {\textcolor{ctrlblue}{\textsf{Base policy}}\\[2pt]
     $\begin{aligned}
       \timeform{\xi_{t+1}}{\dot\xi}
         &= \timeform{f_b(\xi_t,x_t)}{f_b(\xi,x)}\\
       \timeform{u_t^b}{u^b}
         &= \timeform{h_b(\xi_t,x_t)}{h_b(\xi,x)}
     \end{aligned}$};

\node[block, minimum height=1.60cm, draw=ctrlteal, fill=ctrlteal!5]
    (learned) at (-5.28,0)
    {\textcolor{ctrlteal}{\textsf{Learned correction}}\\[2pt]
     $\begin{aligned}
       \timeform{q_{t+1}}{\dot q}
         &= \timeform{f_q(q_t,e_t)}{f_q(q,e)}\\
       \timeform{r_t}{r}
         &= \timeform{h_q(q_t,e_t)}{h_q(q,e)}
     \end{aligned}$};

\node[block, minimum width=5cm]
    (recon) at (-4.95,-2.10)
    {\textsf{State reconstruction}\\[2pt]
     $\timeform{\widehat x_{t+1}=f(x_t,u_t)-\rho(e_t)}
               {\dot{\widehat{x}}=f(x,u)-\rho(e)}$};

\node[sum] (error) at (-1.43,0) {};
\node[font=\tiny] at ($(error.center)+(.095,.035)$) {$+$};
\node[font=\tiny] at ($(error.center)+(-.040,-.135)$) {$-$};
\node[sum] (control) at (-7.95,0) {$+$};

\coordinate (stateout) at (-1.80,4.45);
\coordinate (xbase) at (-.08,2.03);
\coordinate (xerr) at (-.08,0);
\draw[wire] (plant.east)
    -- node[lab,above] {$\timeform{x_t}{x}$} (stateout);
\draw[bus] (stateout) -- (-.08,4.45) -- (xerr);
\draw[wire] (xbase) -- (base.east);
\draw[wire] (xerr) -- (error.east);
\draw[wire] (xerr) |- (recon.east);
\node[dot] at (xbase) {};
\node[dot] at (xerr) {};

\coordinate (xhatport) at ($(recon.north east)+(-.26,0)$);
\draw[wire] (xhatport) -- (xhatport |- 0,-1.15)
    -- node[lab,above] {$\timeform{\widehat x_t}{\widehat x}$}
       (-1.43,-1.15) -- (error.south);

\coordinate (etap) at (-2.93,0);
\draw[wire] (error.west)
    -- node[lab,above,pos=.46] {$\timeform{e_t}{e}$} (learned.east);
\draw[wire] (etap) -- (etap |- recon.north);
\node[dot] at (etap) {};

\draw[wire] (base.west)
    -- node[lab,above] {$\timeform{u_t^b}{u^b}$}
       (-7.95,2.03) -- (control.north);
\draw[wire] (learned.west)
    -- node[lab,above] {$\timeform{r_t}{r}$} (control.east);

\coordinate (utap) at (-8.91,0);
\draw[wire] (control.west) -- (-10.37,0)
    |- node[lab,above,pos=.75] {$\timeform{u_t}{u}$} (plant.west);
\draw[wire] (utap)
    |- node[lab,above,pos=.77] {$\timeform{u_t}{u}$} (recon.west);
\node[dot] at (utap) {};

\draw[wire] ($(plant.north)+(0,.60)$)
    -- node[lab,right] {$\timeform{w_{t+1}}{w}$} (plant.north);

\end{tikzpicture}%
}

\begin{minipage}[t]{.49\textwidth}
    \centering
    \newcommand{\timeform}[2]{#1}
    {\small\bfseries Discrete time\par}\smallskip
    \resizebox{\linewidth}{!}{\feedbackpanel}
\end{minipage}\hfill
\begin{minipage}[t]{.49\textwidth}
    \centering
    \newcommand{\timeform}[2]{#2}
    {\small\bfseries Continuous time\par}\smallskip
    \resizebox{\linewidth}{!}{\feedbackpanel}
\end{minipage}

\caption{System-level architecture in discrete time (left) and continuous
time (right).}
\label{fig:nonlinear-feedback-architectures}
\endgroup
\end{figure*}

\subsection{Continuous-time results}
\label{sec:nonlinear-continuous-time}

Continuous-time SLS parametrizations and controller realizations
have been developed for LTI systems
\cite{jensen2022explicit}, including distributed synthesis with
local communication and disturbance rejection
\cite{du2024distributed}.
Here, we develop the nonlinear continuous-time counterpart of \Cref{th:nl-state-space}. {Direct disturbance reconstruction from state measurements is often
impractical in engineering applications because evaluating
$w=\dot x-f(x,u)$ requires differentiating the measured state.} Moreover, $\rho=0$ gives
$\dot e=w$, which is an integrator and compromises stability. %
Consider
\begin{equation}
\label{eq:nl-ct-system}
\dot x=f(x,u)+w,
\end{equation}
and the base policy
\begin{equation}
\label{eq:nl-ct-base}
\dot\xi=f_b(\xi,x),\qquad u^b=h_b(\xi,x).
\end{equation}
We assume that, for every initial condition and every disturbance signal in $L_p$,
all ODEs considered in this subsection have unique solutions defined for all
$t\geq0$. 

A continuous-time system $\dot z=a(z,d)$, $y=b(z,d)$ is $L_p$-IS stable
if $(z,y)\in L_p$ for every initial state and every $d\in L_p$. Internal
$L_p$ stability, $L_p$-IS stabilization, and strong $L_p$-IS stabilization
are defined as in \Cref{def:nl-lp-is}, with $\ell_p$ replaced by
$L_p$.

For any $n_q\in\mathbb N$, consider
\begin{equation}
\label{eq:nl-ct-policy}
\begin{aligned}
u&=h_b(\xi,x)+r,
r&=h_q(q,e),\\
e&=x-\widehat x,\\
\dot q&=f_q(q,e),
& q(0)&\in\mathbb R^{n_q},\\
\dot{\widehat x}&=f(x,u)-\rho(e),
& \widehat x(0)&\in\mathbb R^n,\\
\dot\xi&=f_b(\xi,x),
& \xi(0)&\in\mathbb R^{n_b}.
\end{aligned}
\end{equation}
The corresponding error system is
\begin{equation}
\label{eq:nl-ct-error}
\dot e=\rho(e)+w.
\end{equation}
For a target policy
\begin{equation}
\label{eq:nl-ct-target}
\dot z^c=f_c(z^c,x),\qquad u=h_c(z^c,x),
\end{equation}
define the auxiliary system
\begin{equation}
\label{eq:nl-ct-auxiliary}
\begin{aligned}
\dot\chi&=f(\chi+e,u^c)-\rho(e),\\
\dot\zeta&=f_c(\zeta,\chi+e),\\
u^c&=h_c(\zeta,\chi+e),
\end{aligned}
\end{equation}
with state $(\chi,\zeta)$, input $e$, and output $u^c$. We are now ready to state the continuous-time counterpart of \Cref{th:nl-state-space}.

\begin{theorem}
\label{th:nl-continuous-time}
Consider the system \eqref{eq:nl-ct-system}, the base policy
\eqref{eq:nl-ct-base}, and the overall policy
\eqref{eq:nl-ct-policy}. Fix $p\in[1,\infty]$. Let $\rho(\cdot)$ be globally Lipschitz with $\rho(0)=0$, and assume that $\dot{e}=\rho(e)+w$ is $L_p$-IS stable. These assumptions are maintained in both parts of the theorem.%

If the base policy
\eqref{eq:nl-ct-base} is $L_p$-IS stabilizing for the system \eqref{eq:nl-ct-system} and the subsystem
\begin{equation*}
\dot q(t)=f_q(q(t),e(t)),
\qquad
r(t)=h_q(q(t),e(t))\,,
\end{equation*}
is $L_p$-IS stable, then the overall policy
\eqref{eq:nl-ct-policy} internally $L_p$-stabilizes the system
\eqref{eq:nl-ct-system}.

Conversely, suppose that the base policy \eqref{eq:nl-ct-base} is, additionally, \emph{strongly}
$L_p$-IS stabilizing. Consider any target policy
\eqref{eq:nl-ct-target} that internally $L_p$-stabilizes
\eqref{eq:nl-ct-system} and whose associated auxiliary system
\eqref{eq:nl-ct-auxiliary} is $L_p$-IS stable. Then the target policy can
be reproduced by \eqref{eq:nl-ct-policy}, using the same base policy and
some functions $f_q,h_q$ for which the design map with $q$ internal state is $L_p$-IS stable. %
\end{theorem}
The proof is given in
\appref{app:nl-proof-continuous}. \Cref{th:nl-continuous-time} establishes completeness for the subclass of internally $L_p$-stabilizing target policies whose auxiliary system \eqref{eq:nl-ct-auxiliary} remains $L_p$-IS stable. While the necessity result of this theorem has not appeared elsewhere, we note that the class of  policies parametrized by \Cref{th:nl-continuous-time} is fairly large and includes, for instance, those inducing a contracting and Lipschitz closed-loop system—related results are also studied in \cite{barbara2025react,kawano2024youla}. %

\begin{remark}[Output feedback]
\label{rem:nl-output-feedback}
Nonlinear output-feedback parametrizations of stabilizing controllers use related system-level coordinates, with
stability conditions tied to the chosen representation of the system. Observer-based kernel
representations can be used to parametrize nonlinear output-feedback controllers
\cite{fujimoto2000characterization}. For discrete-time nonlinear input-output
plants, stable closed-loop input-output maps are characterized in
\cite{galimberti2025parametrizations}. In continuous time, contraction gives
incrementally exponentially stable image and kernel representations
\cite{kawano2024youla}. A construction based on a base controller and a
contracting Lipschitz observer is proposed in \cite{barbara2025react}. The stability results consequently
depend on the base controller, observer, or system representation used to define
where the system-level design map $\mathcal{Q}$ is used.
\end{remark}
\begingroup
\color{black}

\subsection{State-dependent corrections with the MAD architecture}
\label{sec:nonlinear-mad}

The design map $\mathcal{Q}$ in system-level coordinates defined in \eqref{eq:nl-policy} receives the reconstruction
error $e_t$ as input, while the measured state is only processed directly by the base policy; despite the completeness result of \Cref{th:nl-state-space}, this makes it hard in practice for RL pipelines to learn high-performance policies in system-level coordinates, since the set of input features available to the learned component is limited to external signals and initial conditions. The magnitude-and-direction (MAD) architecture
\cite{furieri2025mad}  enables dependence of the learned correction on the measured state, without compromising sufficiency and necessity of the closed-loop stability results. %

\begin{proposition}
\label{prop:nl-mad}
Let $n_q,m_q\in\mathbb N$. Keep the $\xi$-, $\widehat x$-, and
$e$-equations of \eqref{eq:nl-policy} and replace the $(q,r,u)$-equations by
\begin{equation}
\label{eq:nl-mad}
\begin{aligned}
q_{t+1}&=f_q(q_t,e_t,Z_t),\\
r_t&=h_q(q_t,e_t,Z_t),\\
u_t&=h_b(\xi_t,x_t)+D_t(x_{0:t},Z_t)r_t,
\end{aligned}
\end{equation}
where $q_t\in\mathbb R^{n_q}$ and $r_t\in\mathbb R^{m_q}$.
For each context value $Z_t$, the maps $f_q$ and $h_q$ have domain
$\mathbb R^{n_q}\times\mathbb R^n$ and codomains $\mathbb R^{n_q}$ and
$\mathbb R^{m_q}$, respectively. The causal map $D_t(\cdot,Z_t)$ has domain
$\mathbb R^{n(t+1)}$ and codomain $\mathbb R^{m\times m_q}$.
Assume the following conditions.
\begin{enumerate}
\item The base policy \eqref{eq:nl-base} is $\ell_p$-IS {stabilizing} in
      the sense of \Cref{def:nl-lp-is}.
\item The error system \eqref{eq:nl-error-system} is $\ell_p$-IS stable.
\item For every context sequence $\Z$, the $(q,r)$-subsystem in
      \eqref{eq:nl-mad} is $\ell_p$-IS stable with input
      $\mathbf e$, state $\mathbf q$, and output $\mathbf r$.
\item For every $t$, $x_{0:t}$, $Z_t$, and $a\in\mathbb R^{m_q}$,
\begin{equation}
\label{eq:nl-mad-bound}
|D_t(x_{0:t},Z_t)a|\leq |a|.
\end{equation}
\end{enumerate}
Then, for every context sequence $\Z$, the policy
\eqref{eq:nl-mad} internally $\ell_p$-{stabilizes}
the plant in \eqref{eq:nl-system}.

If the base policy is also strongly $\ell_p$-IS {stabilizing} and $\rho$
is globally Lipschitz, the class of policies defined by
\eqref{eq:nl-mad} has the completeness property
established in \Cref{th:nl-state-space}.
\end{proposition}

The proof is given in
\appref{app:nl-proof-mad}.

The correction $v_t=D_t(x_{0:t},Z_t)r_t$ in
\eqref{eq:nl-mad} satisfies $|v_t|\leq|r_t|$ by
the norm bound in \eqref{eq:nl-mad-bound}. Hence $\mathbf r\in\ell_p^{m_q}$ implies
$\mathbf v\in\ell_p^m$, even when the multiplier depends on the measured
state history. For every $\mathbf w\in\ell_p^n$, the base-policy condition
in \Cref{def:nl-lp-is} then gives
$\mathbf x\in\ell_p^n$, $\boldsymbol\xi\in\ell_p^{n_b}$, and
$\mathbf u^b\in\ell_p^m$. The proof in
\appref{app:nl-proof-mad} establishes $\ell_p$ membership of all
internal states and the input of the policy in \eqref{eq:nl-mad}.

A neural implementation of the design map $\mathcal{Q}$ in \eqref{eq:nl-mad}
must be $\ell_p$-IS stable, including both the state and output.
We refer the interested reader to recurrent equilibrium networks \cite{revay2023recurrent} and linear
recurrent units \cite{orvieto2023resurrecting} for candidate model classes that possess these properties by design. %

For a sequence of direction matrices $D_t(Z_{t})$ that only depends on the context $\mathbb{Z}$, the free operator
$\mathcal Q:\ell^n\to\ell^{m_q}$, mapping $\mathbf e$ to $\mathbf r$,
is a system-level coordinate in the sense of \Cref{def:SLS}.
To construct the {behavior} map required by \Cref{def:SLS},
use the state equations in \eqref{eq:nl-responses} and replace the input
equation by
\begin{equation*}
u_t=h_b(\xi_t,x_t)+D_t(Z_{t})\tilde u_t,
\end{equation*}
where $\tilde u_t\in\mathbb R^{m_q}$. For fixed $D_t$ and context $\Z$, the {behavior} map is causal and
independent of $\mathcal Q$. The error map in \eqref{eq:nl-y-map} also
remains independent of $\mathcal Q$, and setting
$\tilde{\mathbf u}=\mathcal Q(\mathcal Y[\Z](\mathbf w))$ gives the
closed-loop trajectories of the policy in \eqref{eq:nl-mad}.

If $D_t(\cdot)$ further depends on real-time trajectory measurements such as the state sequence $x_{t:0}$, the architecture does not comply with
\Cref{def:SLS} and therefore does not expose system-level coordinates. Nonetheless, the stability proof in
\appref{app:nl-proof-mad} still applies as long as the assumptions of
\Cref{prop:nl-mad} are satisfied. Note that a simplified version of the policy in \eqref{eq:nl-mad} is used in
\cite{furieri2025mad} for the restricted PB framework outlined in Remark~\ref{rem:pb-special-case} -- while the general matrix-form direction operator as per \eqref{eq:nl-mad} is used in the state-space continuous-time framework of \cite{furieri2026characterizing}.

\endgroup

\subsection{\texorpdfstring{{Simulation results}}{Simulation results}}

\begin{figure*}[t]
\centering

\begin{minipage}[t]{0.485\textwidth}\vspace{0pt}
    \centering
    \parbox[c][1.75in][c]{\linewidth}{%
        \centering
        \includegraphics[width=\linewidth,height=1.75in,keepaspectratio]{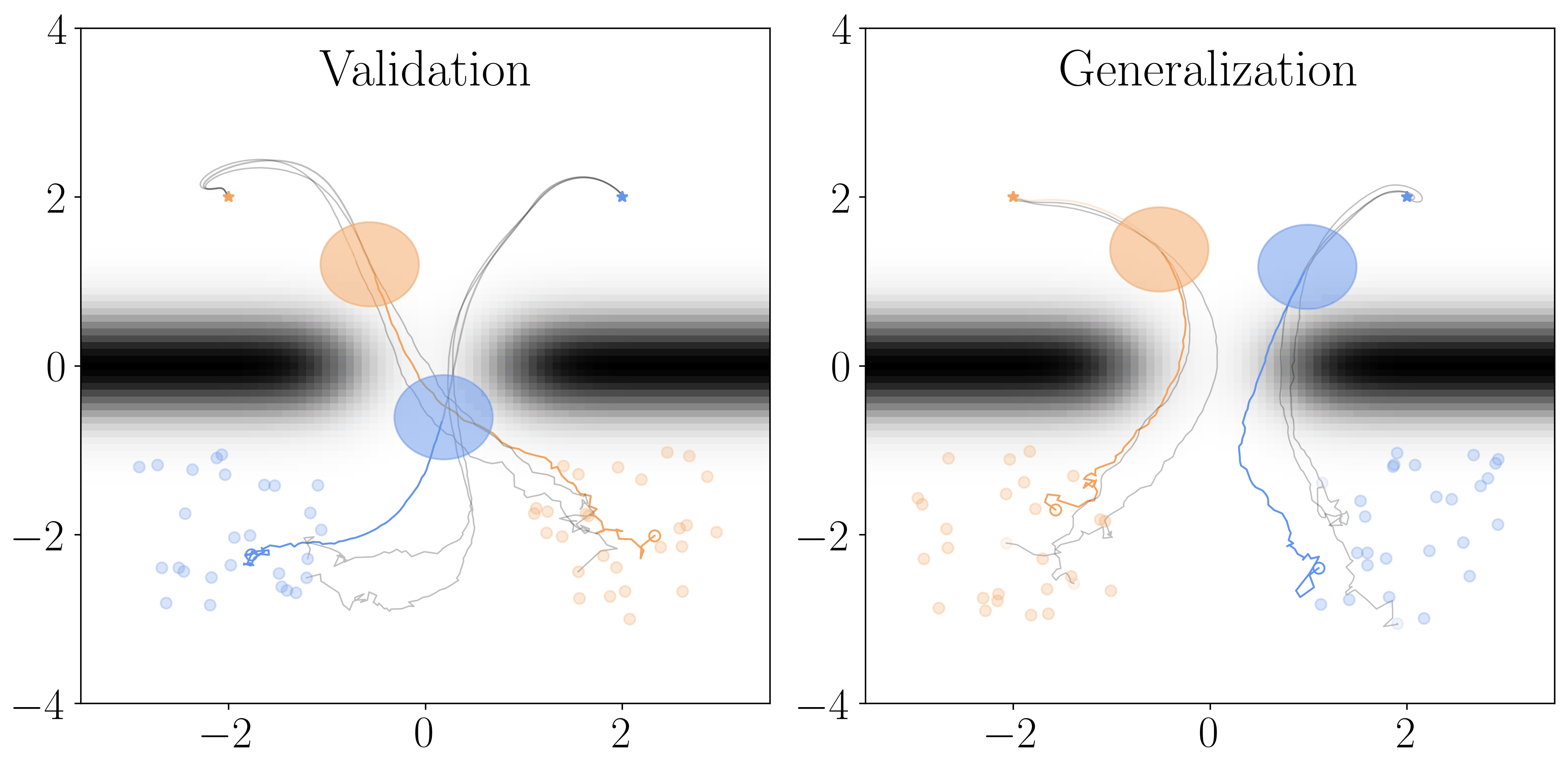}%
    }
    \caption{Two-agent corridor navigation with a policy using the
    MAD architecture \cite{furieri2025mad}. The left panel uses the training
    initial-state distributions, while the right panel interchanges them
    between agents. Circles mark initial conditions. Disks represent the
    agents and their collision-avoidance radii, and black regions represent
    obstacles. The displayed trajectories show navigation after the change
    in initial-state distributions.}
    \label{fig:mad-navigation}
\end{minipage}\hfill
\begin{minipage}[t]{0.485\textwidth}\vspace{0pt}
    \centering
    \parbox[c][1.75in][c]{\linewidth}{%
        \centering
        \includegraphics[width=\linewidth,height=1.75in,keepaspectratio]{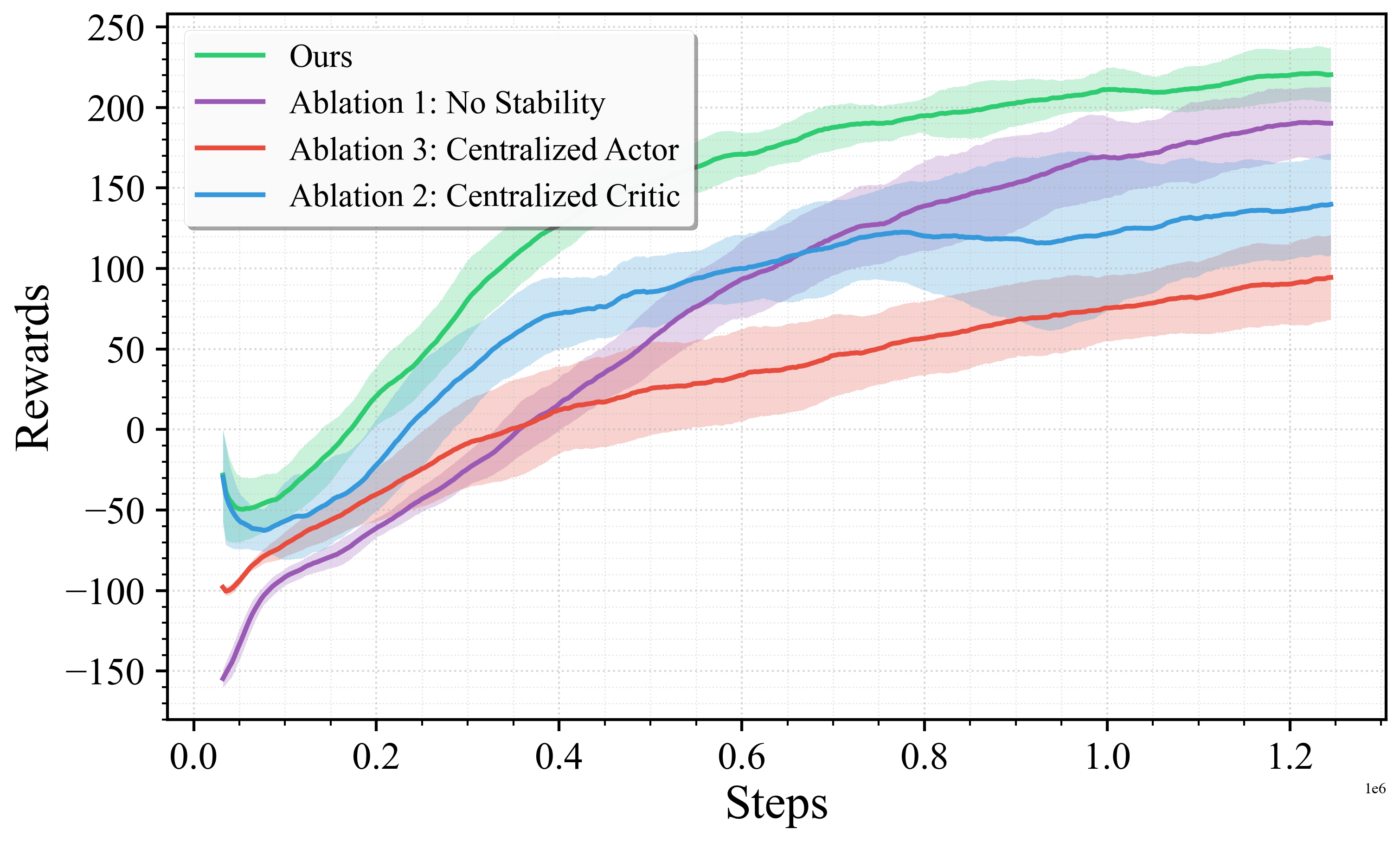}%
    }
    \caption{Training rewards for stochastic graph-based policies
    using the MAD architecture \cite{cao2025distributed}, trained with PPO
    for five agents. Curves and shaded regions show the mean and standard
    deviation over five training seeds. The alternatives remove the
    magnitude component and base policy together, replace the graph actor,
    or replace the graph critic.}
    \label{fig:gnn-mad-training}
\end{minipage}

\par\vspace{0.6em}
\includegraphics[width=\textwidth]{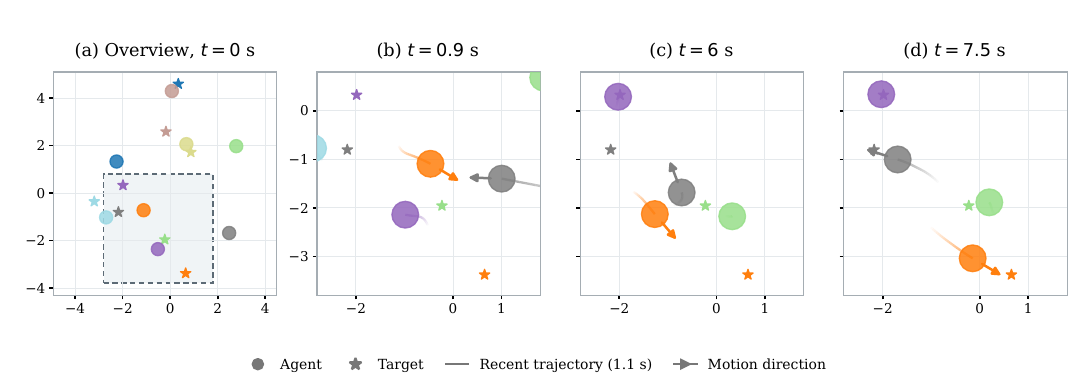}
\caption{Eight-agent target swapping with a deterministic
GNN-based policy using the MAD architecture. Panel (a) shows all initial
positions and targets. The dashed box marks the region enlarged in
panels (b)--(d), showing the orange and gray agents approaching and then
passing one another. Disks represent agents, stars mark targets, and
fading curves show up to $1.1$ seconds of preceding motion. Arrows
indicate the direction of motion of the orange and gray agents.
Animations of the trained policy in this and other scenarios are available at
\href{https://github.com/FurieriLuca/GNN-MAD/tree/67c548f3981ad912be5668bbd0178715b1f0787f}{\textcolor[HTML]{005A9C}{\underline{this link}}}.}
\label{fig:gnn-mad-snapshots}
\end{figure*}

{\textbf{Corridor navigation.} The numerical experiments in
\cite{furieri2025mad} involve two agents whose policies comply with the MAD architecture and are trained
with Deep Deterministic Policy Gradient (DDPG).
\Cref{fig:mad-navigation} compares the model-based policy under the
training initial-state distributions and after interchanging those
distributions between agents. The displayed trajectories show successful
navigation in both settings, providing an example of generalization to unseen
initial conditions.}

{\textbf{Stochastic graph-based policies.} The experiment in
\cite{cao2025distributed} uses Proximal Policy Optimization (PPO) to train
distributed stochastic policies based on graph neural networks within the
MAD architecture. For five agents, the complete architecture achieves higher
training rewards than the alternatives shown in
\Cref{fig:gnn-mad-training}. The alternatives are obtained by removing the magnitude
component and base policy together, or by replacing the graph actor or graph
critic. Specifically, the first ablation without stability guarantees is the implementation of the Multi-Agent RL pipeline proposed in InforMARL \cite{nayak2023scalable}. In \cite{cao2025distributed}, the trained
policy with seven and ten agents without retraining is also evaluated.}

{\textbf{Deterministic target swapping.} Finally, we illustrate a
GNN-based policy using the MAD architecture for damped point masses with
fixed targets.\footnote{{The code, trained weights, training procedure,
and recorded evaluation results are available at
\url{https://github.com/FurieriLuca/GNN-MAD}.}}
The GNN policies were trained for 3000 updates using teacher-assisted
curriculum learning. At deployment, the policy uses local measurements and
{neighbor} communication only, without a teacher or safety filter. The shared GNN
parameters allow the same policy to be evaluated with different numbers
of agents and the performance to generalize to significantly larger scenarios.}
{\Cref{fig:gnn-mad-snapshots} shows an eight-agent realization with random initial conditions, with enlarged views of the orange and {gray}
agents passing one another.}

\endgroup

\section{System-Level Coordinates for Algorithm Design}
\label{sec:slc-algorithm-design}
We now show that the system-level coordinate principle extends beyond controller synthesis to the design of iterative optimization algorithms, where suitable coordinates allow us to optimize algorithmic performance while retaining convergence guarantees as the design map varies. The same perspective extends more generally to the design of convergent fixed-point iterations \cite{martin2025learning, martin2026learning}; in this section, we focus on smooth nonconvex optimization problems.

Let $\mathbb{S}_\beta$ denote the set of continuously differentiable functions
$f:\mathbb{R}^d\to\mathbb{R}$ that are bounded from below and have $\beta$-Lipschitz gradients. We consider optimization problems of the form
\begin{equation*}
    \min_{x\in\mathbb{R}^d} ~ f(x),
\end{equation*}
where $f\in\mathbb{S}_\beta$. An iterative optimization algorithm is described by
the recursion
\begin{equation}
\label{eq:algorithm}
    x_{t+1}
    =
    x_t+\pi_t[f](x_{0:t}),
    \qquad
    x_0\in\mathbb{R}^d.
\end{equation}
The update rule $\boldsymbol{\pi}$ should be chosen so that the iterates generated
by \eqref{eq:algorithm} converge to a stationary point of $f$, that is, a point
$x$ such that $\nabla f(x)=0$. We say that an algorithm is square-sum convergent
for $f$ if, for every $x_0\in\mathbb{R}^d$, the corresponding trajectory satisfies
\begin{equation*}
    \boldsymbol{\pi}[f](\mathbf{x})\in\ell_2^d,
    \qquad
    \nabla f(\mathbf{x})\in\ell_2^d.
\end{equation*}
We denote this property by $\boldsymbol{\pi}\in\Sigma[f]$.

The paradigm of learning to optimize formulates algorithm design as a meta-optimization problem
over update rules \cite{andrychowicz2016learning,chen2022learning}.
Let $\mathcal D_f$ be a distribution over objective functions in
$\mathbb{S}_\beta$, and let $\mathcal D_0$ be a distribution over initial
conditions. The goal is to choose $\boldsymbol{\pi}$ by minimizing the expected
finite-horizon performance of the trajectory generated by \eqref{eq:algorithm},
while retaining convergence for all functions in $\mathbb{S}_\beta$:
\begin{subequations}
\label{eq:l2o-constrained}
\begin{align}
\min_{\boldsymbol{\pi}}\quad
&
\mathbb{E}_{f\sim\mathcal D_f,\;x_0\sim\mathcal D_0}
\left[
\operatorname{MetaLoss}(f,\mathbf{x})
\right]
\\
\text{subject to}\quad
&
x_{t+1}=x_t+\pi_t[f](x_{0:t}),
\\
\label{eq:l2o-constrained_converence_constraint}
&
\boldsymbol{\pi}\in\Sigma[f],
~
\forall f\in\mathbb{S}_\beta.
\end{align}
\end{subequations}
The meta-loss encodes the desired transient behavior of the algorithm on the
training problems. A typical choice is
\begin{equation}
\label{eq:l2o-metaloss}
\operatorname{MetaLoss}[f](\mathbf{x})
=
\sum_{t=0}^{T}
\alpha_t \|\nabla f(x_t)\|^2
+
\gamma_t f(x_t),
\end{equation}
where $\alpha_t,\gamma_t\geq 0$. The first term penalizes slow convergence to
stationarity, while the second term penalizes the objective values reached along
the trajectory. The purpose of the meta-optimization is to tune the algorithm to
the problem instances of interest, while the constraint \eqref{eq:l2o-constrained_converence_constraint} ensures that convergence is preserved on the whole
function class $\mathbb{S}_\beta$.

The recursion \eqref{eq:algorithm} can be viewed as a dynamical system. The state is
the current candidate solution $x_t$, the input is the update $u_t$, and the
measured signal is the gradient $\nabla f(x_t)$. A base policy that belongs to $\Sigma[f]$ for every $f \in \mathbb{S}_\beta$ is given by the standard gradient
descent algorithm,
\begin{equation*}
    u_t=-\eta\nabla f(x_t),
    \qquad
    0<\eta<\beta^{-1}.
\end{equation*}
We then write the learned algorithm as a correction around this robustly convergent policy:
\begin{equation}
\label{eq:l2o-architecture}
u_t
=
\mathcal A_t[Z_t,V_t](I_t)
=
-\eta\nabla f(x_t)+V_t[f](x_0),
\end{equation}
where $V_t[f]$ is the context-dependent design map. Equivalently,
\begin{equation}
\label{eq:l2o-controlled-dynamics}
x_{t+1}
=\chi(x_t,\tilde{u}_t,x_0)=
x_t-\eta\nabla f(x_t)+\tilde u_t,
\quad
\tilde{\mathbf u}=\mathcal{V}[f](x_0).
\end{equation}
For fixed $f$ and $\eta$, let $\mathbf{x}
    =
    \mathcal F(x_0, \tilde{\mathbf u})$,
where $\mathcal{F}=\mathrm{Soln}[\chi]$ is the solution operator of \eqref{eq:l2o-controlled-dynamics}. We have the following result.

\begin{theorem}[System-level coordinates for convergent algorithms]
\label{th:l2o-slc}
Let $0<\eta<\beta^{-1}$. For every causal design map $\mathcal{V}$ such that
\begin{equation*}
    \mathcal{V}[f](x_0)\in\ell_2^d
\end{equation*}
for every $f\in\mathbb{S}_\beta$ and $x_0\in\mathbb{R}^d$, the update rule
\begin{equation*}
    u_t
    =
    -\eta\nabla f(x_t)+V_t[f](x_0)
\end{equation*}
is square-sum convergent for every $f\in\mathbb{S}_\beta$.

Conversely, for every update rule satisfying $\boldsymbol{\pi}\in\Sigma(f)$ for
every $f\in\mathbb{S}_\beta$, there exists a causal design map $\mathcal{V}$ satisfying
$\mathcal{V}[f](x_0)\in\ell_2^d$ such that the trajectories generated by
\begin{equation*}
    u_t
    =
    -\eta\nabla f(x_t)+V_t[f](x_0)
\end{equation*}
coincide with the trajectories generated by
\begin{equation*}
    u_t=\pi_t[f](x_{0:t}),
\end{equation*}
for every $f\in\mathbb{S}_\beta$ and $x_0\in\mathbb{R}^d$.
\end{theorem}

The theorem above establishes an algorithm-design analog of the parametrization in \Cref{th:nl-state-space}. From a dynamical system perspective of \eqref{eq:algorithm}, the gradient step acts as a strongly stabilizing base policy, and the stable correction $\mathcal{V}[f](x_0)$ is the
system-level coordinate. Therefore, the convergence-constrained problem
\eqref{eq:l2o-constrained} can be written as the search over stable operators:
\begin{align*}
\min_{\mathcal{V}\in \mathcal{L}_2}\quad
&
\mathbb{E}_{f\sim\mathcal D_f,\;x_0\sim\mathcal D_0}
\left[
\operatorname{MetaLoss}(f,\mathbf{x})
\right]
\\
\text{subject to}\quad
&
x_{t+1}
=
x_t-\eta\nabla f(x_t)+V_t[f](x_0).
\end{align*}
Any admissible choice of $\mathcal{V}$ yields a square-sum convergent algorithm. Conversely,
every square-sum convergent algorithm is recovered by a suitable choice of $\mathcal{V}$.
Thus the convergence requirement is enforced by the coordinate class
$\mathcal{V}\in\mathcal{L}_2$, while the meta-loss can be optimized using standard
finite-dimensional parametrizations of stable operators.

\begin{figure*}[ht]
    \centering
    \subfloat[Activation function: $\tanh$.\label{fig:l2o-tanh}]{%
        \begin{minipage}[t]{0.32\textwidth}\centering\vspace{0pt}%
            \includegraphics[width=\linewidth]{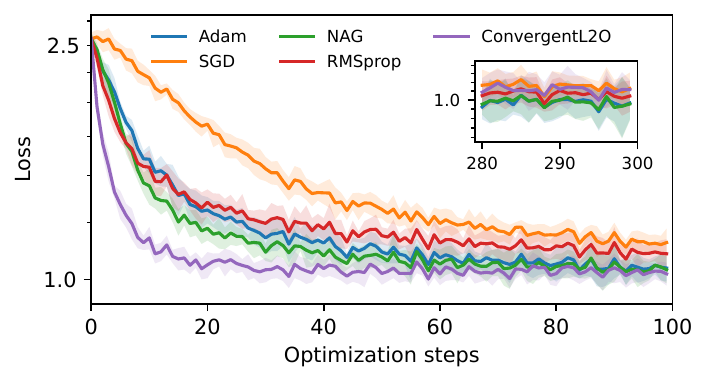}%
        \end{minipage}}
    \hfill
    \subfloat[Activation function: $\operatorname{sigmoid}$.\label{fig:l2o-sigmoid}]{%
        \begin{minipage}[t]{0.32\textwidth}\centering\vspace{0pt}%
            \includegraphics[width=\linewidth]{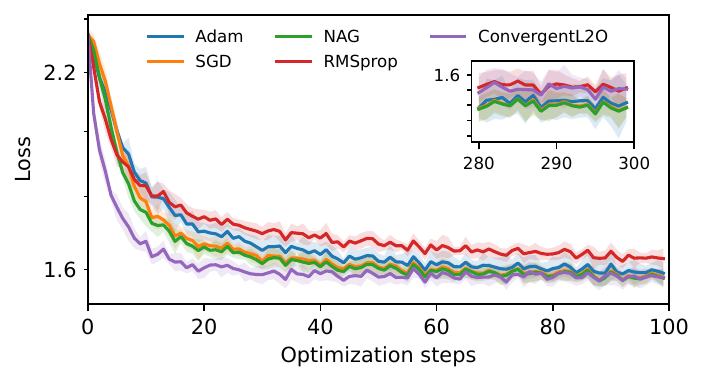}%
         \end{minipage}}
    \hfill
    \subfloat[Activation function: $\operatorname{ReLU}$.\label{fig:l2o-relu}]{%
        \begin{minipage}[t]{0.32\textwidth}\centering\vspace{0pt}%
            \includegraphics[width=\linewidth]{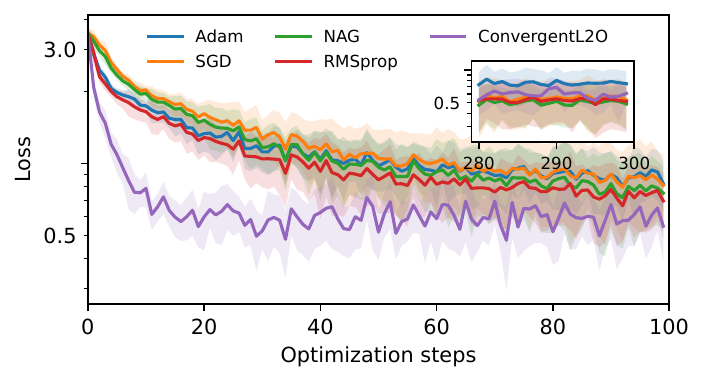}%
        \end{minipage}}
    \caption{Training curves for the learned convergent optimizer and
    hand-crafted optimizers on an image classification task using the MNIST dataset 
    \cite{martin2024learning}. Shaded areas and solid lines denote standard
    deviations and mean values, respectively.}
    \label{fig:l2o-example}
\end{figure*}

The complete characterization of convergent algorithms is \emph{enabled by} setting up system-level coordinates within a corresponding architecture. We show that the design map $V_t$ is indeed a system-level coordinate for the architecture \eqref{eq:l2o-architecture}. Let the context be $\Z$ with $Z_t=(f,\beta,\eta)$ for every $t\geq0$. Define
\begin{equation*}
   \tilde{\mathbf{y}} = \mathcal Y[\Z](x_0)
    =
    x_0.
\end{equation*}
Then
\begin{equation*}
    \tilde{\mathbf u}
    = \mathcal{Q}(\tilde{\mathbf{y}})\,,
\end{equation*}
where  $\mathcal{Q}=\mathcal{V}[f]$. Define the function $\mathcal B[\Z]$ as the function that, given $\mathbf{a} \in \ell_2$ and $b \in \mathbb{R}^d$, computes
\begin{equation*}
\begin{aligned}
\mathcal{B}[\Z](a,\mathbf{b})
&= \Bigl(\mathcal{F}(a,\mathbf{b}),\,
         \nabla f\bigl(\mathcal{F}(a,\mathbf{b})\bigr),\\
&\qquad -\eta\,\nabla f\bigl(\mathcal{F}(a,\mathbf{b})\bigr)
         + \mathbf{b}\Bigr).
\end{aligned}
\end{equation*}
Then we have $\tilde{\mathbf{u}} = \mathcal{Q}(\tilde{\mathbf{y}})=\mathcal{V}[f](x_0)$ and
\begin{align*}
&(\mathbf{x},\mathbf{y},\mathbf{u}) = \mathcal{B}[\Z](x_0,\tilde{\mathbf{u}})\\
&= \Bigl(\mathcal{F}\bigl(x_0,\mathcal{V}[f](x_0)\bigr),\\
&\qquad \nabla f\bigl(\mathcal{F}(x_0,\mathcal{V}[f](x_0))\bigr),\\
&\qquad -\eta\,\nabla f\bigl(\mathcal{F}(x_0,\mathcal{V}[f](x_0))\bigr) + \mathcal{V}[f](x_0)\Bigr),
\end{align*}
where $\mathbf{y}$ denotes the trajectory of gradient values. The expression above complies with \eqref{eq:SLS-y}-\eqref{eq:SLS-b}. The operators $\mathcal Y[\Z]$ and $\mathcal B[\Z]$ are
independent of $\mathcal{V}$. Hence $\mathcal{V}$ is a system-level coordinate for the algorithm architecture proposed in \cite{martin2024learning}. 

\Cref{fig:l2o-example} reports the learning-to-optimize experiment from
\cite{martin2024learning}. The learned optimizer is trained on MNIST to optimize
the parameters of a shallow classifier unrolled for $T=50$ iterations, using the meta-loss
in \eqref{eq:l2o-metaloss} with $\alpha_t=0$ and an exponentially weighted
classification loss. The stable component is parametrized by a recurrent
equilibrium network from \cite{revay2023recurrent}, which enforces the system-level condition
$\mathcal{V}\in\mathcal{L}_2$ by construction. After training, the optimizer is compared with
Adam, SGD, Nesterov's accelerated gradient, and RMSprop. The three panels test
classifiers with $\tanh$, sigmoid, and ReLU activations, and highlight that learned optimizer
reaches high classification performance in fewer iterations, while retaining the
convergence guarantee imposed by the system-level parametrization.

\section{Discussion and Future Directions}
\begingroup
\color{black}
This tutorial formalized system-level coordinates as design variables that make closed-loop behavior explicit, together with controller architectures that map these variables to feedback controllers.
Through examples, we demonstrate how suitable coordinates make closed-loop stability, locality, and convergence explicit and enforceable in synthesis while supporting distributed and learning-based implementations. In the following, we highlight several future directions for system-level coordinates in control design.

\vspace{3pt}
\noindent
\textbf{Computation of system-level coordinates. } 
The benefits of the system-level coordinates can come at a computational cost. System-level coordinates can introduce large optimization problems and realization memory. For example, output-feedback SLS introduces four coupled response operators in place of a single controller map, while nonlinear constructions involve optimization over classes of stable operators. For linear systems, locality and separability support distributed synthesis \cite{yu2021localized}, while tailored Riccati recursions \cite{Kjellqvist2022,leeman2024fast}, dynamic programming \cite{conger2022output}, and GPU parallelization \cite{alonso2022effective} reduce computational cost. An important question is whether comparable decompositions can make optimization over nonlinear response operators scalable while preserving their stability and structural guarantees.

\vspace{3pt}
\noindent
\textbf{Learning with structural guarantees via system-level coordinates. } 
System-level coordinates already support learning in both linear and nonlinear controller classes. For example, linear approaches optimize closed-loop response maps using estimated models or trajectory data \cite{dean2020sample,xue2021data,zheng2021sample}, while nonlinear approaches learn stable causal operators through neural policy optimization and reinforcement learning \cite{furieri2022neural,wang2022yoularen,lawrence2024stabilizing,galimberti2025parametrizations}.

An advantage of system-level coordinates is the ability to incorporate structural requirements into learning. For example, learning-based linear SLS uses locality and communication constraints in response
synthesis to obtain stabilizing controllers with prescribed information patterns
\cite{amoalonso2022datadriven,yu2023onlineb}. Thus, a prescribed controller information structure can be enforced throughout synthesis and adaptation. Similarly, for nonlinear controllers, distributed neural
system-level parametrizations also combine structured implementation with stability guarantees \cite{saccani2024optimal}. 
A promising direction is to learn the communication structure jointly with the nonlinear system-level coordinates, while ensuring stability and respecting the information available to each component of the controller realization. Enabling learning to select optional communication links would make the trade-off between information exchange and control performance explicit, analogous to that of \cite{wu2025systemlevel}, subject to stability and the communication constraints of the controller implementation.

\vspace{3pt}
\noindent
\textbf{Generative control in system-level coordinates. }
Generative models have been used to sample trajectories and actions conditioned on observations and task information for control \cite{janner2021sequence,chi2023diffusionpolicy}. Extending this approach to controller design enables the reuse of knowledge from prior successful designs across plants and tasks, rather than solve each synthesis problem from scratch. However, a major challenge is that training on stabilizing examples alone, however, does not ensure that every generated controller is stabilizing. More importantly, small controller perturbations can produce large changes in closed-loop responses when stability margins are small. System-level coordinates offer a potential solution by providing a direct representation of the closed-loop behavior that can be used to condition generative models. An instance is \cite{cercola2025generative} that investigates diffusion-based generation of Youla parameters for stable SISO plants and specified performance targets. Extension of such constructions to broader classes of systems and operator classes with structural constraints remains open.

A more ambitious direction is to learn system-level coordinates from closed-loop experiments. For a fixed plant, data collected under different feedback controllers and known disturbance inputs could
be used to seek a common factorization of the form \eqref{eq:SLS}. Existing results on learning coprime factors for robust controller design \cite{singh2022certified} and identifying feedback-linearizing transformations directly from experimental data \cite{depersis2026feedback} already start exploring learning for control-oriented representations. For a fixed plant, the goal would be to identify shared
operators $\mathcal Y[\Z]$ and $\mathcal B[\Z]$, together with a controller architecture, from experiments under different feedback controllers and known disturbance inputs. The shared operators must be independent of $\mathcal Q$, and the resulting representation and architecture must satisfy \eqref{eq:SLS-compat} for every admissible design map and disturbance pair. The central question is which structural assumptions and excitation conditions permit constructing and certifying such a representation from experiments with finitely many controllers.
With noisy data, a further challenge is to bound discrepancies between predicted and actual closed-loop responses over specified families of designs and disturbances, and determine when these bounds support stability and performance guarantees.
\par
\endgroup

\section{Acknowledgments}
\textcolor{black}{The authors thank the anonymous reviewers for their constructive feedback, which helped improve the clarity and presentation of this tutorial. The authors also acknowledge that generative AI tools were used to edit and polish the language of this tutorial and to generate figures. The authors take full responsibility for the final text, figures, and their accuracy.}

\begingroup
\color{black}

\useRomanappendicesfalse
\appendices

\section{\texorpdfstring{Proof of \Cref{th:nl-state-space}}{Proof of the discrete-time theorem}}
\label{app:nl-proof-discrete}

\begin{proof}
The plant and the $\widehat x$-dynamics give
$e_{t+1}=\rho(e_t)+w_{t+1}$, with
$e_0=x_0-\widehat x_0$. Hence $\mathbf e\in\ell_p$ for every $\mathbf{w} \in \ell_p^n$ because the error system in
\eqref{eq:nl-error-system} is $\ell_p$-IS stable. The $q$-dynamics are $\ell_p$-IS stable, and therefore, for each $\mathbf{e} \in \ell_p$,
$(\mathbf q,\mathbf r)\in\ell_p$. {The $\ell_p$-IS stabilizing property of the
base policy}, applied with $\mathbf v=\mathbf r$, gives
$(\mathbf x,\boldsymbol\xi,\mathbf u^b)\in\ell_p$.
Since $\widehat{\mathbf x}=\mathbf x-\mathbf e$ and
$\mathbf u=\mathbf u^b+\mathbf r$, all states and inputs in
\eqref{eq:nl-policy} belong to $\ell_p$, for each realization of $\mathbf{w} \in \ell_p^n$ and initial states.

For the converse, let \eqref{eq:nl-target-controller} be internally
$\ell_p$-stabilizing. Choose $q=(\chi,\sigma,\zeta)$ and
\begin{equation}
\label{eq:nl-converse-q}
\begin{aligned}
\chi_{t+1}
&=f(\chi_t+e_t,h_c(\zeta_t,\chi_t+e_t))-\rho(e_t),\\
\sigma_{t+1}&=f_b(\sigma_t,\chi_t+e_t),\\
\zeta_{t+1}&=f_c(\zeta_t,\chi_t+e_t),\\
r_t&=h_c(\zeta_t,\chi_t+e_t)-h_b(\sigma_t,\chi_t+e_t).
\end{aligned}
\end{equation}
To verify that \eqref{eq:nl-converse-q} is $\ell_p$-IS stable, we need to prove that $\mathbf{e} \in \ell_p$ implies that $(\mathbf{q},\mathbf{r})$ are both signals in $\ell_p$, for every {initial condition}. Take any
$\mathbf e\in\ell_p$ and construct the auxiliary signal
\begin{equation*}
\tilde{w}_0=\chi_0+e_0,\qquad
\tilde{w}_{t+1}=e_{t+1}-\rho(e_t).
\end{equation*}
Since $\rho$ is globally Lipschitz and $\rho(0)=0$, there is $L_\rho\geq0$ such that
$|\rho(e_t)|\leq L_\rho|e_t|$. Hence $\tilde{\mathbf w}\in\ell_p$. With
$\bar x_t=\chi_t+e_t$, \eqref{eq:nl-converse-q} becomes
\begin{equation*}
\bar x_{t+1}=f(\bar x_t,h_c(\zeta_t,\bar x_t))+\tilde{w}_{t+1},\qquad
\zeta_{t+1}=f_c(\zeta_t,\bar x_t).
\end{equation*}
Thus internal $\ell_p$ stability of the target policy gives
$(\bar{\mathbf x},\boldsymbol\zeta,
 h_c(\boldsymbol\zeta,\bar{\mathbf x}))\in\ell_p$.
{Strong $\ell_p$-IS stabilization by the base policy} gives
$(\boldsymbol\sigma,h_b(\boldsymbol\sigma,\bar{\mathbf x}))\in\ell_p$.
Since $\boldsymbol\chi=\bar{\mathbf x}-\mathbf e$, it follows that
$(\mathbf q,\mathbf r)\in\ell_p$.

Finally, fix an arbitrary disturbance realization
$\mathbf w\in\ell_p^n$ and choose
$q_0=(\widehat x_0,\xi_0,z_0^c)$, which is independent of $\mathbf w$.
We prove by induction that
\begin{equation*}
\chi_t=\widehat x_t,\qquad
\sigma_t=\xi_t,\qquad
\zeta_t=z_t^c,\qquad
x_t=\chi_t+e_t\,,
\end{equation*}
for every $t\geq0$. These identities hold at $t=0$ by the choice of
$q_0$ and because $e_0=x_0-\widehat x_0$. Suppose that they hold at time
$t$. Then \eqref{eq:nl-policy} and \eqref{eq:nl-converse-q} give
\begin{equation*}
\begin{aligned}
u_t&=h_c(\zeta_t,x_t)=h_c(z_t^c,x_t),&
\widehat x_{t+1}&=\chi_{t+1},\\
\xi_{t+1}&=\sigma_{t+1},&
\zeta_{t+1}&=f_c(z_t^c,x_t)=z_{t+1}^c.
\end{aligned}
\end{equation*}
Since $e_{t+1}=x_{t+1}-\widehat x_{t+1}$, we also have
$x_{t+1}=\chi_{t+1}+e_{t+1}$. Thus, the identities hold at time
$t+1$. By induction, they hold for every $t\geq0$, and
\begin{equation*}
u_t=h_c(z_t^c,x_t)\,,
\end{equation*}
for every $t\geq0$. Therefore, the trajectory generated by
\eqref{eq:nl-policy} satisfies both \eqref{eq:nl-system} and the target-policy
recursion \eqref{eq:nl-target-controller}, with initial conditions
$x_0=w_0$ and $z_0^c$. Hence, the two policies generate identical
$(\mathbf x,\mathbf u)$ trajectories.
\end{proof}

\section{\texorpdfstring{Proof of \Cref{th:nl-continuous-time}}{Proof of the continuous-time theorem}}
\label{app:nl-proof-continuous}

\begin{proof}
For any initial conditions and any $\mathbf w\in L_p^n$, the plant and the
$\widehat x$-dynamics give
\begin{equation*}
\dot e(t)=\rho(e(t))+w(t),
\qquad
e(0)=x(0)-\widehat x(0).
\end{equation*}
The error system in \eqref{eq:nl-ct-error} is $L_p$-IS stable, so
$\mathbf e\in L_p^n$. Since the design map is a $L_p$-IS stable system,
we obtain
\begin{equation*}
(\mathbf q,\mathbf r)\in L_p^{n_q}\times L_p^m.
\end{equation*}
Applying the $L_p$-IS stabilizing property of the base policy with
$\mathbf v=\mathbf r$ gives
\begin{equation*}
(\mathbf x,\boldsymbol\xi,\mathbf u^b)
\in L_p^n\times L_p^{n_b}\times L_p^m.
\end{equation*}
Since
\begin{equation*}
\widehat{\mathbf x}=\mathbf x-\mathbf e,
\qquad
\mathbf u=\mathbf u^b+\mathbf r,
\end{equation*}
all state and input signals of \eqref{eq:nl-ct-policy} belong to their
respective $L_p$ spaces.

For the converse, set $n_q=n+n_b+n_c$, choose
\begin{equation*}
q(t)=(\chi(t),\sigma(t),\zeta(t)),
\end{equation*}
and define
\begin{equation}
\label{eq:nl-ct-converse}
{
\begin{aligned}
\dot\chi&=f\bigl(\chi+e,h_c(\zeta,\chi+e)\bigr)-\rho(e),\\
\dot\sigma&=f_b(\sigma,\chi+e),\\
\dot\zeta&=f_c(\zeta,\chi+e),\\
h_q(q,e)&=h_c(\zeta,\chi+e)-h_b(\sigma,\chi+e).
\end{aligned}
}
\end{equation}
Fix any $\mathbf e\in L_p^n$ and any initial state $q(0)$. Since the
auxiliary system in \eqref{eq:nl-ct-auxiliary} is $L_p$-IS stable, we obtain
\begin{equation*}
(\boldsymbol\chi,\boldsymbol\zeta,\mathbf u^c)
\in L_p^n\times L_p^{n_c}\times L_p^m,
\end{equation*}
where
\begin{equation*}
u^c(t)=h_c(\zeta(t),\chi(t)+e(t)).
\end{equation*}
Define
\begin{equation*}
\bar x(t):=\chi(t)+e(t),
\qquad
\bar{\mathbf x}:=\boldsymbol\chi+\mathbf e.
\end{equation*}
Then $\bar{\mathbf x}\in L_p^n$. {Strong $L_p$-IS stabilization by the base
policy} gives
\begin{equation*}
\boldsymbol\sigma\in L_p^{n_b},
\qquad
\mathbf u^\sigma\in L_p^m,
\end{equation*}
where
\begin{equation*}
u^\sigma(t):=h_b(\sigma(t),\bar x(t)).
\end{equation*}
Consequently,
\begin{equation*}
\mathbf q
=
(\boldsymbol\chi,\boldsymbol\sigma,\boldsymbol\zeta)
\in L_p^{n_q},
\qquad
\mathbf r=\mathbf u^c-\mathbf u^\sigma\in L_p^m.
\end{equation*}
Thus the design map defined by \eqref{eq:nl-ct-converse} is
$L_p$-IS stable.

Now fix $x(0)$, $z^c(0)$, $\xi(0)$, $\widehat x(0)$, and
$\mathbf w\in L_p^n$, and choose
\begin{equation*}
q(0)=\bigl(\widehat x(0),\xi(0),z^c(0)\bigr).
\end{equation*}
The chosen initial state is independent of $\mathbf w$. Along the resulting
interconnection,
\begin{equation*}
\dot e(t)=\rho(e(t))+w(t).
\end{equation*}
Using $\bar x(t)=\chi(t)+e(t)$ in \eqref{eq:nl-ct-converse} gives
\begin{equation*}
\begin{aligned}
\dot{\bar x}(t)
&=
f\bigl(\bar x(t),h_c(\zeta(t),\bar x(t))\bigr)+w(t),\\
\dot\zeta(t)
&=
f_c(\zeta(t),\bar x(t)),
\end{aligned}
\end{equation*}
with
\begin{equation*}
\bar x(0)=x(0),
\qquad
\zeta(0)=z^c(0).
\end{equation*}
Hence $(\bar{\mathbf x},\boldsymbol\zeta)$ is the trajectory generated by
\eqref{eq:nl-ct-system} and \eqref{eq:nl-ct-target}. Moreover, the signal
identities
\begin{equation*}
\widehat{\mathbf x}=\boldsymbol\chi,
\qquad
\boldsymbol\xi=\boldsymbol\sigma,
\qquad
\mathbf x=\bar{\mathbf x},
\qquad
\boldsymbol\zeta=\mathbf z^c,
\qquad
\mathbf u=\mathbf u^c\,,
\end{equation*}
satisfy the implemented closed-loop equations and their initial
conditions. Uniqueness of solutions therefore implies that these
identities hold for all $t\geq0$. Thus \eqref{eq:nl-ct-policy} and
\eqref{eq:nl-ct-target} generate the same $(\mathbf x,\mathbf u)$ for
every $\mathbf w\in L_p^n$.
\end{proof}

\section{\texorpdfstring{Proof of \Cref{prop:nl-mad}}{Proof of the MAD proposition}}
\label{app:nl-proof-mad}

\begin{proof}
The bound in \eqref{eq:nl-mad-bound} ensures that the additive
correction belongs to $\ell_p$. Fix a context sequence $\Z$, a disturbance
$\mathbf w\in\ell_p^n$, and the initial conditions. The error-system and
free-subsystem assumptions in \Cref{prop:nl-mad} give
$\mathbf e\in\ell_p^n$ and
$(\mathbf q,\mathbf r)\in\ell_p^{n_q}\times\ell_p^{m_q}$.
With $v_t=D_t(x_{0:t},Z_t)r_t$, \eqref{eq:nl-mad-bound} gives
$\|\mathbf v\|_p\leq\|\mathbf r\|_p$.
The base-policy condition in \Cref{def:nl-lp-is} then gives
$(\mathbf x,\boldsymbol\xi,\mathbf u^b)\in\ell_p$.
Since $\widehat{\mathbf x}=\mathbf x-\mathbf e$ and
$\mathbf u=\mathbf u^b+\mathbf v$, all internal states and the input
in \eqref{eq:nl-mad} belong to $\ell_p$.

For completeness, choose $m_q=m$, $D_t=I_m$, and the free dynamics
\eqref{eq:nl-converse-q}. The resulting policy is \eqref{eq:nl-policy},
so the realization and initial-state matching proved in
\appref{app:nl-proof-discrete} apply.
\end{proof}

\endgroup

\bibliographystyle{IEEEtran}
\bibliography{references/refs}

\end{document}